\documentclass[11pt,a4paper]{article}
\usepackage{lmodern,amsmath,amssymb,graphicx,booktabs}
\usepackage[left=24mm,right=24mm,top=22mm,bottom=22mm,footskip=12mm]{geometry}
\usepackage{microtype}
\usepackage{tikz}
\usetikzlibrary{arrows.meta}
\newcommand{\roadref}[2]{\ref{#1}}
\usepackage[hidelinks]{hyperref}
\hypersetup{pdftitle={The quantum Rabi model: Rabi meets Toda and Baxter},pdfauthor={Murray T. Batchelor},
 pdfsubject={Integrability, rational Yang--Baxter relations and the quantum Rabi spectrum}}
\newcommand{\Z}{\mathcal Z}
\newcommand{\N}{\mathbb N_0}
\newcommand{\pd}{\mathcal D}
\newcommand{\Vd}{\mathcal V}

\newcommand{\dd}{\,\mathrm d}
\newcommand{\diag}{\operatorname{diag}}
\newcommand{\res}{\operatorname{Res}}

\newcommand{\sgn}{\operatorname{sgn}}

\newcommand{\tr}{\operatorname{tr}}
\newcommand{\R}{\mathcal R}
\newcommand{\dist}{\operatorname{dist}}
\allowdisplaybreaks[1]
\newcommand{\ad}{\operatorname{ad}}
\newcommand{\M}{\mathsf M}

\newcommand{\bZ}{\widehat{\mathcal Z}}
\newcommand{\bT}{\widehat T}
\newcommand{\ot}{\otimes}

\newcommand{\Lax}{\mathsf L}

\newcommand{\Aref}[1]{\href{https://arxiv.org/abs/#1}{arXiv:#1}}
\newcommand{\Th}{\Theta}

\newcommand{\eps}{\varepsilon}
\hypersetup{bookmarksnumbered=true,bookmarksopen=true,bookmarksopenlevel=0}
\newcommand{\vac}{\langle 0|}
\newcommand{\ket}{|\Psi\rangle}
\newcommand{\bra}{\langle L|}
\newcommand{\om}{\omega}
\newcommand{\B}{\mathsf B}
\newcommand{\F}{\mathcal F}
\newcommand{\G}{\mathcal G}
\newcommand{\ev}{\operatorname{ev}}
\begin{document}
\pdfbookmark[0]{The quantum Rabi model}{paper}
\begin{center}
{\LARGE\bfseries The quantum Rabi model:\\[3pt] Rabi meets Toda and Baxter\par}
\vspace{6pt}
{\large Murray T. Batchelor\par}
\smallskip
{\small Mathematical Sciences Institute, Australian National University,\\
Canberra ACT 2601, Australia\par}
\smallskip
{\small Centre for Modern Physics, Chongqing University,\\
Chongqing 400044, The People's Republic of China\par}
\end{center}
\begin{abstract}
We examine the integrability of the quantum Rabi model at nonzero
coupling, atomic splitting and oscillator frequency. On the physical
space we find a restriction. If the transfer algebra contains a
conserved quantity other than a multiple of the identity, every
entry of the monodromy matrix is a series of polynomials in the
Hamiltonian. Hence all entries commute. We assume the rational
Yang-Baxter relation with the permutation matrix, finite auxiliary
dimension, a constant numerical twist and polynomial oscillator
coefficients with spin matrix entries.
On an auxiliary spin-1 XXX chain the same relation allows us to
represent both parity spectra. The polynomials which locate level
crossings also order the levels. Through a Toda lattice they determine
two functions whose zeros give the energies and which satisfy a common
Baxter difference equation. For each admissible cutoff of degree
four or higher, one fixed spin-1 chain of the same length gives
both finite parity functions and the coefficients of their common
difference equation as boundary matrix elements. Only the right
boundary state varies with the Rabi parameters. For generic
parameters, spacings of one and two Baxter steps fail to give the
required ordered products on a uniform grid starting at zero.
Three steps suffice.
\end{abstract}

\section{Introduction}

Is the quantum Rabi model integrable? Braak \cite{Braak} proposed
a criterion based on the quantum numbers needed to label the eigenstates.
Here these are the parity and the position of the level in the sequence
of that parity.

As Caux and Mossel \cite{CM} emphasised, commuting conserved quantities
are easy to construct once we know the eigenstates. We can simply take
the projectors onto them. What form do the conserved quantities take
in the original variables? How many are algebraically independent?

Batchelor and Zhou \cite{BZ} asked whether the Rabi Hamiltonian could
be obtained from a commuting family of transfer matrices constructed
from the Yang-Baxter relations. More than a decade later we revisit this question in
the age of AI-assisted research, using ChatGPT to explore possible
constructions, check calculations and assist in preparing the manuscript.

We obtain two answers. On the atom and oscillator the rational
exchange relation imposes a restriction on every entry of the
monodromy matrix. On a separate chain of spins we can use the same
relation to represent two functions whose zeros give the energies.
The distinction is between generating the Hamiltonian and representing
the functions which determine its spectrum.

Braak distinguished his labelling criterion from exact solvability
\cite{BraakOptics} and discussed the role of parity and level statistics
\cite{BraakSym}. Within either parity the levels become nearly equally
spaced at high energy \cite{LLSB}. What does this regularity tell us
about the operators which generate the spectrum?

In the six-vertex model the Yang-Baxter relations give both commuting
transfer matrices and functional equations for their eigenvalues
\cite{Baxter,BaxterBook}. How much of this picture survives for the Rabi model?

For any Hamiltonian $H$ the matrix $(1+H/u)I$ satisfies the rational
Yang-Baxter relation. Its normalised trace generates $H$ but gives
no prescription for finding its eigenvalues. In the six-vertex model
the transfer matrix is the trace of a matrix of operators, the monodromy
matrix. The traces commute at different values of the spectral parameter
even though the individual entries need not commute.

We ask whether the entries can still fail to commute when the transfer
matrix generates the Rabi Hamiltonian. Under the assumptions below
they cannot.

In units with $\hbar=\omega=1$ the Hamiltonian is \cite{Rabi,review}
\begin{equation}
 H_{\rm R}=a^\dagger a+g(a+a^\dagger)\sigma_x+\Delta\sigma_z .
 \label{ham}
\end{equation}
The atomic splitting is $2\Delta$. We take $g,\Delta>0$ and denote
the eigenvalue of $\mathcal P=(-1)^{a^\dagger a}\sigma_z$ by $p=\pm1$.
We write
\begin{equation}
 x=E+g^2,\qquad X=4g^2,\qquad Y=\Delta^2 .
 \label{variables}
\end{equation}
The two sequences of shifted energies are $x_{n,p}$, numbered
from zero in increasing order. Each sequence is simple. Levels
of opposite parity can coincide at $x=n$ for a positive integer
$n$. The condition for this is a single polynomial equation
$P_n(X,Y)=0$ \cite{Judd,Kus,KRW}. The two levels then have index
$n$ in their respective sequences \cite{BL}.

These crossings are known as Juddian crossings. Suppose instead that
we fix the coupling and splitting and ask which of the two levels
of index $n$ lies higher. We shall see that the sign of $P_n$ answers
this question exactly. For example, $P_1=4g^2+\Delta^2-1$. The second
positive-parity level lies above the second negative-parity level
outside the ellipse $4g^2+\Delta^2=1$ and below it inside.
The same polynomials will also allow us to calculate the energies.

Consider first the question on the physical space. The rotating wave
approximation gives the Jaynes-Cummings model, with its conserved
excitation number. Constructions using the rational six-vertex
model give this and other integrable spin-boson Hamiltonians
\cite{Amico,AmicoSoV}. For the local factors considered in
\cite{Amico}, both rotating and counter-rotating terms can occur
with open boundaries. The twisted periodic construction there
excludes this combination. For the full Rabi interaction Batchelor
and Zhou used operator-valued twists at zero atomic splitting or
zero oscillator frequency \cite{BZ}. They argued against a
continuation between the two cases. Section~\ref{n:sec:endpoints}
gives a precise obstruction to continuing the two endpoint charges.
Here we ask what can be constructed directly at an interior point.

We use the rational $R$-matrix built from the identity and the
permutation of two auxiliary spaces. Write the monodromy on the
physical space as $U(u)=\sum_{r\ge0}U^{(r)}u^{-r}$ after scalar
normalisation. A twist is a fixed numerical matrix $G$ inserted
in the trace. The coefficients of $\tr(GU(u))$ generate what we
call the transfer algebra. Suppose this algebra contains an operator
which commutes with $H_{\rm R}$ and is not a multiple of the identity.
If the entries of each $U^{(r)}$ are polynomials in $a^\dagger,a$
with spin matrix coefficients, we find that
\begin{equation}
 U^{(r)}_{ij}\in\mathbb C[H_{\rm R}]\qquad\text{for all }i,j,r .
 \label{mainresult}
\end{equation}
A condition on the algebra generated by one twisted trace
thus restricts every entry of the monodromy. In fact all numerical twists give commuting traces
with a common factor $f(u,H_{\rm R})$ carrying the spectral parameter,
as in (\ref{classify}) and (\ref{twotwists}). We need never assume
that $H_{\rm R}$ itself belongs to the transfer algebra. The auxiliary dimension can be any
finite integer. Both the leading matrix and the twist may be
singular. No factorisation into oscillator and spin matrices
is assumed.

What happens if we remove the polynomial restriction but insist that
the transfer algebra generate $H_{\rm R}$? The answer depends on
the space on which the entries act. On the finite particle space,
invariance under both the entries and their matrix adjoints gives
a separate polynomial in each parity. On the span of energy
eigenvectors two levels alone suffice to construct noncommuting
entries with exactly the desired trace. We give both results in
Section~\ref{sec:core}. The key step in Appendix~\ref{app:core}
is to show that an operator with finite rows and columns must
have finite bandwidth if it satisfies a nonzero polynomial
relation in left and right multiplication by $H_{\rm R}$.

How then do we find the energies? Usually one fixes $n$ and looks
for the zeros of $P_n$. Here we use the \emph{values} of all these
polynomials at fixed $g$ and $\Delta$ to construct two functions
$\Z_p(x)$ whose zeros are the shifted energies $x_{n,p}$.
We need two lists,
\begin{equation}
 b_j=\Delta e^{-X/2}\frac{P_j(X,Y)}{(j!)^2},\qquad
 d_j=\Delta e^{X/2}\frac{P_j(-X,Y)}{(j!)^2},\qquad j=0,1,\ldots .
 \label{weights}
\end{equation}
The change of sign of $X$ is made in the formula only. The second
list arises on interchanging the two off-diagonal fields in an
auxiliary linear problem.

With $a_j=j+1/2$ attach the weights $b_jL^{a_j}$ and $d_jL^{a_j}$
to the two sets of indices of the Cauchy matrix $C_{ij}=1/(i+j+1)$.
Let $B,D$ be the diagonal matrices of weights. For $0<L<1$ the central determinant
of the associated Toda lattice \cite{Toda,Kajiwara} is
\begin{equation}
 \det(I+BCDC)=(1+L)^Y .
 \label{introdet}
\end{equation}
All dependence on $g$ has disappeared. It reappears as soon as
we add a row and a column to the determinant. To reach $L=1$ we use the multipliers in (\ref{filter}) to continue
the sums. Direct truncation at this endpoint can give quite different
answers, as Fig.~\ref{fig:rate} illustrates. At $L=1$ a single spectral insertion gives
the two parity functions $\Z_p(x)$. Two insertions give functions
$T_k(x)$ such that
\begin{equation}
 T_1(x)\Z_p(x+1)+T_1(x+1)\Z_p(x-1)=T_2(x+1)\Z_p(x).
 \label{TQ}
\end{equation}
Equation (\ref{TQ}) relates values of a function at energies one
oscillator quantum apart. It does not require the levels themselves
to be equally spaced. We call it a scalar Baxter equation.

Given two functions one can always form such an identity by taking
minors, though the minors may all vanish. Here we can calculate
$T_1,T_2$ from (\ref{weights}) \emph{before} finding either parity
function. The equation is the same for both parities. After removing
the gamma factors, the behaviour at large negative energy
(\ref{normal}) selects the solution for each parity.

Our normalisation of Braak's functions $G_p$ is
\begin{equation}
 F_p(x)=2^x e^{-X/2}G_p(x),\qquad \Z_p(x)=F_p(x)/\Gamma(-x).
 \label{Z}
\end{equation}
The inverse gamma completion and its relation to the parity spectral
determinants were given by Reyes-Bustos and Wakayama
\cite[Theorem 4.5 and Corollary 4.6]{RW}. The exponential factor in
(\ref{Z}) matters in the difference equation. Related approaches
to the spectrum use limits of orthogonal polynomials \cite{Moroz}
and a Painlev\'e~V tau function \cite{Carneiro}. A Fredholm
determinant obtained by resolving the spin channels also separates
into parity factors \cite{Asadi}. Spectral functions
also occur in the correspondence between ordinary differential
equations and integrable models \cite{DT}.

For a finite calculation we use the first $N$ weights in each list
to construct two polynomials of degree $N$ in $x$, one for each parity.
At every cutoff for which the construction is defined, their common
zeros are precisely the Juddian levels of index below $N$ (\ref{gcd}).
After normalisation the approximations converge geometrically on
compact sets of energies, including the exceptional energies
(\ref{rate}). In particular each fixed level can be found to arbitrary
accuracy by increasing $N$.

Where does the Yang-Baxter relation enter? We use a conventional
inhomogeneous spin-1 XXX chain. Think of the two parities as
two ways of closing the auxiliary spin line. Each closure gives
a commuting family of transfer matrices. We use a matrix element
between two states of the chain. Changing the closure changes
the parity while leaving both states fixed.

The difficulty appears when we ask the same states to give the
coefficients of (\ref{TQ}). A matrix element of a product need
not equal the product of the two matrix elements. The original
oscillator grid prevents the required ordered products from having
the prescribed values at generic parameters. At every admissible
cutoff $N\ge4$ we can instead use $N$ sites with spacing three in
units of the Baxter step. Only the right state changes with $g,\Delta$.
At generic parameters neither spacing one nor spacing two works
in any site order on a uniform grid starting at zero.

For the unit shift the two auxiliary spins combine into a triplet
and a singlet. The transition from the triplet to the singlet
gives the mixed minor of the two parity functions. This explains
why we need both closures. The Rabi energies are zeros of the
limiting functions. They are not transfer-matrix eigenvalues in
this construction.

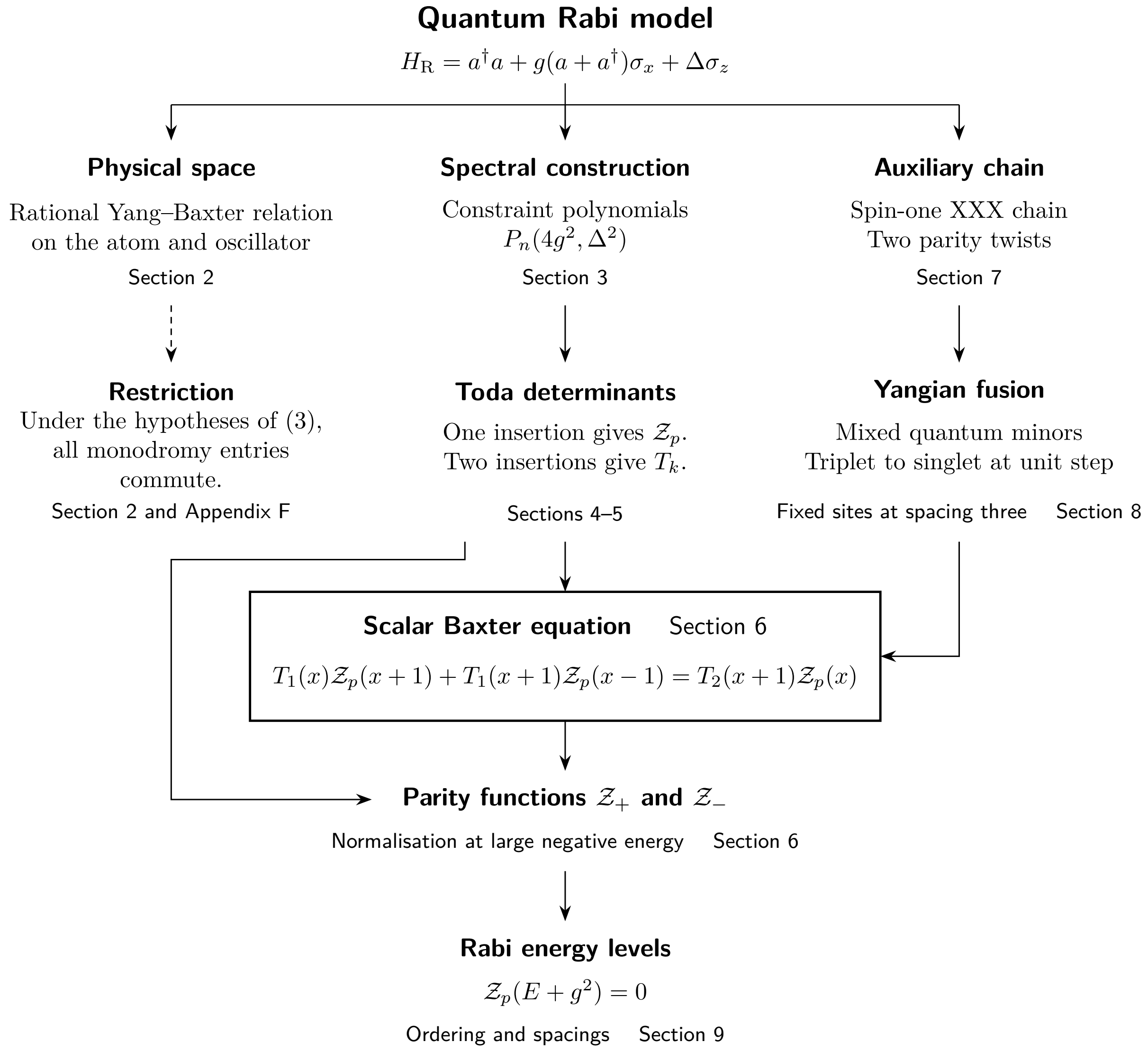
\begin{figure}[!ht]
\centering
% The standalone figure and the paper share this drawing.
% The paper supplies linked section numbers. Standalone numbers follow v14b.
\begingroup
\providecommand{\roadref}[2]{#2}
\begin{tikzpicture}[
 x=1mm,y=1mm,
 every node/.style={inner sep=0pt,outer sep=0pt,align=center},
 body/.style={font=\fontsize{9.6}{11.7}\selectfont},
 title/.style={font=\sffamily\bfseries\fontsize{10.2}{12}\selectfont},
 tag/.style={font=\sffamily\fontsize{8.5}{10.3}\selectfont},
 flow/.style={line width=.55pt,-{Stealth[length=2.2mm,width=1.6mm]}},
 limit/.style={flow,dash pattern=on 2.6pt off 2pt},
 rule/.style={line width=.48pt}]
\node[font=\sffamily\bfseries\fontsize{12}{14}\selectfont] at (0,0) {Quantum Rabi model};
\node[body] at (0,-6) {$H_{\rm R}=a^\dagger a+g(a+a^\dagger)\sigma_x+\Delta\sigma_z$};
\draw[rule] (-55,-12) -- (55,-12);
\draw[rule] (0,-9) -- (0,-12);
\foreach \x in {-55,0,55} {\draw[flow] (\x,-12) -- (\x,-17);}
\node[title] at (-55,-21) {Physical space};
\node[title] at (0,-21) {Spectral construction};
\node[title] at (55,-21) {Auxiliary chain};
\node[body] at (-55,-29) {Rational Yang--Baxter relation\\on the atom and oscillator};
\node[body] at (0,-29) {Constraint polynomials\\$P_n(4g^2,\Delta^2)$};
\node[body] at (55,-29) {Spin-one XXX chain\\Two parity twists};
\node[tag] at (-55,-36) {Section \roadref{sec:physical}{2}};
\node[tag] at (0,-36) {Section \roadref{sec:finite}{3}};
\node[tag] at (55,-36) {Section \roadref{sec:spin}{7}};
\draw[limit] (-55,-40) -- (-55,-48);
\draw[flow] (0,-40) -- (0,-48);
\draw[flow] (55,-40) -- (55,-48);
\node[title] at (-55,-52) {Restriction};
\node[body] at (-55,-60) {Under the hypotheses of (\roadref{mainresult}{3}),\\all monodromy entries\\commute.};
\node[tag] at (-55,-69) {Section \roadref{sec:physical}{2} and Appendix \roadref{app:core}{F}};
\node[title] at (0,-52) {Toda determinants};
\node[body] at (0,-60) {One insertion gives $\mathcal Z_p$.\\Two insertions give $T_k$.};
\node[tag] at (0,-69) {Sections \roadref{sec:toda}{4}--\roadref{sec:limit}{5}};
\node[title] at (55,-52) {Yangian fusion};
\node[body] at (55,-60) {Mixed quantum minors\\Triplet to singlet at unit step};
\node[tag] at (55,-69) {Fixed sites at spacing three \quad Section \roadref{sec:global}{8}};
\draw[flow] (0,-73) -- (0,-80);
\draw[flow] (-14,-73) -- (-14,-75.5) -| (-55,-109) -- (-27,-109);
\draw[flow] (55,-73) |- (44,-89);
\draw[line width=.92pt] (-44,-80) rectangle (44,-98);
\node[title] at (0,-85) {Scalar Baxter equation \quad \normalfont\sffamily\small Section \roadref{sec:shift}{6}};
\node[body] at (0,-92) {$T_1(x)\mathcal Z_p(x+1)+T_1(x+1)\mathcal Z_p(x-1)=T_2(x+1)\mathcal Z_p(x)$};
\draw[flow] (0,-98) -- (0,-105);
\node[title] at (0,-109) {Parity functions $\mathcal Z_+$ and $\mathcal Z_-$};
\node[tag] at (0,-115) {Normalisation at large negative energy \quad Section \roadref{sec:shift}{6}};
\draw[flow] (0,-119) -- (0,-126);
\node[title] at (0,-130) {Rabi energy levels};
\node[body] at (0,-136) {$\mathcal Z_p(E+g^2)=0$};
\node[tag] at (0,-142) {Ordering and spacings \quad Section \roadref{sec:order}{9}};
\end{tikzpicture}
\endgroup
\caption{The two uses of the rational Yang-Baxter relation.
The dashed arrow marks the restriction on the physical monodromy.
The solid arrows trace the spectral constructions. The auxiliary
chain represents the finite equations by boundary matrix elements.
In the fixed construction of Section~\ref{sec:three} the sites
are three Baxter steps apart.}
\label{fig:roadmap}
\end{figure}

Figure~\ref{fig:roadmap} summarises the connections. One can go
directly from the Toda determinants to the two parity functions,
or recover both functions from their common difference equation.
The fixed-chain construction is proved in
Appendices~\ref{app:three} and \ref{app:cert}.

\clearpage
\section{The Yang-Baxter question on the physical space}\label{sec:physical}

\subsection{The form of the monodromy matrix}

Let $\mathcal W$ denote the algebra of two by two matrices whose
entries are finite linear combinations of $(a^\dagger)^r a^s$.
All polynomial identities can be read on the finite particle space.
Take an auxiliary space $\mathbb C^l$ of any finite dimension and put
\begin{equation}
 R(z)=zI+\eta\,\mathsf P,\qquad
 U(u)=A+\frac{B}{u}+\frac{U^{(2)}}{u^2}+\cdots,\qquad
 t(u)=\tr_{\mathbb C^l}(G U(u)).
 \label{physicalT}
\end{equation}
Here $\eta\ne0$, $\mathsf P$ interchanges the auxiliary spaces,
$G$ is any constant numerical matrix and $A\ne0$. Every entry of
each coefficient of $U$ belongs to $\mathcal W$. We allow formal
series. An overall power of $u$ has been removed. In particular
$A$ need be neither invertible nor numerical. The relation
\begin{equation}
 R(u-v)U_1(u)U_2(v)=U_2(v)U_1(u)R(u-v)
 \label{physicalRTT}
\end{equation}
is the usual RTT relation \cite{MNO}. Since $\mathsf P$ commutes with
$G\otimes G$, it gives $[t(u),t(v)]=0$. For formal series one
may multiply by $R(v-u)$ before tracing over both auxiliary
spaces and cancel the scalar factor $\eta^2-(u-v)^2$.

We call the unital algebra generated by the coefficients of
$t(u)$ the transfer algebra $\mathcal T_G$. Our one condition on this algebra is that
it contain a nonscalar operator commuting with $H_{\rm R}$.
This is certainly the case if $H_{\rm R}$ belongs to $\mathcal T_G$.
It also suffices that just one nonscalar coefficient of $t(u)$
commute with $H_{\rm R}$. We shall find the complete form
\begin{equation}
 U(u)=f(u,H_{\rm R})\,M(H_{\rm R}).
 \label{classify}
\end{equation}
The matrix $M$ is independent of $u$. Its entries and each coefficient
of the scalar series $f$ are polynomials in $H_{\rm R}$. Conversely
every such product satisfies (\ref{physicalRTT}). To meet the
condition on $\mathcal T_G$, the series $f\tr(GM)$ must have a
nonscalar coefficient. For example
$U(u)=(1+H_{\rm R}/u)I$ reproduces the Hamiltonian in its
untwisted trace up to a factor. Such an insertion would work for any Hamiltonian.
The content of (\ref{classify}) is that the exchange algebra on the
physical space has no noncommuting realisation subject to the above
conditions.

One consequence will be useful in Section~\ref{sec:comparison}.
For any two numerical matrices $G_1,G_2$ put
$t_a(u)=\tr(G_a U(u))$. Once the hypothesis holds for the
original twist $G$, we have
\begin{equation}
 [t_1(u),t_2(v)]=0,\qquad
 t_1(u)t_2(v)-t_1(v)t_2(u)=0 .
 \label{twotwists}
\end{equation}
The first equality follows from commutativity of all the entries.
For the second, both traces contain the same factor $f(u,H_{\rm R})$
in (\ref{classify}). The argument applies in each parity separately
under the hypotheses of (\ref{coreform}). Neither of the two
new twists need generate the Hamiltonian.

\subsection{Commutators with the Rabi Hamiltonian}\label{sec:commH}

A feature of the oscillator is the relation $[a^\dagger a,a]=-a$.
We first ask whether any polynomial operator raises or lowers
the energy of the interacting system by a fixed amount.
In fact we shall show that if a finite dimensional subspace of
$\mathcal W$ is carried into itself by commutation with a nonconstant
polynomial in $H_{\rm R}$, every member of that subspace is a
polynomial in $H_{\rm R}$.

Interchange the spin axes for the calculation and write
\[
 H=a^\dagger a+g(a+a^\dagger)Z+\Delta S,\qquad
 Z=\diag(1,-1),\qquad S=\begin{pmatrix}0&1\\1&0\end{pmatrix}.
\]
The polynomial commutant of $H$ follows also from the work
on hidden symmetry \cite{MBB,RBW}. In Theorem 2.2 of \cite{RBW}
at zero bias the reflection used in that work is the oscillator
reflection $(-1)^{a^\dagger a}$. In the axes of (\ref{ham}), take
$Q=\sigma_z K$ for a commuting polynomial $K$. Then
$(-1)^{a^\dagger a}Q=\mathcal P K$ commutes with $H_{\rm R}$
and the result there gives $K\in\mathbb C[H_{\rm R}]$.
We need to control the action of the commutator outside its kernel.
For this purpose replace $(a^\dagger)^r a^s$ in a normally ordered
$K$ by $z^r w^s$. With $D=z\partial_z-w\partial_w$ the exact symbol
of the commutator is
\begin{equation}
 [H,K]=DK+g(z+w)[Z,K]+g(Z\partial_zK-(\partial_wK)Z)
                      +\Delta[S,K] .
 \label{symbol}
\end{equation}
For example $aK$ has symbol $wK+\partial_zK$. Subscripts on $K$
will denote its homogeneous parts, taken to vanish at negative degree.

Suppose $[H,K]=\lambda K$ and $K$ has degree $m$. The term of
degree $m+1$ makes $K_m$ diagonal. At degree $m$ the diagonal part
gives $DK_m=\lambda K_m$. Thus
\[
 K_m=z^r w^s\diag(c_1,c_2),\qquad r+s=m,\quad r-s=\lambda .
\]
The off-diagonal part gives
\[
 g(z+w)[Z,K_{m-1}]=-\Delta[S,K_m] .
\]
Setting $w=-z$ gives $c_1=c_2=c\ne0$, whence $K_{m-1}$ is
diagonal. For $m>0$ the diagonal part at degree $m-1$ now gives
\begin{equation}
 K_{m-1}=cgZ(\partial_z+\partial_w)z^r w^s .
 \label{nextsym}
\end{equation}
Indeed the weights of $D$ in degree $m-1$ omit $r-s$, so there is
no homogeneous term to add. The off-diagonal part at the same degree
requires $[S,K_{m-1}]$ to be divisible by $z+w$. At $w=-z$ the
derivative in (\ref{nextsym}) is $(-1)^s(r-s)z^{m-1}$.
Thus $r=s$. This holds also for $m=0$. We have proved
\begin{equation}
 [H,K]=\lambda K,\quad K\ne0
  \quad\Longrightarrow\quad \lambda=0,\quad K\in\mathbb C[H].
 \label{noladder}
\end{equation}
The last assertion follows by subtracting $cH^r$ and repeating.
Both $g$ and $\Delta$ were needed in the two divisibility tests.

There are no generalised eigenvectors of length two at zero either.
Suppose $[H,K]=Q(H)\ne0$ and let $e=2\deg Q$. If $\deg K>e$,
the two highest equations just used, at degrees $m+1,m$ with
$\lambda=0$, give $K_m=c(zw)^{m/2}I$. Subtracting $cH^{m/2}$
repeatedly reduces $\deg K$ to at most $e$. Take the spin trace in
degree $e$ of (\ref{symbol}). Only $D\tr K_e$ remains. Its coefficient
of $(zw)^{e/2}$ vanishes, whereas that of $\tr Q(H)$ is nonzero.

Now let $P$ have degree $d\ge1$ and leading coefficient $p_d$.
For $J=[H,K]\ne0$ of degree $j$, expansion of the commutator of
each power gives
\begin{equation}
 [P(H),K]_{j+2d-2}=d p_d(zw)^{d-1}J_j .
 \label{topP}
\end{equation}
This is its leading term since the leading symbol of $H$ is scalar.
In particular $P(H)$ and $H$ have the same commutant in $\mathcal W$.

For a finite dimensional invariant space it is convenient to
let $\mathcal L,\mathcal R$ denote left and right multiplication
by $H$. These operations commute. Their divided difference
\[
 D_P=\frac{P(\mathcal L)-P(\mathcal R)}{\mathcal L-\mathcal R}
\]
is a polynomial in the two operations. The calculation in
(\ref{topP}) applies to $D_P J$ for any $J\ne0$. Thus $D_P$
raises its degree by exactly $2d-2$. For a related result on inner
derivations in filtered algebras see \cite[Theorem 2.1]{Bavula}.
The associated graded algebra of $\mathcal W$ has zero divisors.
Here it is the scalar leading term of $H$ that gives the degree
increase.

Now
\[
 (\ad_{P(H)})^k K=D_P^k(\ad_H)^k K .
\]
On a finite dimensional invariant space the left side has bounded
degree. For $d>1$ the right side, whenever nonzero, has degree at
least $2k(d-1)$. Thus $(\ad_H)^k K$ eventually vanishes. The
exclusion of a Jordan chain at zero gives $[H,K]=0$. For $d=1$
the only possible eigenvalue on the space is zero by
(\ref{noladder}), and again each Jordan block has size one.
In either case every member of the space belongs to $\mathbb C[H]$.

\subsection{The first two coefficients suffice}

In components (\ref{physicalRTT}) reads
\begin{equation}
 (u-v)[U_{ij}(u),U_{kl}(v)]
 =\eta\{U_{kj}(v)U_{il}(u)-U_{kj}(u)U_{il}(v)\}.
 \label{physicalcomp}
\end{equation}
Choose a nonscalar member of $\mathcal T_G$ commuting with $H$.
By (\ref{noladder}) it is a nonconstant polynomial $P(H)$.
Every trace coefficient commutes with $P(H)$ and hence, by
(\ref{topP}), with $H$. Thus all trace coefficients are polynomials
in $H$ and at least one is nonconstant. The first two equations
at infinity are
\begin{align}
 [A_{ij},U_{kl}(v)]&=0,\notag\\
 [B_{ij},U_{kl}(v)]&=\eta\{U_{kj}(v) A_{il}-A_{kj}U_{il}(v)\}.
 \label{cov}
\end{align}
Every $A_{ij}$ commutes with $P(H)$, hence belongs to $\mathbb C[H]$.
If any $A_{ij}$ is nonconstant, all entries of $U$ commute with it
and so belong to $\mathbb C[H]$ too.

There remains the case of a numerical $A$. Contracting
(\ref{cov}) in two ways gives
\begin{align}
 [\tr(GB),U(v)]&=\eta\{U(v)GA-AGU(v)\},\notag\\
 [B_{ij},t(v)]&=\eta\{AGU(v)-U(v)GA\}_{ij}.
 \label{twoC}
\end{align}
At any one order in $v$ the entries of $U$ span a space of
dimension at most $l^2$. Since $A$ and $G$ are numerical, the
first equation in (\ref{twoC}) makes this space invariant under
commutation with $\tr(GB)$. This trace is a polynomial in $H$.
If nonconstant, its commutator vanishes on the space by the
preceding calculation. If constant, the same is immediate.

Thus $UGA=AGU$. The second equation in (\ref{twoC}) now shows
that each $B_{ij}$ commutes with $t(v)$ and hence with $P(H)$.
Consequently $B_{ij}$ is a polynomial in $H$. By (\ref{cov}) its
commutator preserves the same finite dimensional space, so this
commutator too vanishes. We obtain
$U_{kj}(v)A_{il}=A_{kj}U_{il}(v)$. Contracting $i,l$ with $G_{li}$
gives
\[
 U_{kj}(v)\tr(GA)=A_{kj}t(v).
\]
Some $A_{kj}$ is a nonzero number and $t(v)$ is nonscalar, so
$\tr(GA)\ne0$. All entries therefore belong to $\mathbb C[H]$.
At no stage was an inverse twist used.

With all entries in $\mathbb C[H]$, (\ref{physicalcomp}) implies
$U_{kj}(v)A_{il}=A_{kj}U_{il}(v)$. Divide $A$ by the greatest
common divisor of its entries to obtain $M$. A polynomial linear
combination of the entries of $M$ equals one. Taking this combination
in the proportionality relations gives (\ref{classify}) over
$\mathbb C[H]$ itself. Undoing the change of spin axes completes
the argument.

With the common divisor removed, $M$ is unique up to a constant
factor. For example $U(u)=(1+H_{\rm R}^2/u)I$ with $G=I$ gives
$\mathcal T_G=\mathbb C[H_{\rm R}^2]$, which does not contain
$H_{\rm R}$. At the other extreme, a scalar trace alone imposes
too little. For spin matrix units $E_{ij}$ the solution
$U_{ij}(u)=\delta_{ij}I+\eta E_{ji}/u$ has scalar untwisted trace
and noncommuting entries.

Only the first two coefficients of the monodromy occur in
(\ref{cov}). No common bound on the oscillator degrees at different
orders is needed. In (\ref{symbol}) the equations of degrees
$m+1,m,m-1$ determine the two leading components of $K$, with
$K_{m-2}$ eliminated at $w=-z$. The argument applies also on adding a bias
$\eps\sigma_x$ to (\ref{ham}). In the rotated axes the extra
commutator $\eps[Z,K]$ vanishes on the two diagonal terms used in
the calculation. The oscillator reflection in $\mathcal P$ lies
outside $\mathcal W$. We consider it in Section~\ref{n:sec:band}.
Section~\ref{n:app:factor} treats meromorphic dependence on $u$ and
gives a separate exclusion for two local factors in which the
oscillator entries need not be polynomials.

\subsection{Generating the Hamiltonian beyond polynomials}\label{sec:core}

Return to the unbiased spin one-half model. Write $\mathcal D_0$
for the finite linear span of the oscillator and spin basis and
$\Pi_p=(I+p\mathcal P)/2$. Suppose now that every coefficient of
every entry of $U$ and its matrix adjoint preserve $\mathcal D_0$.
Thus each row and column has finite support. The support need
have no uniform width. Suppose also that $H_{\rm R}\in\mathcal T_G$
by finite sums and products on this space. Then
\begin{equation}
 U(u)=\sum_{p=\pm1}\Pi_p f_p(u,H_{\rm R})M_p(H_{\rm R}).
 \label{coreform}
\end{equation}
Here the polynomial convention is that of (\ref{classify}) in
each sector. Even the first nonzero order may depend on $p$.
For instance take $G=I_2$ and
$U=(1+H_{\rm R}/u)(\Pi_+E_{11}+\Pi_-E_{22})$ with the ordinary
auxiliary matrix units. The two matrices in (\ref{coreform}) need
not agree.

We indicate where the extra work enters. Put $\mathsf L K=H_{\rm R}K$,
$\mathsf R K=KH_{\rm R}$. Sections~\ref{s:growth} and \ref{s:band} show that
\[
 F(\mathsf L,\mathsf R)K=0,\quad 0\ne F\in\mathbb C[x,y]
 \quad\Longrightarrow\quad
 K\in\mathbb C[H_{\rm R}]+\mathcal P\mathbb C[H_{\rm R}]
\]
for matrices with the two support conditions. The first step is to
deduce finite bandwidth. In the two Jacobi bases the relation gives
a recurrence for the columns. Applying the corresponding restriction
to the rows rules out unbounded growth of the bandwidth. The equations
on successive diagonals can then be reduced to the polynomial
calculation. Applying this result to commuting transfer coefficients
is only the first step of the exchange argument. One must still
exclude entries connecting the two sectors. Sections~\ref{s:five}--\ref{s:seven} give that argument, including the singular leading cases.

The generation condition can be relaxed to the presence of a
conserved member nonconstant on \emph{each} parity sector.
The last qualification matters. Let $p\ne q$ and put
$V=\Pi_p\sigma_x\Pi_q$, $S_p(u)=\Pi_p(u-H_{\rm R})^{-1}$
as a series at infinity. Then
\[
 U(u)=\begin{pmatrix}I-\eta S_p(u)&S_p(u)V\\0&0\end{pmatrix},
 \qquad G=\diag(1,0)
\]
satisfies (\ref{physicalRTT}) by the resolvent identity and
$VS_p=0$. Its trace generates all $\Pi_p H_{\rm R}^j$,
$j\ge0$, but is scalar on the other sector. The commutator
of the two top entries at $u,v$ is $-\eta S_p(u)S_p(v)V$.
Thus an infinite list of charges in one sector alone does
not imply (\ref{coreform}).

To see why the domain matters, take two normalised eigenvectors of
distinct energies $E_1,E_2$, put $e_{ij}=|i\rangle\langle j|$ on
their span and extend by zero. With $P=e_{11}+e_{22}$ put
\[
 c=(E_1+E_2-\eta)/2,\qquad D=H_{\rm R}(I-P)+cP,
 \qquad G=\eta^{-1}\diag(E_1-c,E_2-c).
\]
On the span of energy eigenvectors take
$U_{ij}(u)=\delta_{ij}(uI+D)+\eta e_{ji}$, suppressing a common
factor $1/u$. This is the shifted permutation solution on the pair
and an auxiliary scalar on its complement. Since $\tr G=1$,
\[
 t(u)=uI+H_{\rm R},\qquad
 [U_{12}(u),U_{21}(v)]=\eta^2(e_{22}-e_{11}).
\]
The nonzero links of the oscillator recurrence preclude a
finite-support eigenvector. The matrix units therefore fail the
invariance requirement. This construction already uses two
eigenstates and gives no prescription for finding them.

\subsection{Higher spin}

The same calculation applies on a fixed irreducible spin sector of
the Dicke model. More generally, consider
\begin{equation}
 H=a^\dagger a+(a+a^\dagger)D_0+V_0 ,
 \label{dicke}
\end{equation}
where $D_0$ is diagonal with distinct entries and $V_0$ is a
constant Hermitian matrix. Suppose there are at least two spin
states and the graph joining $i$ to $j$ when $(V_0)_{ij}\ne0$ is
connected. In (\ref{symbol}) replace $gZ,\Delta S$ by $D_0,V_0$.
Again $K_m$ is diagonal, with entries $c_i z^r w^s$. The first
divisibility test now gives $(V_0)_{ij}(c_i-c_j)=0$. Thus all $c_i$
are equal. The next term is (\ref{nextsym}) with $gZ$ replaced by
$D_0$. Since $[V_0,D_0]\ne0$, the second test gives $r=s$ as before.
The trace and monodromy arguments are unchanged. In the Dicke case
take $D_0$ proportional to $S^x$ in its eigenbasis and $V_0$ proportional
to $S^z$. The latter links successive weights. This gives
(\ref{classify}) for each spin $j>0$ with nonzero coupling and
splitting. No assertion about operators mixing different copies of a
spin representation is required.

\medskip
\noindent
The classification leaves open a different use of the same
exchange relation. We shall construct a spin chain for which the
two parity functions are obtained from the same boundary states
by changing the twist. The mixed commutator in (\ref{twotwists})
will then give their difference. To specify the states we first
need the values of the constraint polynomials, including those
at which there is no crossing.

\section{The finite polynomials and the parity functions}\label{sec:finite}

For each $n$, start afresh with $p_{-1}=0$, $p_0=1$ and put
\begin{equation}
 p_j=[Y+j(X-j)]p_{j-1}-Xj(j-1)(n+1-j)p_{j-2},\qquad
 P_n(X,Y)=p_n .
 \label{constraint}
\end{equation}
Here $1\le j\le n$ \cite{Kus,KRW}. In particular
\[
 P_0=1,\qquad P_1=Y+X-1,\qquad
 P_2=(Y+2X-4)(Y+X-1)-2X .
\]
To calculate the polynomials of degree $N$ in $x$, keep
$0\le j<N$ and use the following positive multipliers,
\begin{align}
 w_*&=3-2\sqrt2,\qquad \rho_{0,N}=1,\notag\\
 \rho_{j,N}&=4^j\sum_{\ell=j}^{N-1}
        \binom{\ell+j-1}{\ell-j} w_*^\ell,\qquad 1\le j<N .
 \label{filter}
\end{align}

For the finite calculation at $L=1$ put
\[
 B=\diag(B_j),\quad D=\diag(D_j),\qquad
 B_j=\rho_{j,N}b_j,\quad D_j=\rho_{j,N}d_j .
\]
The origin of the multipliers will be apparent in
Section~\ref{sec:limit}. Put $e=(1,\ldots,1)^t$,
$\lambda=x+1/2$, $c_\lambda=((\lambda-a_i)^{-1})_{i=0}^{N-1}$ and
\begin{align}
 C_{ij}&=\frac1{a_i+a_j},\qquad \Th_N=\det(I+BCDC),\qquad
 M=(I+BCDC)^{-1}B,\label{M}\\
 Q_\lambda&=c_\lambda^tMe,\qquad H_\lambda=1+c_\lambda^tMCDe,\qquad
 K(\lambda,\mu)=c_\lambda^tM c_\mu .\label{matrix}
\end{align}
Here and below $t$ as a superscript denotes transposition. Whenever
$\Th_N\ne0$ form
\begin{align}
 F_{p,N}(x)&=H_\lambda-pQ_\lambda,\qquad
 q_{p,N}(x)=\prod_{i<N}(i-x)F_{p,N}(x),\notag\\
 \Z_{p,N}(x)&=\frac{q_{p,N}(x)}{\Gamma(N-x)}
            =\frac{F_{p,N}(x)}{\Gamma(-x)} .\label{amp}
\end{align}
At a pole take the product before evaluating. For instance at $N=1$
we have $\Th_1=1+Y$ and $q_{p,1}(x)=-x-b_0(d_0-p)/(1+Y)$.
Only one matrix inversion is needed for the two polynomials.

For fixed $g,\Delta>0$, any $w_*<q<1$ and any compact set
$\mathcal C$ of complex energies, we shall prove
\begin{equation}
 \Th_N=2^Y+O(q^N),\qquad
 \sup_{x\in\mathcal C}|\Z_{p,N}(x)-\Z_p(x)|=O_{\mathcal C,q}(q^N).
 \label{rate}
\end{equation}
Call a cutoff admissible when $\Th_N\ne0$. In particular every
sufficiently large cutoff is admissible. The ordering of the
factors in Section~\ref{sec:response} requires a separate check.
Each fixed level of either parity is approached by a unique nearby
real root of the corresponding polynomial with the same error bound.
This assertion is local in energy. At small $N$ even a nonreal pair
of roots is possible.

\subsection{The two columns}

First allow arbitrary diagonal weights with $\Th_N\ne0$. Use a bar
to interchange the lists, with no complex conjugation. The matrix
\begin{equation}
 \M(\lambda)=(m_1(\lambda),m_2(\lambda))=
 \begin{pmatrix}\bar H_{-\lambda}&Q_\lambda\\
                -\bar Q_{-\lambda}&H_\lambda\end{pmatrix}
 \label{columns}
\end{equation}
solves the discrete Riemann-Hilbert problem \cite{Borodin,BB}
\begin{equation}
 m_2(\lambda)=e_2+\sum_i\frac{B_i m_1(a_i)}{\lambda-a_i},
 \qquad
 m_1(\lambda)=e_1+\sum_j\frac{D_j m_2(-a_j)}{\lambda+a_j}.
 \label{RH}
\end{equation}
Here $e_1,e_2$ are the two coordinate vectors. To verify this,
evaluate each column at the sites of the other. For the row
$r_p=(-p,1)$ the values $s_i=r_pm_1(a_i)$ and $t_j=r_pm_2(-a_j)$
satisfy
\begin{equation}
 \begin{pmatrix}I&-CD\\ CB&I\end{pmatrix}\binom{s}{t}
 =\binom{-pe}{e},\qquad
 F_{p,N}(x)=1+\sum_{i<N}\frac{B_i s_i}{x-i}.
 \label{block}
\end{equation}
Elimination gives (\ref{matrix}) since $Bs=M(CDe-pe)$.
The determinant of the block matrix is $\Th_N$.

At each possible pole the residue of one column is proportional
to the other. Hence $\det\M$ has no poles and, from its value at
infinity,
\begin{equation}
 \bar H_{-\lambda}H_\lambda+\bar Q_{-\lambda}Q_\lambda=1 .
 \label{unimod}
\end{equation}
At a site $\sigma$ of weight $w$ put $(a,b)=(1,2)$ for a positive
site and $(2,1)$ for a negative site. With $E_{ab}=e_ae_b^t$ the matrix
$\M(\lambda)(I-wE_{ab}/(\lambda-\sigma))$ is regular there and still
has determinant one. Thus $m_a(\sigma)\ne0$. At $a_i$ the residue of
$m_2$ vanishes precisely when $B_i=0$, in which case its regular value
is nonzero. Elsewhere $m_2$ cannot vanish, including at a negative
site. The rows $r_+$ and $r_-$ are independent. Consequently, for the
weights (\ref{filter}), the monic common divisor is exactly
\begin{equation}
 \gcd(q_{+,N},q_{-,N})
 =\prod_{\substack{0\le i<N\\P_i(X,Y)=0}}(x-i).
 \label{gcd}
\end{equation}
Each common factor occurs once in the divisor. The automatic zeros
of $1/\Gamma(N-x)$ at $x=N,N+1,\ldots$ belong to the completion
only.

\subsection{The resultant}

The kernel $K$ is symmetric, since $M^{-1}=B^{-1}+CDC$ for invertible
$B$. With $A=\diag(a_i)$ we have $AC+CA=ee^t$, whence
\[
 AM-MA=M(CDe e^t-ee^tDC)M .
\]
By continuity both conclusions hold at zero weights. Multiplication
on the left and right by $c_\lambda^t,c_\mu$ gives
\begin{equation}
 (\mu-\lambda)K(\lambda,\mu)=Q_\lambda H_\mu-H_\lambda Q_\mu .
 \label{kernel}
\end{equation}
Write $\pi(x)=\prod_{i<N}(x-i)$, $\ell_i(x)=\pi(x)/(x-i)$,
$f_p(x)=\pi(x)F_{p,N}(x)=(-1)^Nq_{p,N}(x)$ and $\mu=y+1/2$.
The B\'ezoutian of these two monic polynomials is therefore
\begin{equation}
 \frac{f_+(x)f_-(y)-f_-(x)f_+(y)}{x-y}
     =2\ell(x)^t M\ell(y) .
 \label{bez}
\end{equation}
Define $\R_N=\res_x(f_+,f_-)=\prod_{f_+(z)=0}f_-(z)$, counting
multiplicity. This is also the resultant of the two polynomials $q_{\pm,N}$.

Take the determinant of the coefficient matrix in the powers
$1,x,\ldots,x^{N-1}$ and the corresponding powers of $y$.
On the right it is $2^N\det M\prod_{i<j}(j-i)^2$, as is seen by
evaluating the $\ell_i$ at the integers. On the left evaluate at
the roots $z_i$ of $f_+$, assumed for the moment to be distinct.
The resulting matrix is diagonal with entries $f_+'(z_i)f_-(z_i)$.
Dividing by the squared Vandermonde gives $(-1)^{N(N-1)/2}\R_N$.
Continuity includes repeated roots. Since $\det M=\det B/\Th_N$,
\begin{equation}
 \Th_N\R_N=(-1)^{N(N-1)/2}\,2^N\prod_{i<N}(i!)^2 B_i .
 \label{resgen}
\end{equation}
For the Rabi weights the factorials cancel and we obtain
\begin{equation}
 \Th_N\R_N=(-1)^{N(N-1)/2}(2\Delta e^{-X/2})^N
             \prod_{i<N}\rho_{i,N}P_i(X,Y).
 \label{resfinal}
\end{equation}
Thus all the dependence of the resultant on the reflected
weights is in the denominator $\Th_N$.

\subsection{The two parity functions}\label{sec:parity}

In the Bargmann representation $a^\dagger=z$, $a=d/dz$. In the basis
which diagonalises $\sigma_x$, the equations for the two components are
\begin{equation}
 (z+g)\psi_1'=(E-gz)\psi_1-\Delta\psi_2,\qquad
 (z-g)\psi_2'=(E+gz)\psi_2-\Delta\psi_1 .
 \label{barg}
\end{equation}
Put
\begin{equation}
 t=\frac{z+g}{2g},\qquad L=\frac{t}{1-t},\qquad
 h=t(1-t),\qquad \pd=L\frac{d}{dL}=h\frac{d}{dt}.
 \label{t}
\end{equation}
The left singularity is at $t=0$. The parity test is at $t=1/2$,
or $L=1$. For $x\notin\N$ write the regular solution at the left as
\[
 \binom{\psi_1}{\psi_2}=e^{-gz}\sum_{j\ge0}\binom{\alpha_j}{\beta_j}t^j .
\]
On setting $\beta_{-1}=0$, $\beta_0=1$ we find
\begin{equation}
 (x-j)\alpha_j=\Delta \beta_j,\qquad
 (j+1)\beta_{j+1}=(j-x+X)\beta_j-X\beta_{j-1}+\Delta \alpha_j .
 \label{B}
\end{equation}
These are the displaced oscillator recursions in the normalisation
appropriate to the interval $0\le t\le1/2$ \cite{Braak,review}.

For the spectral parameter and the two components of the auxiliary problem
we use
\begin{align}
 \lambda&=x+\tfrac12,\qquad a_n=n+\tfrac12,\notag\\
 Q_\lambda&=\sqrt L\,e^{-X/2}(1-t)^{-x}\sum_{j\ge0} \alpha_j t^j,\qquad
 H_\lambda=e^{-Xt}(1-t)^{-x}\sum_{j\ge0} \beta_j t^j .
 \label{QH}
\end{align}
The subscript $\lambda$ on $H$ distinguishes this component from the
Hamiltonian. At $L=1$ the two prefactors are equal. The equation
$\psi_2(0)=p\psi_1(0)$ expresses parity at the midpoint.
Consequently $F_p(x)=(H_\lambda-pQ_\lambda)|_{L=1}$ with the
normalisation (\ref{Z}). We use the same letters as in (\ref{matrix})
since these functions will be obtained as limits of those expressions.

For $x\notin\N$ the midpoint condition continues the regular solution
to the other singularity by reflection. An entire solution has at most
exponential growth, since the coefficient matrix of (\ref{barg}) is bounded
outside a disc. This suffices for the Bargmann norm. At $x=n\in\N$ the
only obstruction in (\ref{B}) is $\Delta \beta_n(n)$. If it is nonzero,
the pole of the regular solution is simple and its residue spans the local
analytic line. Multiplication by $1/\Gamma(-x)$ selects this line. If the
obstruction vanishes, both local solutions are analytic at each singularity
and both completed functions vanish. This is the Juddian doublet.
At $n=0$ the obstruction is always nonzero since $\beta_0=1$. Negative integers
are ordinary arguments of (\ref{B}).

When the obstruction is nonzero the analytic line still has to
satisfy the midpoint test. It can give a level of one parity, or
neither parity. We give the precise test in Section~\ref{sec:reflect}.

\subsection{The residues}

At $x=n$ put $v_j=j!n!\beta_j/(n-j)!$, $0\le j\le n$.
Equation (\ref{B}) gives
\[
 v_{j+1}=[Y+(n-j)(X-n+j)]v_j-Xj(n-j)(n-j+1)v_{j-1}.
\]
This is the determinant recursion (\ref{constraint}) in reverse order.
Consequently
\begin{equation}
 \beta_n(n)=P_n(X,Y)/(n!)^2 .
 \label{Bn}
\end{equation}

Direct substitution in (\ref{QH}) gives the particularly simple system
\begin{align}
 \pd Q_\lambda&=\lambda Q_\lambda-uH_\lambda,\qquad
 \pd H_\lambda=vQ_\lambda,\qquad H_\lambda(0)=1,\label{linear}\\
 u&=\Delta\sqrt h\, e^{X(t-1/2)},\qquad
 v=\Delta\sqrt h\, e^{-X(t-1/2)} .
 \label{uv}
\end{align}
The required branch has $Q_\lambda/\sqrt L$ and $H_\lambda$ analytic
at zero. At $\lambda=a_n$ the first possible term of the residue of
$Q_\lambda$ is $b_n L^{a_n}$,
with $b_n$ as in (\ref{weights}). Indeed the residue of $\alpha_n$ is
$\Delta \beta_n(n)$. Interchanging $u$ and $v$ amounts to replacing $X$
by $-X$. The corresponding residue gives $d_n$.

\subsection{Simplicity within a parity}

We record a detail about multiplicity needed in using (\ref{rate}).
The operator (\ref{ham}) is self-adjoint on the number-operator
domain and has compact resolvent, since the interaction is relatively
bounded with relative bound zero and relatively compact. In each
parity its Jacobi matrix has nonzero links, so an eigenvector is
determined by its first entry. We also need simplicity of the
\emph{zeros} in the particular normalisation (\ref{Z}).

Let $U(x,z)$ be the left spinor divided by $\Gamma(-x)$ and
let $V_p(x,z)$ be the solution with value $(1,p)^t$ at $z=0$.
The latter satisfies parity by uniqueness. The determinant of these
columns at zero is a nonvanishing factor times $\Z_p(x)$. Both
columns are analytic in $x$ near any fixed $x_0$ at the midpoint,
by (\ref{B}) and ordinary continuation. At a resonance one can
first apply the majorant of Appendix~\ref{app:kernel} on a small
circle about $x_0$. After multiplication by $1/\Gamma(-x)$ each
coefficient is regular inside. Cauchy's formula then gives local
uniform convergence there, also for the energy derivative. If $U(x_0,\cdot)\ne0$ and
$\Z_p$ has a double or higher zero there, we may choose an analytic
scalar $c(x)$ so that $V_p-cU$ vanishes through first order in
$x-x_0$ at the midpoint. The differential equation then gives the
same agreement on the left. In particular $\partial_xV_p(x_0,z)$
is regular at $-g$.

At a Juddian point $x_0=n$ write $U=(x-n)\widetilde U$. The spinor
$\widetilde U$ is regular on the left and nonzero there as a solution,
by $\beta_0=1$ and removal of the single obstruction. A multiple zero
would imply $V_p(n,z)=c\widetilde U(n,z)$. Then
$\partial_x V_p-c\partial_x\widetilde U$ at $n$ solves the homogeneous
equation. Every homogeneous solution is regular at $-g$ in this case,
so again $\partial_x V_p$ is regular there.

By parity the derivative is regular also at $g$. The combined
system for $V_p$ and its derivative has bounded coefficients at
infinity. Hence these entire spinors are of exponential type and
belong to the number-operator domain. But
\begin{equation}
 (H_{\rm R}-E_0)\partial_xV_p(x_0,\cdot)=V_p(x_0,\cdot),
 \qquad E_0=x_0-g^2 ,
 \label{jordan}
\end{equation}
contradicts self-adjointness on taking the inner product with $V_p$.
Thus every zero in a given parity is simple, including each member
of a doublet.

\section{The Toda lattice}\label{sec:toda}

Take finite subsets $I,J$ of $\N$, including the empty set. Define
\begin{equation}
 \Vd(I)=\prod_{\substack{i,i'\in I\\i<i'}}(i'-i),\qquad
 R(I,J)=\frac{\Vd(I)\Vd(J)}{\prod_{i\in I,j\in J}(a_i+a_j)},\qquad
 B_{ii}=b_iL^{a_i},\quad D_{jj}=d_jL^{a_j}.
 \label{basic}
\end{equation}
Here $B_{ii},D_{jj}$ are entries of the diagonal matrices $B,D$. For
$s\in\mathbb Z$ set
\begin{equation}
 \tau_s=\sum_{|I|-|J|=s}
 R(I,J)^2\prod_{i\in I} B_{ii}\prod_{j\in J} D_{jj}.
 \label{taus}
\end{equation}
A spectral insertion at $\lambda$ multiplies the summand by
\begin{equation}
 f_\lambda(I,J)=
 \frac{\prod_{j\in J}(\lambda+a_j)}
      {\prod_{i\in I}(\lambda-a_i)} .
 \label{factor}
\end{equation}
We write $\tau_s[\lambda_1,\ldots,\lambda_l]$ when all $l$ factors are
included. These functions are symmetric in the arguments.

The identities below may first be read as power series in $\sqrt L$.
Each coefficient involves a finite sum and the lowest possible power is
$L^{s^2/2}$. For the weights (\ref{weights}) the sums converge absolutely for $0<L<1$ away from the
insertion poles, as shown in Appendix~\ref{app:series}. At $L=1$
we shall use the central functions (\ref{seeds}) and the inserted
expressions (\ref{insert}) and (\ref{many}), obtained by continuation.

For any fixed list of insertions, suppressed in the formula, we have
\begin{equation}
 \tau_s\pd^2\tau_s-(\pd\tau_s)^2=\tau_{s+1}\tau_{s-1}.
 \label{Toda}
\end{equation}
This is a formal identity for arbitrary $b_i,d_j$. With no
insertions and the Rabi weights
(\ref{weights}) we find the three central functions explicitly,
\begin{equation}
 \tau_0=(1+L)^Y,\qquad
 \frac{\tau_1}{\tau_0}=\Delta\sqrt h\,e^{X(t-1/2)},\qquad
 \frac{\tau_{-1}}{\tau_0}=\Delta\sqrt h\,e^{-X(t-1/2)} .
 \label{seeds}
\end{equation}

\subsection{A finite determinant}

Restrict the indices to $0,\ldots,N-1$. Use the $2N$ sites $\pm a_i$
and let $S$ be the set of negative sites. For the moment take the
weights to be nonzero and put
\[
 \omega_{a_i}=\frac{B_{ii}}{\prod_{c\in S}(a_i-c)^2},\qquad
 \omega_{-a_j}=\frac{1}{D_{jj}\prod_{c\in S\setminus\{-a_j\}}(-a_j-c)^2}.
\]
The moments $\mu_k=\sum_c\omega_c c^k$ satisfy $\pd\mu_k=\mu_{k+1}$.
By the Cauchy-Binet formula
\[
 \mathcal H_m=\det[\mu_{i+j}]_{i,j=0}^{m-1}
   =\sum_{|A|=m}\Vd(A)^2\prod_{c\in A}\omega_c ,
\]
where $\Vd(A)$ is the Vandermonde of the sites chosen. Divide
$\mathcal H_{N+s}$ by the summand for $A=S$ in $\mathcal H_N$.
Let $I$ specify the positive sites present and $J$ the negative sites
omitted. The factors between positive and retained negative sites
cancel. The result is precisely (\ref{taus}) with cutoff $N$.

Only the last column of the determinant contributes on differentiation.
For the second derivative one can then differentiate the rows.
The Jacobi identity for the last two rows and columns of $\mathcal H_{m+1}$
gives
\[
 \mathcal H_m\pd^2\mathcal H_m-(\pd\mathcal H_m)^2
       =\mathcal H_{m+1}\mathcal H_{m-1}.
\]
The divisor used above is a constant times a power of $L$. This proves
(\ref{Toda}). Absorbing (\ref{factor}) into the weights gives the same
result with insertions. After division the identities are polynomial in
the original weights and include zero weights. Letting $N$ increase proves
each coefficient of the infinite identity.

This is the moment determinant construction of the Toda lattice
\cite{Kajiwara,Adler,Takasaki}. To see the usual Miwa shift, multiply a
moment weight at $c$ by $\exp(\sum_{r\ge1}t_r c^r)$.
The replacement $t_r\mapsto t_r+1/(r\lambda^r)$ multiplies that weight
by $(1-c/\lambda)^{-1}$. After division by the negative-site summand
one obtains $\lambda^s f_\lambda(I,J)$. Only the finite rational factor
(\ref{factor}) is needed here.

\subsection{Three central determinants}\label{sec:cauchy}

At a finite cutoff use (\ref{M}) and (\ref{matrix}) with
$B_i=b_i L^{a_i}$ and $D_i=d_i L^{a_i}$. For the moment the
coefficients $b_i,d_i$ are arbitrary. The indices are again
$0,\ldots,N-1$. The multipliers in (\ref{filter}) are reserved
for the final evaluation. With cutoff labels suppressed, we have
\begin{equation}
 \tau_0=\det(I+BCDC),\qquad
 \tau_1/\tau_0=e^t M e,\qquad \tau_{-1}/\tau_0=e^t\bar M e .
 \label{three}
\end{equation}
For the first identity expand by principal minors and use the Cauchy
determinant formula. For the second take the coefficient of $\eta$ in
$\det(I+BCDC+\eta B ee^t)$. In the expansion by minors the extra
column of the Cauchy matrix consists of ones. Its bordered determinant
squared is again $R(I,J)^2$, now with $|I|=|J|+1$. Interchange $B,D$
for the third identity.

Temporarily write $u=e^tMe$, $v=e^t\bar M e$. The identity $AC+CA=ee^t$ gives
\begin{equation}
 \pd M=MA-Me e^tDCM=AM-MCDe e^tM .
 \label{Md}
\end{equation}
One obtains (\ref{Md}) by differentiating $M^{-1}=B^{-1}+CDC$
at nonzero weights. The formulas extend by continuity. In addition,
$\pd(MCDe)=vMe$ by the first expression in (\ref{Md})
and $\bar M=D-DCMCD$. Thus the first two functions in (\ref{matrix})
satisfy (\ref{linear}).
For the kernel one obtains
\begin{equation}
 \pd K(\lambda,\mu)=\mu K(\lambda,\mu)-Q_\lambda H_\mu .
 \label{divided}
\end{equation}
Its symmetry gives (\ref{kernel}) once again. None of these
formulas involves division by an individual Rabi weight.

\subsection{Identification by residues}

It remains to show that the two meanings of $u,v$ agree. Expand
$u=\sqrt L\sum u_jL^j$, $v=\sqrt L\sum v_jL^j$,
$Q_\lambda=\sqrt L\sum q_j(x)L^j$ and $H_\lambda=\sum h_j(x)L^j$.
Equation (\ref{linear}) gives $h_0=1$ and
\begin{align}
 (x-j)q_j(x)&=u_j+\sum_{i<j}u_i h_{j-i}(x),\notag\\
 jh_j(x)&=\sum_{i=0}^{j-1} v_i q_{j-i-1}(x) \qquad (j\ge1).
 \label{resrec}
\end{align}
The only possible poles of $h_j$ are at $0,\ldots,j-1$. Hence the
residue of $q_j$ at $x=j$ determines $u_j$ when the lower coefficients
of both fields have been found. Interchanging the fields determines $v_j$.

In (\ref{matrix}) the $j$th row of $M=B-BCDCB+\cdots$ starts with
$B_{jj}$ and all corrections have at least one further power of $L$.
The two residues are therefore $b_j,d_j$. These are exactly the
residues calculated from (\ref{B}) and (\ref{Bn}). Induction gives
(\ref{uv}) and identifies the regular solution. This argument works
unchanged when a residue is zero.

Finally (\ref{Toda}) at $s=0$ reads
\[
 \pd^2\log\tau_0=uv=Y\frac{L}{(1+L)^2}.
\]
Since $\tau_0=1+O(L)$, integration gives (\ref{seeds}).
For example, comparing coefficients of $L^{n+1/2}$ in $\tau_1$ gives
\begin{equation}
 \sum_{\substack{|I|=|J|+1\\ \sum_{i\in I}i+\sum_{j\in J}j+|J|=n}}
 Y^{|J|}R(I,J)^2
 \prod_{i\in I}\frac{P_i(X,Y)}{(i!)^2}
 \prod_{j\in J}\frac{P_j(-X,Y)}{(j!)^2}
 =(-1)^n L_n^{(-Y)}(X) ,
 \label{Lag}
\end{equation}
where $L_n^{(\alpha)}$ is the associated Laguerre polynomial.
Indeed the generating function on removing $\Delta e^{-X/2}\sqrt L$ is
$(1+L)^{Y-1}\exp[XL/(1+L)]$. The term with $J$ empty contains
$P_n(X,Y)$. All other terms involve lower indices. For instance
$P_2+YP_1=4L_2^{(-Y)}(X)$.

The central identity gives a second family of polynomial identities,
indexed by partitions. We give these in Section~\ref{n:app:part}.

\subsection{One and two insertions}\label{sec:transfer}

We now insert spectral arguments in the Toda determinants. The three
identities we require are
\begin{equation}
 H_\lambda=\frac{\tau_0[\lambda]}{\tau_0},\qquad
 Q_\lambda=\frac{\tau_1[\lambda]}{\tau_0},\qquad
 K(\lambda,\mu)=\frac{\tau_1[\lambda,\mu]}{\tau_0}.
 \label{insert}
\end{equation}
For the first, the insertion in (\ref{three}) replaces $B,D$ by
$(\lambda I-A)^{-1}B,(\lambda I+A)D$. Since
$C(\lambda I+A)=(\lambda I-A)C+ee^t$, the change in
$I+BCDC$ is $Bc_\lambda e^tDC$. The rank-one determinant identity
gives $H_\lambda$.

For the third identity take the coefficient of $\eta$ in
\[
 \det(I+BCDC+\eta Bc_\mu c_\lambda^t).
\]
On dividing by $\tau_0$ this is $c_\lambda^t M c_\mu$. In the two
Cauchy determinants the extra column of ones in the proof of
(\ref{three}) is replaced by $c_\mu$ and $c_\lambda$, respectively.
The two extra factors are $f_\mu$ and $f_\lambda$. This proves the
third identity. Multiplying by $\mu$ and letting $\mu$ tend to infinity
at finite cutoff gives the second.

More generally, for two lists $\Lambda=(\lambda_1,\ldots,\lambda_m)$
and $U=(\mu_1,\ldots,\mu_m)$,
\begin{equation}
 \frac{\tau_m[\Lambda,U]}{\tau_0}
   =\frac{\det[K(\lambda_i,\mu_j)]_{i,j=1}^m}
          {\Vd(\Lambda)\Vd(U)} .
 \label{many}
\end{equation}
Here $\Vd(\Lambda)=\prod_{i<j}(\lambda_j-\lambda_i)$.
Replace the last rank-one perturbation by
$\eta B\sum_{j=1}^m c_{\mu_j}c_{\lambda_j}^t$ and take the coefficient
of $\eta^m$. The $m$ added columns give the indicated Vandermondes by
the Cauchy formula. In particular the quotient on the right of
(\ref{many}) is symmetric in \emph{all} $2m$ arguments. Repeated
arguments are understood by limits.

\subsection{Two boundary spectra of the Toda lattice}\label{sec:cut}

There is a useful way to see how the two parity spectra enter a
lattice whose sites do not depend on the coupling. At finite $N$
put $b=Me$, $h=MCDe$ and vary a scalar $r$ in
\begin{equation}
 J(r)=A-he^t+rbe^t,\qquad
 \det(\lambda I-J(r))=\prod_{i<N}(\lambda-a_i)
                     (H_\lambda-rQ_\lambda).
 \label{todapencil}
\end{equation}
This follows at once by taking the determinant of a rank-one
change of $\lambda I-A$. For $r=p$ and $\lambda=x+1/2$ the right
side is $(-1)^Nq_{p,N}(x)$. The commutator used in (\ref{kernel})
gives $J(r)M=MJ(r)^t$. No positivity is implied.
If $B_i=0$ the $i$th row of $M$ vanishes, by
$M=B(I+CDCB)^{-1}$. The corresponding row of $J(r)$ therefore
fixes the level $a_i$ for every boundary parameter. This gives
a matrix interpretation of the common factor in (\ref{gcd}).

For the connection with Toda assume temporarily that the moment
pivots in Section~\ref{sec:toda} are nonzero. In the monic
orthogonal polynomial basis let $J$ be the tridiagonal matrix of
multiplication by the site coordinate, with superdiagonal one and
subdiagonal $\beta_j=\mathcal H_{j+1}\mathcal H_{j-1}/\mathcal H_j^2$.
Write $J_R$ for its last $N$ rows and columns, $J_{R,2}$ for the
block left on deleting the first row and column of $J_R$, and
$\pi_\pm(\lambda)=\prod_{i<N}(\lambda\mp a_i)$.
Multiplying the weights by $(\lambda-c)^{-1}$ gives a ratio
of size $k$ moment determinants equal to
\[
 \det[(\lambda I-J)^{-1}]_{1:k,1:k}
 =\frac{\det(\lambda I-J_{k+1:2N,k+1:2N})}
        {\pi_+(\lambda)\pi_-(\lambda)} .
\]
Indeed changing both forms to the monic basis cancels the diagonal
norms. The equality then follows by complementary minors.
Division by the modified negative-site summand supplies
$\pi_-(\lambda)$. Taking $k=N,N+1$ in turn gives
\[
 \pi_+H_\lambda=\det(\lambda I-J_R),\qquad
 \pi_+Q_\lambda=u\det(\lambda I-J_{R,2}),\qquad u=\tau_1/\tau_0 .
\]
Thus $J_R+ru e_1e_1^t$ has the characteristic polynomial
(\ref{todapencil}). At a failed pivot (\ref{todapencil}) itself remains
valid whenever $\tau_0\ne0$, without constructing a tridiagonal basis.
In fact a common level in (\ref{gcd}) precludes a regular cut.
Let $\chi_j(\lambda)$ denote the trailing characteristic polynomial
of $J_R$ starting at row $j$, with $\chi_{N+1}=1$. The two monic polynomials in $\lambda$
are $\chi_1\mp u\chi_2$. For $u\ne0$ a common zero would give $\chi_1=\chi_2=0$
there. Writing $\alpha_j$ for the diagonal entries of $J_R$, we have
\[
 \chi_j=(\lambda-\alpha_j)\chi_{j+1}-\beta_{N+j}\chi_{j+2},
 \qquad 1\le j<N .
\]
If all internal links are nonzero this forces $\chi_{N+1}=0$,
a contradiction. For example, at $N=2$, $X=3/4$, $Y=1/4$,
we have $P_1=0$ but $\Th_2=5/4-3\rho_{1,2}/32
=1/8+3\sqrt2/4>0$. Thus (\ref{todapencil}) still applies.

For nonzero links a diagonal similarity makes the tridiagonal
block complex symmetric. Reconstruction of a finite Jacobi matrix
from two spectra differing in the first diagonal entry was
studied by Guseinov \cite{Guseinov}. Here the quantities we wish
to recover are the two lists on the original Cauchy grid.

The boundary motion leaves a whole sequence of determinants fixed.
Expand at infinity
\begin{equation}
 W_r(\lambda)=\frac{Q_\lambda}{H_\lambda-rQ_\lambda}
 =e^t(\lambda I-J(r))^{-1}b
 =\sum_{j\ge0}\nu_j(r)\lambda^{-j-1}.
 \label{boundaryW}
\end{equation}
The resolvent identity gives $\partial_r W_r=W_r^2$. The speed of
a simple pole is consequently its residue, by comparing the double
poles. Cancel the fixed common factor before identifying the
poles. A moving pole of the reduced function may still pass
through a common site. For $1\le m\le N$,
\begin{equation}
 \det[\nu_{i+j}(r)]_{i,j=0}^{m-1}
 =u^m\prod_{j=1}^{m-1}\beta_{N+j}^{m-j}
 =\tau_m/\tau_0 .
 \label{cutmom}
\end{equation}
In the right block the moments are $u$ times the first diagonal
entries of successive powers of $J_R+ru e_1e_1^t$. The first $m$
row and column iterates of the first coordinate form triangular
arrays on the first $m$ sites. Their diagonal products give the
first equality. The second telescopes since
$u=\mathcal H_{N+1}/\mathcal H_N$.
The equality of the outer members extends by rational continuation.
For the invariance itself put $V_r(z)=W_r(1/z)/z$. Then
\[
 V_r(z)=\frac{V_0(z)}{1-rzV_0(z)} .
\]
This is the INVERT transform with parameter $r$. The Hankel
invariance for the unit parameter is due to Layman
\cite[Theorem 2]{Layman}. Scaling the input and using homogeneity
gives the general case. Equation (\ref{cutmom}) identifies the
invariant with a ratio of the original Toda determinants.
One can also see independence of $r$ directly in (\ref{boundaryW}).
Changing $r$ adds only earlier iterates to each row $e^tJ(r)^i$
and column $J(r)^jb$.

For simple poles $\lambda_i$ of the reduced function the same determinant is therefore
\[
 \frac{\tau_m}{\tau_0}
 =\sum_{|I|=m}\Vd(\lambda_I)^2
       \prod_{i\in I}\frac{\partial\lambda_i}{\partial r}.
\]
The two choices $r=\pm1$ give two sets of moving levels for the
same determinant. Varying $r$ here keeps the Toda time fixed.
The finite sums do not justify an unregularised sum over the
infinite physical spectrum.

This also poses an inverse problem. Given the two labelled lists
of roots in the shifted variable $x$, the monic normalisation fixes
$f_+$ and $f_-$. Equation (\ref{bez}) then gives $M$, and the
residues of $H_\lambda$ give $h=MCDe$. If there is no common root,
\[
 De=C^{-1}M^{-1}h,\qquad B=(M^{-1}-CDC)^{-1}.
\]
For the Rabi weights $\rho_{0,N}=1$, so that
$X=\log(D_0/B_0)$ and $Y=B_0D_0$. At a common
root $M$ is singular by (\ref{bez}), so this reconstruction
no longer applies.

\section{Convergence at the physical point}\label{sec:limit}
The insertion formulas were obtained near $L=0$. To reach the
midpoint $L=1$ we continue the two weight series, then the
determinant, and finally its inverse. The order matters because
the finite determinants can vanish.

\subsection{Continuation of the two generating functions}

To work directly at $L=1$ we need more than the formal power
series. Write $r=L$, $\Phi=-Q_\lambda/(\Delta\sqrt r)$ and
\[
 a_\pm(r)=\frac1{1+r}\exp\left(\pm\frac{X(r-1)}{2(1+r)}\right).
\]
For fixed $x$ the equations (\ref{linear}) become
\begin{equation}
 r\Phi'=x\Phi+a_+H,\qquad H'=-Y a_-\Phi,\qquad H(0)=1 ,
 \label{ode}
\end{equation}
where $H=H_\lambda$ and the prime denotes $d/dr$. Consider
\[
 B_+(y)=\sum_{i\ge0}b_i y^i,\qquad B_-(y)=\sum_{i\ge0}d_i y^i .
\]
It is useful to give a direct argument. Define
\begin{align}
 V(r,y)&=a_+(y)+\int_y^r a_+(v)W(v,y)\dd v,\notag\\
 W(r,y)&=-Y\int_0^1 a_-(r t)V(rt,yt)\dd t .
 \label{Vol}
\end{align}
In (\ref{Vol}) $W$ is a scalar kernel. For real $r\ge0$ and
$y\in\Omega=\mathbb C\setminus(-\infty,-1]$ use straight paths.
Every iterate lies in the triangle with vertices $0,r,y$. If
$|a_\pm|\le M$ there, the term of order $j$ in successive
substitution for $V$ is bounded by
$M(|Y|M^2|r-y|)^j/j!$. This follows by integrating the previous
power of the length and observing that the next length is scaled
by a number in $[0,1]$. It proves local uniform convergence and
analyticity in $y$.

For $\Re x<0$ the solution is
\[
 \Phi=\int_0^1 t^{-x-1} V(r,rt)\dd t,\qquad
 H=1+r\int_0^1 t^{-x-1}W(r,rt)\dd t
\]
as follows directly from (\ref{Vol}). In the first integral apply
$r\partial_r$ and integrate the derivative of $V$ in its second
argument by parts. The upper endpoint gives $V(r,r)=a_+(r)$
and the derivative in the first argument gives $a_+(r)(H-1)$.
For the second integral use
$rW(r,rt)=-Y\int_0^r a_-(v)V(v,vt)\dd v$.
These are exactly (\ref{ode}). Subtraction of Taylor terms
in the first integral
at $t=0$ gives the residue $-r^n[y^n]V(r,y)$ at $x=n$.
Using $\Phi=-Q_\lambda/(\Delta\sqrt r)$ in (\ref{QH}), we find that the coefficient of $r^n$ in this residue is
$-e^{-X/2}\beta_n(n)$. Consequently $B_+(y)=\Delta V(0,y)$.
Reversing $X$ gives $B_-$, proving analyticity of both on $\Omega$.

\subsection{An integral equation on the unit interval}

For $0\le r\le1$ use the two integral operators on $[0,1]$ with kernels
\[
 G_\pm(s,t)=\sqrt r\, B_\pm(rst),\qquad g_\pm(s)=G_\pm(s,1).
\]
The product $G_+G_-$ is trace class and its determinant below is
analytic in $r$ along the whole interval. For small $r$ expand in
monomials, whose Gram matrix is $C$. With weights
$B_i=b_i r^{a_i},D_i=d_i r^{a_i}$ we obtain
\begin{align}
 \det(I+G_+G_-)&=\det(I+BCDC), \label{Fred}\\
 (I+G_+G_-)\mathfrak{f}_p&=G_+g_- -p g_+ ,\qquad
 \mathfrak{f}_p(s)=\sum_{i\ge0}s^i[M(CDe-pe)]_i .
 \label{f}
\end{align}
In particular for $\Re x<0$,
\begin{equation}
 1-\int_0^1 s^{-x-1} \mathfrak{f}_p(s)\dd s=H_\lambda-pQ_\lambda
 \label{Mellin}
\end{equation}
with the notation of (\ref{matrix}).

To verify these formulas write each kernel as a sum of rank-one kernels $s^it^i$.
Truncation gives the displayed finite matrix identities by
$\det(I+AB)=\det(I+BA)$ and multiplication by the monomial
column. For small $r$ the rank-one expansions converge in trace
norm since the coefficients are absolutely summable.
The column of ones is used at finite cutoff before taking this
limit. For the integral in (\ref{Mellin}) we need uniform control
at $s=0$. By the Cauchy-Schwarz inequality the product kernel
maps $L^2[0,1]$ continuously into $C[0,1]$. Substitution back into
(\ref{f}) and uniform convergence of the kernels therefore give
uniform convergence of the solutions whenever the limiting inverse
exists. The same argument gives local analytic dependence in
$C[0,1]$ at positive $r$. On this space the integral in
(\ref{Mellin}) is a bounded functional for all $\Re x<0$.
Thus
(\ref{seeds}) gives
\begin{equation}
 \det(I+G_+G_-)=(1+r)^Y .
 \label{evaluation}
\end{equation}
The product kernel is analytic in a neighbourhood of each point
of $[0,1]$, including zero after combining the square roots.
Continuation first gives (\ref{evaluation}) throughout this interval.
Its right side is positive, so the inverse in (\ref{f}) exists there.
Equation (\ref{Mellin}) now continues to $r=1$ by (\ref{ode}).
This order of continuation avoids assuming invertibility at the
endpoint. The infinite determinant in (\ref{introdet}) at $L=1$
is understood in this sense.

It is useful to compare the determinant calculation with the
general identity for multiplicative Hankel operators
\cite[Lemma 2.24]{Bothner}. With $\varphi=B_+$ and $\psi=-B_-$
in the notation there, the composition is $-G_+G_-$. The two
endpoint values in that identity are $u/\sqrt r$ and $-\sqrt r\,v$.
The second logarithmic derivative is consequently $uv$.
In our case the residues determine both fields explicitly through
(\ref{uv}), giving (\ref{evaluation}).

\subsection{The finite weights}

The map $\chi(w)=4w/(1-w)^2$ takes $|w|<1$ into $\Omega$ and
$\chi(w_*)=1$. For $0\le z\le1$, expand $B_\pm(z\chi(w))$ at
$w=0$, keep degrees below $N$ and put $w=w_*$. Expansion of
$\chi(w)^j$ gives exactly the coefficients (\ref{filter}).
For any $w_*<R<1$ the functions on $|w|\le R$ are uniformly bounded
also for $z$ in a sufficiently small complex neighbourhood of $[0,1]$.
Indeed $z\chi(w)$ lies in a compact subset of $\Omega$ for real
$z\in[0,1]$, and compactness permits the enlargement. Cauchy's
estimate bounds the error by a constant times $(w_*/R)^N$.

At $r=1$ this proves convergence of the polynomial kernels to $G_\pm$
in Hilbert-Schmidt norm and of the products in trace norm, with the
same rate. The trace norm continuity estimate for the Fredholm determinant \cite{Simon} gives
the first part of (\ref{rate}). The inverse is bounded on $L^2$ by
(\ref{evaluation}), so the resolvent identity gives convergence of
$\mathfrak{f}_{p,N}$ to $\mathfrak{f}_p$ in $L^2$. Substitution back into (\ref{f}) gives
uniform convergence at the same rate on a complex neighbourhood of
$[0,1]$.

For $\Re x<0$ the convergence follows immediately in (\ref{Mellin}).
On a fixed compact energy set choose $l>\max\Re x$ and $l\ge1$.
Subtract the first $l$ Taylor terms of $\mathfrak{f}_p$ at zero and add their
integrals explicitly. The remainder divided by $s^l$ still has the
same uniform error bound by Cauchy's estimate near zero. All possible
poles of the added terms $[s^i]\mathfrak{f}_p/(i-x)$ are cancelled by
$1/\Gamma(-x)$. This proves (\ref{rate}) with $q=w_*/R$, including
the exceptional energies. The same argument on slightly larger
compact sets covers derivatives.
Take a small circle enclosing just one zero of $\Z_p$.
By simplicity and Rouch\'e's theorem there is just one zero of
$\Z_{p,N}$ inside for large $N$. Conjugation makes it real, and
division of $\Z_p$ by its simple linear factor gives the root
error in (\ref{rate}). On a fixed compact set the extra zeros
of $1/\Gamma(N-x)$ have by then disappeared.

The estimates are locally uniform also in $X,\Delta$ around their
physical values. The Volterra bounds are uniform there and the
limiting determinant remains nonzero. Cauchy's formula therefore
gives the same convergence for parameter derivatives. In
Appendix~\ref{app:rate} we obtain the more explicit error
$O(w_*^N\exp(CN^{2/3}))$. Neither estimate assumes a constant
prefactor at the endpoint $q=w_*$.

\subsection{Reflection at the integer energies}\label{sec:reflect}

The matrix of the finite problem has a further use. Display $X$ in
the argument when it is to be reversed, keeping $Y$ fixed. At finite
$N$ this reversal simply interchanges the lists. By (\ref{unimod})
and Euler's reflection formula,
\begin{equation}
 \sum_{p=\pm1}\Z_{p,N}(x\mid X)\Z_{p,N}(-x-1\mid-X)
       =-\frac{2\sin\pi x}{\pi} .
 \label{refall}
\end{equation}
Taking the residue of $m_2$ in (\ref{RH}) gives at $0\le n<N$
\begin{equation}
 \Z_{p,N}(n\mid X)=p(-1)^n\Delta e^{-X/2} \rho_{n,N}P_n(X,Y)
                     \Z_{-p,N}(-n-1\mid-X).
 \label{refN}
\end{equation}
In fact $r_p m_1(a_n)=-p\bar F_{-p,N}(-n-1)$, and
$1/\Gamma(-x)$ has derivative $(-1)^{n+1}n!$ at $n$.

The convergence argument applies to either sign of $X$. Since
$\rho_{n,N}\to1$ at fixed $n$, (\ref{refall}) holds without the
subscript $N$ and
\begin{equation}
 \Z_p(n\mid X)=p(-1)^n\Delta e^{-X/2}P_n(X,Y)
                      \Z_{-p}(-n-1\mid-X) .
 \label{reflection}
\end{equation}
Thus if $P_n\ne0$, the integer $n$ gives a level of parity $p$
precisely when $F_{-p}(-n-1\mid-X)=0$. Both reflected functions
cannot vanish there, by uniqueness in (\ref{linear}). In particular
the doublets are exactly the Juddian points. The reflected argument
is always regular.

\subsection{The first eight levels}

Take $g=7/10$, $\Delta=2/5$. Table~\ref{tab:levels} gives the
four lowest shifted energies in each parity. We give the level
values separately from the errors in Table~\ref{errors}, since
the comparison uses the unrounded numbers.
\begin{table}[htbp]
\centering
\caption{Shifted energies at $g=0.7$, $\Delta=0.4$. Subtract $0.49$
to obtain $E$. The displayed values are rounded.}
\label{tab:levels}
\smallskip
\begin{tabular}{@{}crr@{}}\toprule
$j$&$x_{j,+}$&$x_{j,-}$\\\midrule
0 & $0.0629563254338134$ & $-0.2178050640984867$\\
1 & $1.1636038250270111$ & $0.8609497633906928$\\
2 & $1.8507568321317175$ & $2.1270103706443391$\\
3 & $3.0352309655127763$ & $2.9566957020653957$\\\bottomrule
\end{tabular}
\end{table}

\begin{table}[htbp]
\centering
\caption{The cutoff is $N$ in each list. The middle error column covers
$F_{p,N}(x)$ at $x=-1/2,1/2,3/2$ for both parities. The last column
compares the nearby polynomial roots with the four lowest shifted
levels of each parity. All entries are rounded upwards.}
\label{errors}
\smallskip
\begin{tabular}{@{}rrrr@{}}
\toprule
$N$& $|\Th_N-2^{4/25}|$ & Largest amplitude error & Largest level error\\
\midrule
12  & $8.12\,10^{-6}$  & $6.05\,10^{-4}$  & $2.36\,10^{-4}$\\
24  & $9.72\,10^{-11}$ & $1.75\,10^{-8}$  & $6.76\,10^{-9}$\\
48  & $6.49\,10^{-22}$ & $2.84\,10^{-19}$ & $1.10\,10^{-19}$\\
80  & $3.01\,10^{-38}$ & $2.55\,10^{-35}$ & $9.85\,10^{-36}$\\
96  & $8.61\,10^{-47}$ & $9.26\,10^{-44}$ & $3.59\,10^{-44}$\\
128 & $2.18\,10^{-64}$ & $3.42\,10^{-61}$ & $1.33\,10^{-61}$\\
\bottomrule
\end{tabular}
\end{table}

These errors compare the two polynomials with the oscillator
calculation and the midpoint series. The details of the error
bounds are in Section~\ref{n:sec:verify}.
\begin{figure}[tbp]
 \centering
 \includegraphics[width=.97\linewidth]{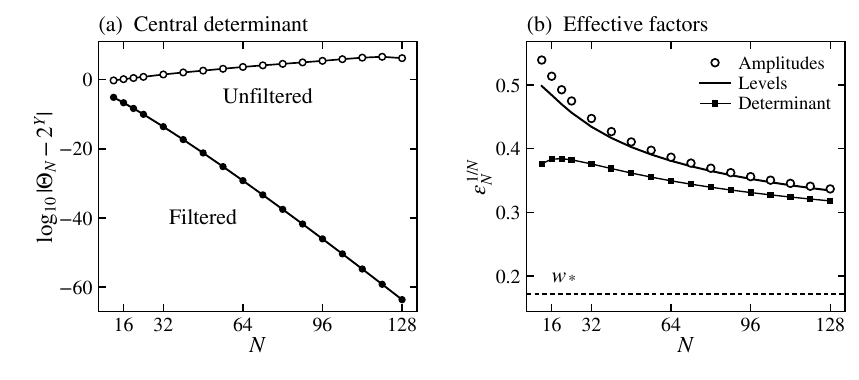}
 \caption{Convergence at $g=0.7$, $\Delta=0.4$ for seventeen cutoffs.
 (a) Errors in the central determinant with and without the
 multipliers (\ref{filter}). (b) The $N$th roots of the three
 errors in Table~\ref{errors}. The dashed line is the upper bound
 $w_*$ on the limit superior. A finite value may lie above it.}
 \label{fig:rate}
\end{figure}
The unmodified lists at $N=80$ give a central determinant of
approximately $-39694$ in place of $2^{4/25}$. Figure~\ref{fig:rate}
shows the effect of the change of variable used in the filter.

\section{The Baxter equation}\label{sec:shift}

\subsection{Two insertions and the energy shift}

At the physical value $L=1$, (\ref{Z}), (\ref{seeds}) and (\ref{insert})
give the following expressions, with $\lambda=x+1/2$,
\begin{align}
 \Z_p(x)&=\left.\frac{\tau_0[\lambda]-p\tau_1[\lambda]}
                {2^Y\Gamma(-x)}\right|_{L=1},\label{one}\\
 T_k(x)&=\left.\frac{k\,\tau_1[\lambda,\lambda-k]}
       {2^Y\Delta\,\Gamma(-x)\Gamma(k-x)}\right|_{L=1},
       \qquad k=1,2,\ldots .
 \label{two}
\end{align}
The second equation is our definition of the coefficients, independent of
the first. It uses the same weights and a different number of insertions.
At finite $N$ we use the two filtered lists and replace $2^Y$
by $\Th_N$. In particular $T_{k,N}$ is given directly by
$kK(\lambda,\lambda-k)/[\Delta\Gamma(-x)\Gamma(k-x)]$.
An alternative calculation from the weights is given in
Appendix~\ref{app:kernel}. Substitution of (\ref{kernel}) now gives
\begin{equation}
 2\Delta T_k(x)=
 \Z_+(x)\Z_-(x-k)-\Z_-(x)\Z_+(x-k).
 \label{cas}
\end{equation}
The same equation holds at finite $N$. It proves entireness
and, by (\ref{rate}), convergence of $T_{k,N}$ to $T_k$ at the
same rate on compact sets for fixed $k$. In particular, at
integer arguments the gamma factors in (\ref{two}) must be combined
with the inserted determinant before taking the limit.

For three consecutive columns $(\Z_+(x),\Z_-(x))^t$ the alternating
sum of each column times the minor of the other two vanishes. We thus
obtain (\ref{TQ}) for both signs. For four columns at $x,x-1,x-k,x-k-1$
the corresponding relation is
\begin{equation}
 T_k(x)T_k(x-1)=T_{k+1}(x)T_{k-1}(x-1)+T_1(x)T_1(x-k),
 \qquad k\ge2 .
 \label{fusion}
\end{equation}
At a zero $x_*$ of a parity function we have
\[
 T_1(x_*)\Z_p(x_*+1)=-T_1(x_*+1)\Z_p(x_*-1).
\]
In particular we have not divided by either coefficient. At a Juddian
doublet both are zero. The energy shift in these equations and the change
of the Toda index $s$ in (\ref{Toda}) are different operations. The former
is entirely within the original Hamiltonian.

One can make the distinction from a physical ladder more explicit.
For a polynomial spin and oscillator operator $K$ let $\mathcal L$
and $\mathcal R$ act by left and right multiplication by $H_{\rm R}$.
If $K\notin\mathbb C[H_{\rm R}]$, there is no nonzero polynomial $p$
such that
\begin{equation}
 p(\mathcal L,\mathcal R)K=0 .
 \label{noCurve}
\end{equation}
Indeed the degrees of $(\mathcal L-\mathcal R)^jK$ are unbounded
by Section~\ref{sec:physical}, since bounded degree would put the
orbit in a finite dimensional invariant space. At the first increase
past the initial degree, the resulting operator $K'$ has purely
off-diagonal leading symbol by (\ref{symbol}) in the rotated basis.
The relation would still hold for $K'$. Expand $p$ in monomials
$(\mathcal L-\mathcal R)^i\mathcal R^j$. On a nonzero off-diagonal
component the corresponding leading symbols are that of $K'$ times
$(\pm2g(z+w))^i(zw)^j$, with fixed sign. At maximal $i+2j$ they
cannot cancel since $z+w$ and $zw$ are algebraically independent.
In particular the shift in (\ref{TQ}) cannot be implemented by a
polynomial raising operator. The same argument excludes a polynomial
operator connecting only a finite set of energy differences, apart
from a polynomial in $H_{\rm R}$ itself.
Indeed the eigenvectors are of exponential type in the Bargmann
representation and lie in the domain of every oscillator polynomial.
If $D=p(\mathcal L,\mathcal R)K$ annihilates them all, then for
every finite particle vector $v$ the formal adjoint $D^\dagger v$
is orthogonal to a complete basis. Thus $D$ vanishes on the core.

\subsection{Normalisation and recovery of the two solutions}

It is convenient to remove the gamma factors for this purpose. Write
\begin{equation}
 H(x)=H_\lambda(1),\qquad
 \Phi(x)=-Q_\lambda(1)/\Delta,\qquad
 W_k(x)=\Gamma(-x)\Gamma(k-x)T_k(x).
 \label{Wdef}
\end{equation}
Then $F_p=H+p\Delta\Phi$ and
\begin{equation}
 W_k(x)=\Phi(x)H(x-k)-H(x)\Phi(x-k).
 \label{wedge}
\end{equation}
Equation (\ref{TQ}) holds with $F_p,W_k$ in place of $\Z_p,T_k$,
since all three terms acquire the same gamma factors.

Let $s$ tend to positive infinity in a strip of bounded imaginary part.
The expansion in Appendix~\ref{app:series} gives
\begin{align}
 H(-s)&=1-\frac{Y}{2s}+O(s^{-2}),\notag\\
 \Phi(-s)&=\frac{1}{2s}+\frac{1-X/2-Y}{4s^2}+O(s^{-3}).
 \label{asym}
\end{align}
The expansions continue to arbitrary order. For fixed $k$ we find
\begin{equation}
 W_k(-s)=\frac{k}{2s^2}
     \left[1+\frac{1-X/2-Y-k}{s}+O(s^{-2})\right] .
 \label{Wasym}
\end{equation}
In particular $W_1$ does not vanish sufficiently far to the left.

For a meromorphic solution $f$ of the equation in this normalisation
write $f=aH+b\Phi$, determining $a,b$ at $x$ from the values at $x$
and $x-1$. The difference equation makes $a,b$ one-periodic wherever
the minors are nonzero, and hence meromorphically. Along $x-j$ as
$j$ tends to infinity the condition, imposed in every bounded horizontal strip,
\begin{equation}
 f(-s)=1+\frac{p\Delta-Y}{2s}+O(s^{-2})
 \label{normal}
\end{equation}
forces first $a=1$ and then $b=p\Delta$. Thus the two terms in
(\ref{normal}) select precisely the two parity functions. The periodic
freedom in solving a difference equation is important here.

There is a useful explicit inversion. Start at $W_0(x)=0$, $W_1(x)$
and form successive columns by
\begin{equation}
 W_1(x-j+1)W_{j+1}(x)
   =W_2(x-j+1)W_j(x)-W_1(x-j)W_{j-1}(x),\quad j\ge1 .
 \label{walk}
\end{equation}
This is the difference equation in the second argument of
(\ref{wedge}). From (\ref{asym}) we have
\[
 W_m(x)=\Phi(x)-\frac{H(x)+Y\Phi(x)}{2(m-x)}+O_x(m^{-2}) .
\]
Taking a difference, using the expansion one order further, gives
\begin{equation}
 F_p(x)=\lim_{m\to\infty}\left\{
 2(m-x)(m+1-x)[W_{m+1}(x)-W_m(x)]
 +(p\Delta-Y)W_m(x)\right\}.
 \label{recover}
\end{equation}
The error is $O_x(m^{-1})$ at a fixed regular argument. Equations
(\ref{walk}) and (\ref{recover}) reconstruct the two solutions from
$W_1,W_2$. At isolated divisions by zero use meromorphic continuation.

\subsection{A restriction on the coefficients}
The shift in (\ref{TQ}) is of unit size. One might expect to
find a simpler equation by changing the step. In fact if a common
three-term equation for $\Z_\pm$ has shifts $+a,-b$ with positive
integers $a,b$, its two nonzero outer coefficients must have ratio
$T_a(x+a)/T_b(x)$ in the order specified in (\ref{ratio}).
This ratio has infinitely many real zeros or poles. The argument
in Appendix~\ref{sec:sign} uses the signs of the same polynomials
that order the Rabi levels. For equal positive rational steps
even a common meromorphic renormalisation cannot give rational
coefficients throughout the equation, as shown in Appendix~\ref{app:gauge}.

\section{The auxiliary quantum chain}\label{sec:spin}
We can now ask where the exchange relation enters the solution.
The residue equations (\ref{RH}) supply a product of elementary
matrices. We shall realise each matrix by a single spin and take
two traces with different twists. This allows a direct comparison
with (\ref{twotwists}).

\subsection{Adding one weight}\label{sec:response}
First use arbitrary finite weights, writing $\tau=\Th_N$ for
brevity. In the exchange and spin-chain formulas $u=x+1/2$,
$v=y+1/2$ are spectral arguments. We write $Q(u)=Q_u$, $H(u)=H_u$,
$c(u)=c_u$ locally.
Add a site of weight $w$, or increase
the weight of an existing one by $w$. Use the indices $(a,b)$ defined after (\ref{unimod}). At $s$ let $v_s=m_a(s)$
and let $\ell_s$ be row $b$ of $\M^{-1}(s)$, taken by continuation.
In two dimensions this row depends only on the regular column.
For $a=2$ it is $(H(s),-Q(s))$, and for $a=1$ it is
$(\bar Q(-s),\bar H(-s))$ by (\ref{columns}).
Set
\begin{equation}
 h_s=\ell_s m_a'(s),\qquad
 S=\frac{w v_s\ell_s}{1-w h_s},\qquad
 \Lax_s(u)=I+\frac{S}{u-s}.
 \label{N}
\end{equation}
Here the prime is a spectral derivative. We have $S^2=0$ since
$\ell_s v_s=0$. For $\tau\ne0$ and $1-wh_s\ne0$ the updates are
\begin{equation}
 \M^{[s]}=\Lax_s\M,\qquad \tau^{[s]}/\tau=1-w h_s .
 \label{update}
\end{equation}
In fact $\Lax_s m_a$ is regular and takes the value $v_s/(1-w h_s)$.
If the previous weight was $w_0$, write the other column as
$m_b(u)=w_0m_a(u)/(u-s)+b_{\rm reg}(u)$.
The determinant-one condition gives $\ell_s b_{\rm reg}(s)=1$.
Thus the new residue is
\[
 w_0\,\frac{v_s}{1-wh_s}+S b_{\rm reg}(s)
       =(w_0+w)\frac{v_s}{1-wh_s},
\]
as required also on a repeated visit. All other pole
conditions are unchanged. For a negative site $h_s=-K(s,s)$ by
(\ref{kernel}). The determinant lemma applied to (\ref{M}) gives
the second formula since $Ce_j=-c(-a_j)$, using the site index
for the coordinate vector in the weight space. The positive case
follows by interchanging the lists.

Start with $\M=I$, $\tau=1$. Call an ordering admissible if
every partial determinant is nonzero. For such an ordering
of the $2N$ sites we have
\begin{equation}
 \M(u)=\Lax_{s_{2N}}(u)\cdots\Lax_{s_1}(u).
 \label{product}
\end{equation}
The spin at each step is calculated on the preceding chain.

A nonzero final determinant suffices if we allow a longer
product. First add all the negative sites with weights $\alpha D_j$.
Then add all positive sites with weights $B_i$. Finally increase
each negative weight by $(1-\alpha)D_j$. The determinants in the
first stage are one. In the second stage they are polynomials in
$\alpha$ equal to one at zero. In the third they are polynomials
equal at one to the prescribed nonzero final determinant. Choose
$0<\alpha<1$ outside the finite union of their zero sets. By
(\ref{update}) this gives exactly the required matrix in $3N$
steps, without changing any final weight. A singular final
determinant remains excluded. Equation (\ref{rate}) guarantees a nonzero final determinant for all sufficiently large $N$.

Write $\ell$ for the number of factors, $2N$ in (\ref{product})
or $3N$ in the longer construction. Repeated spectral sites
in the latter use distinct spins. A site index on a spin or state
labels its place in the product, even when its spectral argument
is repeated. Sections~\ref{n:sec:exchange} and \ref{n:sec:refact} give
an example with general lists for which every original ordering
fails, and the exchange rule for two distinct sites.

\subsection{The signed kernel and the Poisson bracket}\label{sec:bracket}

Before substituting (\ref{N}), take the spins in (\ref{product}) to
be independent matrices, with the following bracket at each site,
\begin{equation}
 \{S_{ij},S_{kl}\}=\delta_{il} S_{kj}-\delta_{kj}S_{il}.
 \label{Lie}
\end{equation}
Spins at different sites commute. The trace and determinant are
Casimirs, so the restriction to the nilpotent cone is consistent.
The rational quadratic bracket \cite{KP} is
\begin{align}
 (u-v)\{\M_{ij}(u),\M_{kl}(v)\}
  =\M_{kj}(v)\M_{il}(u)-\M_{kj}(u)\M_{il}(v).
 \label{quadratic}
\end{align}
For a single factor this follows by substitution. The Leibniz rule
gives the same equation for a product of independent factors, the two
terms at each internal matrix index cancelling.

Take the second column and apply the two rows $r_p,r_q$. Writing
$u=x+1/2$, $v=y+1/2$ gives
\begin{equation}
 (x-y)\{F_{p,N}(x),F_{q,N}(y)\}
 = F_{p,N}(x)F_{q,N}(y)-F_{q,N}(x)F_{p,N}(y) .
 \label{PB}
\end{equation}
Each parity separately gives commuting functions. At the Rabi
specialisation, (\ref{kernel}) yields the signed identity
\begin{equation}
 \{F_{+,N}(x),F_{-,N}(y)\}\big|_{\rm Rabi}=2K(u,v).
 \label{signed}
\end{equation}
At a negative site the ambient matrix can have a pole
in the second column before specialisation. In (\ref{signed}) one
first calculates at generic arguments, specialises, and then takes the
removable limit. No bracket is taken on the surface of prescribed
weights.

Define $T_{k,N}$ by (\ref{cas}) with the finite functions. For any admissible
chain we have
\begin{equation}
 \{\Z_{+,N}(x),\Z_{-,N}(x-k)\}\big|_{\rm Rabi}
 =\frac{2K(u,u-k)}{\Gamma(-x)\Gamma(k-x)}
 =\frac{2\Delta}{k}T_{k,N}(x).
 \label{signed2}
\end{equation}
The gamma factors are scalars for this bracket.
The corresponding bracket on polynomial coordinates is the classical
B\'ezoutian bracket
\cite{FG,Van,Hitchin}. Its evaluation on the Rabi lists gives
the rank and resultant formulas in Section~\ref{n:sec:pf}.

\subsection{The quantum matrices}
We now use the same rational exchange relation as in
Section~\ref{sec:physical}. This time the quantum space consists of
$\ell$ spins and the auxiliary dimension is two. The spin operators
act on neither the atom nor the oscillator.

Let the local space $V$ be the three-dimensional space of traceless
two by two matrices. Use the spin-1 action
$J_{ij}=\ad E_{ji}$, where $\ad A$ sends $X$ to $[A,X]$. Take
$\eta\ne0$ and put
\begin{equation}
 \widehat L_s(u)_{ij}=\delta_{ij}I_V+\frac{\eta J_{ij}}{u-s},
 \quad R(z)=zI+\eta\,\mathsf P,\qquad
 \widehat M(u)=\widehat L_{s_{\ell}}(u)\cdots\widehat L_{s_1}(u).
 \label{quant}
\end{equation}
Here $\mathsf P$ interchanges the two auxiliary copies of
$\mathbb C^2$. Each factor acts on a separate copy of $V$.
The rational exchange relation is
\begin{equation}
 R(u-v)\widehat M_1(u)\widehat M_2(v)
  =\widehat M_2(v)\widehat M_1(u)R(u-v).
 \label{RTT}
\end{equation}
Indeed $[J_{ij},J_{kl}]=\delta_{il}J_{kj}-\delta_{kj}J_{il}$ proves the
local relation by multiplication, and factors at different sites
commute entrywise. In particular
\begin{equation}
 \widehat F_p(x)=r_p\widehat M(u)e_2
   =\tr_{\mathbb C^2}(e_2 r_p\widehat M(u)),\qquad
 \bZ_p(x)=\widehat F_p(x)/\Gamma(-x)
 \label{Qampl}
\end{equation}
commute at different arguments for the same $p$. The fixed twist
$e_2r_p$ is a rank-one projector. It need not be invertible. These
operator functions are meromorphic. The additional cancellations in
(\ref{amp}) concern their matrix elements.

\subsection{A product of local matrix elements}

For every $S$ with $S^2=0$ choose a traceless $X_s$ such that
$X_s^2=I$ and $[X_s,S]=2S$. For $S\ne0$, use the basis $(Sy,y)$ with
$Sy\ne0$ and take $X_s=\diag(1,-1)$ in this basis. At $S=0$ take the
same diagonal matrix in the original basis. Set
\begin{equation}
 Y_s=\tfrac12(X_s+S/\eta),\qquad
 \langle Y_s|Z\rangle=\tr(Y_s Z).
 \label{states}
\end{equation}
These are algebraic left and right states. Their overlap is one.
Cyclicity gives
\[
 \eta\langle Y_s|J_{ij}|X_s\rangle
   =\eta[X_s,Y_s]_{ij}=S_{ij}.
\]
It follows for the product states, with one pair for each successive
spin of (\ref{N}) in either admissible construction, that
\begin{equation}
 \langle Y|\widehat M(u)|X\rangle=\M(u),\qquad
 \langle Y|\bZ_p(x)|X\rangle=\Z_{p,N}(x).
 \label{amplitude}
\end{equation}
The two parities here use the same states and different twists.
Equivalently use the same commuting family $\widehat M_{22}(u)$ for
both. Conjugate each classical spin by $G_p=I-pE_{21}$ before
(\ref{states}). Since $e_2^tG_p=r_p$ and $G_p^{-1}e_2=e_2$, the new
product states have amplitude $F_{p,N}$ against $\widehat M_{22}$.
For a fixed ordering the quantum chain is independent of $g$ and
$\Delta$. Both parameters reside in the states.

This local representation works for every nilpotent product. Its
Rabi content is the rule (\ref{weights}), (\ref{constraint}) and (\ref{filter}) for preparing
the states, the common roots (\ref{gcd}) and the convergent limit.
A matrix element is generally not an eigenvalue. For example
$\widehat M_{22}(u)$ is triangular in a lexicographically ordered
weight basis. In an off-diagonal path the first change of auxiliary
index from 2 to 1 acts by $\ad E_{21}$, lowering the first changed
weight. The diagonal entries are
\[
 \prod_j\left(1+\frac{\eta m_j}{u-s_j}\right),\qquad
 m_j\in\{-1,0,1\}.
\]
This discrete list does not vary with the Rabi parameters. Nor is a
product-state matrix element generally multiplicative on the commuting
family.

\subsection{Comparing the two monodromies}\label{sec:comparison}

Use the two twists $e_2r_+$ and $e_2r_-$ of (\ref{Qampl}).
For any two by two monodromy with leading term $I$, put
\[
 t_p(u)=r_p U(u)e_2,\qquad
 t_-(v)=I+C_-/v+O(v^{-2}).
\]
The second column of (\ref{physicalcomp}) gives
\[
 (u-v)[t_+(u),t_-(v)]
 =\eta\{t_-(v)t_+(u)-t_-(u)t_+(v)\}.
\]
Equating the constant terms at $v=\infty$ gives
\begin{equation}
 [t_+(u),C_-]=\eta\{t_-(u)-t_+(u)\}=2\eta U_{12}(u).
 \label{onecomm}
\end{equation}
On the physical space (\ref{twotwists}) makes this difference
zero. In fact a monodromy of the form (\ref{classify}) with
leading term $I$ is scalar in the auxiliary indices, as one sees
by taking the leading coefficient. The same holds in each sector
of (\ref{coreform}).

For the chain (\ref{quant}) we have
$C_-=\eta\sum_s(J_{12}^{(s)}+J_{22}^{(s)})$. Taking the matrix
element of (\ref{onecomm}) gives the exact finite formula
\begin{equation}
 \frac{1}{2\eta}\langle Y|[\widehat F_+(x),C_-]|X\rangle
 =Q_u=\tfrac12\{F_{-,N}(x)-F_{+,N}(x)\}.
 \label{boundarycomm}
\end{equation}
No factorisation of a two-row matrix element has been made.
For instance at $N=1$ the right side of (\ref{boundarycomm}) is $b_0/[(1+Y)x]$.
For every admissible $N$ it is nonzero as a rational function.
Otherwise the two monic polynomials would coincide and
(\ref{bez}) would give $M=0$, impossible since $B_0\ne0$.

It is the individual completed amplitudes in (\ref{amplitude})
whose limiting zeros give the two spectra. For their difference
(\ref{rate}) gives
\[
 \frac{\langle Y|[\widehat F_+(x),C_-]|X\rangle}{2\eta\,\Gamma(-x)}
 =\frac{\Z_-(x)-\Z_+(x)}2+O_{\mathcal C,q}(q^N)
\]
uniformly on compact sets, with removable singularities filled in.
The limit here is taken only for scalar matrix elements.

Thus even at one fixed cutoff the two amplitudes cannot be
obtained in this way from a physical monodromy satisfying
Section~\ref{sec:physical}, with leading term $I$, the same
two twists and a common linear functional on the entries.
The qualifications are important. Changing the states with
the parity, as described after (\ref{amplitude}), changes the
functional. Also (\ref{twotwists}) alone does not allow one
to replace an average of products by a product of averages.

\subsection{Ordered minors}

Write $A_i=\bZ_+(x_i)$, $B_i=\bZ_-(x_i)$, suppressing $N$.
The second column of (\ref{RTT}) gives
\begin{align}
 [A_i,A_j]&=[B_i,B_j]=0,\notag\\
 (x_i-x_j)[A_i,B_j]&=\eta(B_j A_i-B_i A_j).
 \label{mixed}
\end{align}
Interchanging the arguments shows that $[A_i,B_j]=[A_j,B_i]$.
These are the Manin matrix relations for the array with rows
$(A_i,B_i)$ \cite{CFR}. Define its ordered minors by
\begin{equation}
 D_{ij}=A_i B_j-A_j B_i=B_j A_i-B_i A_j
       =\frac{x_i-x_j}{\eta}[A_i,B_j].
 \label{qmin}
\end{equation}
The formulas hold meromorphically. We use distinct arguments unless
a limit is indicated.

There is an immediate restriction on the interpretation of these
minors. Set $\mathsf B_i=\widehat M_{12}(x_i+1/2)$,
$\mathsf D_i=\widehat M_{22}(x_i+1/2)$,
$\gamma_i=1/\Gamma(-x_i)$ and
$S^z=\tfrac12\sum_s\ad(E_{11}-E_{22})_s$. A local entry $ij$
has weight $w_j-w_i$ with $w_1=1/2$, $w_2=-1/2$. The internal
weights telescope. Hence $\mathsf B$ lowers the total weight by
one and $\mathsf D$ preserves it. Expanding (\ref{qmin}) and
using the second column of (\ref{RTT}) gives
\begin{equation}
 D_{ij}=2\gamma_i\gamma_j(\mathsf D_i\mathsf B_j-\mathsf D_j\mathsf B_i),
 \qquad [S^z,D_{ij}]=-D_{ij}.
 \label{grade}
\end{equation}
Total weight runs from $-\ell$ to $\ell$. Any product of $2\ell+1$
such minors vanishes, even at different arguments. In particular
each finite operator coefficient below is nilpotent. The nonzero
scalar coefficients cannot be its eigenvalues.

\subsection{Operator functional relations}

For either $C_i=A_i$ or $C_i=B_i$,
\begin{equation}
 C_i D_{jk}+C_j D_{ki}+C_k D_{ij}=0,\qquad
 D_{jk} C_i+D_{ki} C_j+D_{ij} C_k=0.
 \label{qthree}
\end{equation}
For $C=A$ use the first expression for $D$ on the left and the
second on the right. The two adjacent $A$'s commute and all terms
cancel in pairs. Interchange the two expressions for $C=B$.

For $x_i=x$, $x_j=x-k$ put
\begin{equation}
 \bT_k(x)=\frac{D_{ij}}{2\Delta}
         =\frac{k}{2\eta\Delta}[\bZ_+(x),\bZ_-(x-k)] .
 \label{comm}
\end{equation}
The second equation of (\ref{qthree}) at $x+1,x,x-1$ is
\begin{equation}
 \bT_1(x)\bZ_p(x+1)+\bT_1(x+1)\bZ_p(x-1)
       =\bT_2(x+1)\bZ_p(x).
 \label{QBaxter}
\end{equation}
The reversed ordering holds too. The two operators in any one term
need not commute. Equation (\ref{QBaxter}) is an identity on the
auxiliary quantum chain. Its algebra follows from one column of a
rational monodromy, independently of the Rabi weights.

\subsection{Extracting the scalar coefficients}\label{app:operator}

At a single energy (\ref{boundarycomm}) is an exact identity for
one chain. At two energies it matters when the boundary matrix
element is taken. For example, put $N=1$, $X=2\log2$,
$\Delta=1/2$, $\eta=1/3$, so $B_0=1/4$ and $D_0=1$.
Add the positive site first. With $e=E_{12}$, $f=E_{21}$,
$h=E_{11}-E_{22}$ and $R_0=I-e/4$, take
\[
 S_1=e/4,\qquad S_2=4R_0 fR_0^{-1}/5,\qquad
 X_1=h,\qquad X_2=-R_0hR_0^{-1}.
\]
Omit the gamma factors and write $A_z=\widehat F_+(z)$,
$B_z=\widehat F_-(z)$ for this example. At $x=1/3$, $y=-2/3$
multiplication in the basis $e,h,f$ gives
\begin{align*}
 \langle A_x\rangle\langle B_y\rangle-
 \langle A_y\rangle\langle B_x\rangle&=-9/5,\\
 \langle A_xB_y-A_yB_x\rangle&=-27/20 .
\end{align*}
Here the brackets denote the matrix element in (\ref{amplitude}).
The first value also follows from (\ref{bez}) with $M_{00}=1/5$.
The second is the matrix element of the ordered minor.

There is an exact way to relate (\ref{comm}) to the scalar minor. At
each site take $m$ copies of $V$ with the same pair of states in
(\ref{states}), and replace the local operator in (\ref{quant}) by
\begin{equation}
 \widehat L_s^{(m)}(u)_{ij}
    =\delta_{ij}I+\frac{\eta}{m(u-s)}
           \sum_{\nu=1}^m J_{ij}^{(\nu)} .
 \label{rep}
\end{equation}
The sum is again a Lie algebra representation. Thus the exchange
parameter in (\ref{RTT})--(\ref{qfusion}) is now $\eta/m$.
The states retain the original $\eta$. Write $\langle\cdot\rangle_m$
for their product matrix element. Equation (\ref{amplitude}) holds
unchanged for every $m$.

In a product of two rows the two local Lie generators act on
different copies in $m(m-1)$ terms and the same copy in $m$ terms.
Consequently the local two-row matrix element is affine in $1/m$.
Its constant term is the product of the local matrix elements.
Multiplying over the $\ell$ sites and taking the difference in
(\ref{qmin}) proves
\begin{equation}
 T_{k,N}(x)=\lim_{m\to\infty}\frac{mk}{2\eta\Delta}
   \left\langle[\bZ_+^{(m)}(x),\bZ_-^{(m)}(x-k)]\right\rangle_m .
 \label{limitm}
\end{equation}
Here $N$ is fixed. Calculate first at generic energies and continue
the constant term in $1/m$ through removable spectral singularities.
Only after this extraction do we take $N$ to infinity, using
(\ref{rate}) and (\ref{cas}).

In fact the matrix element of the unscaled commutator has degree
at most $\ell$ in $1/m$
with zero constant term. The entire expression after the limit sign
has degree at most $\ell-1$. If this expression is $C_m$, ordinary
interpolation at $1,1/2,\ldots,1/\ell$ gives
\begin{equation}
 T_{k,N}(x)=\sum_{m=1}^{\ell}
 \frac{(-1)^{\ell-m}m^{\ell-1}}{(m-1)!(\ell-m)!}\,C_m .
 \label{interp}
\end{equation}
For the two-site example above, let $d_m$ be the matrix element
of the ordered minor with $m$ copies, again omitting both gamma
factors. The two local contractions give $d_1=-27/20$ and
$d_2=-63/40$. Interpolation at $1$ and $1/2$ gives
\[
 2d_2-d_1=-9/5,
\]
precisely the minor of the two scalar amplitudes. The longer
construction gives the same value, as shown in
Section~\ref{n:sec:splitcheck}.

The Cauchy matrix is simpler for computation. The same counting
argument for any fixed number of rows gives the product of the
classical entries in the constant term. In this way
(\ref{QBaxter}) and (\ref{qfusion}) give the ordinary scalar identities
at finite $N$ without assuming multiplicativity at $m=1$.
\subsection{Four arguments}

The order now changes the coefficients. For four distinct arguments
use the cyclic permutations of $(j,k,l)$, keeping $i$ fixed. We obtain
\begin{equation}
 \sum_{\rm cyc(j,k,l)}
       \left(1+\frac{\eta}{x_i-x_j}\right)D_{ij}D_{kl}=0 .
 \label{quantumPl}
\end{equation}
Indeed expand the first minor. The sum of $A_i B_jD_{kl}$ vanishes by
(\ref{qthree}). Moving $B_i$ to the left in the other term leaves only
\[
 -\sum_{\rm cyc(j,k,l)}[A_j,B_i]D_{kl}
   =-\sum_{\rm cyc(j,k,l)}\frac{\eta}{x_i-x_j}D_{ij}D_{kl}.
\]
This proves (\ref{quantumPl}). In particular at $x,x-1,x-k,x-k-1$,
for $k\ge2$,
\begin{align}
 \left(1+\frac{\eta}{k}\right)\bT_k(x)\bT_k(x-1)
  ={}&(1+\eta)\bT_1(x)\bT_1(x-k)\notag\\
     &+\left(1+\frac{\eta}{k+1}\right)
                 \bT_{k+1}(x)\bT_{k-1}(x-1).
 \label{qfusion}
\end{align}
At $\eta=0$ the algebraic form reduces to the ordinary
Pl\"ucker relation. The six-term identity including both product
orders for Manin matrices is given in \cite[Eq.~(4.54)]{CFRS}. The coefficients
in (\ref{quantumPl}) use the spectral dependence in (\ref{RTT}).
The relation concerns ordered products. The two-site calculation
in Section~\ref{app:fourtest} shows why the correction is necessary.
Section~\ref{sec:twokernel} gives the rank of the corresponding
two-energy kernel.

We have recovered the scalar coefficients by varying the number
of copies. Can one obtain them directly from the same chain and
the same two states that give both parity functions?

\section{One chain for the scalar Baxter equation}\label{sec:global}

Can one dispense with the interpolation in the number of copies?
There are two difficulties. The twists used for the two parities
are singular. Also, even if a matrix element gives the correct
two functions, it can give the wrong answer for their minor.
We first identify the part of the spin chain which gives the minor.
We then ask how to choose the sites and the two boundary states.

\subsection{Comparison with the XXX eigenvalue equation}

The chain in (\ref{quant}) is the inhomogeneous isotropic Heisenberg
(XXX) chain with spin one at each site and spin one-half in the
auxiliary space. We use its monodromy, without specifying a spin
Hamiltonian. Set $\eta=1$, so that the exchange parameter equals
the step of (\ref{TQ}). In this section a site is labelled by its
centre $a=s-1/2$ in the $x$ variable, distinct from the Cauchy
coordinates of Section~\ref{sec:finite}. Clear the local denominators,
\begin{equation}
 L_a(x)=(x-a)I+J,\quad J=\begin{pmatrix}S^z&S^-\\ S^+&-S^z\end{pmatrix},
 \qquad L_{a_m}(x)\cdots L_{a_1}(x)=
 \mathbb M(x)=\begin{pmatrix}A(x)&B(x)\\ C(x)&D(x)\end{pmatrix}.
 \label{polyL}
\end{equation}
We use the basis $|j\rangle$, $j=0,1,2$, in which
$S^z|j\rangle=(j-1)|j\rangle$, $S^-|j\rangle=|j-1\rangle$ and
$S^+|j\rangle=2|j+1\rangle$, with zero outside the range.
Here $\mathbb M$ denotes the polynomial monodromy, distinct from the Cauchy matrix expression $M$ in (\ref{M}). For the scalar data put
\begin{align}
 \pi_N(x)&=\prod_{j=0}^{N-1}(x-j),\qquad
 h(x)=\pi_N(x)H_{x+1/2},\qquad b(x)=\pi_N(x)Q_{x+1/2},\notag\\
 f_p(x)&=h(x)-p b(x)=(-1)^N q_{p,N}(x),\qquad
 \Z_{p,N}(x)=c(x)f_p(x),\qquad c(x)=\frac{(-1)^N}{\Gamma(N-x)} .
 \label{polypair}
\end{align}
The polynomial $b$ is distinct from the weights $b_j$.
By (\ref{boundarycomm}) it is nonzero. Its degree is less than
$N$, whereas $h$ is monic of degree $N$.

For comparison the conventional polynomial eigenvalue equation
with twist eigenvalues $k_1,k_2$ has the form
\cite[Eq.~(5.3)]{MN}
\begin{equation}
 t(x)Q(x)=k_1\alpha(x)Q(x-1)+k_2\delta(x)Q(x+1),
 \quad \alpha(x)=\prod_j(x-a_j+1),\quad
 \delta(x)=\prod_j(x-a_j-1).
 \label{usualxxx}
\end{equation}
Here $Q$ denotes a Bethe polynomial. The two products are the
diagonal entries on the highest weight vector. Each twist $e_2r_p$ has eigenvalues one and zero.
As noted in \cite[Theorem 5.1, footnote 6]{MN}, the singular
cases admit a reduction. Here one of the two shifts drops out.
Changing parity conjugates the twist without changing its eigenvalues.
We use only the form of the equation. The integer sites below
do not meet the noncongruence hypothesis of \cite[Eq.~(3.3)]{MN}.

There is a further restriction even if we allow an arbitrary
diagonal twist with at least one nonzero entry. Could $f_+,f_-$ solve (\ref{usualxxx})
for the same $t$ on $N$ sites? Put
\[
 w(x,y)=f_+(x)f_-(y)-f_+(y)f_-(x)
       =2\{h(x)b(y)-h(y)b(x)\},\qquad U(x)=w(x,x-1).
\]
Eliminating $t$ gives the usual discrete Wronskian relation
\cite[Eq.~(5.6)]{MN}
\[
 k_2\delta(x)U(x+1)=k_1\alpha(x)U(x).
\]
Write $b(x)=\beta x^m+\cdots$ with $\beta\ne0$. Then
\[
 U(x)=2(N-m)\beta x^{N+m-1}+\cdots .
\]
If one twist eigenvalue alone vanishes we have a contradiction.
Otherwise comparison at infinity requires $k_1=k_2$ and then
$U(x+1)/U(x)=1+2N/x+O(x^{-2})$. This would require degree $2N$,
whereas $N+m-1\le2N-2$. Thus the two polynomials cannot play
this role in the given normalisation.

\subsection{What the two twists select}\label{sec:mix}
Write $\Phi_p=D-pB$ and set
\begin{equation}
 W(x,y)=\Phi_+(x)\Phi_-(y)-\Phi_+(y)\Phi_-(x)
       =2\{D(x)B(y)-D(y)B(x)\}.
 \label{polyW}
\end{equation}
The last equality is (\ref{grade}) in polynomial form. Let
$P^\pm=(I\pm\mathsf P)/2$ project onto the triplet and singlet,
respectively, and put $X_{12}=\mathbb M_1(x)\mathbb M_2(y)$. At $x-y=1$ the
exchange relation gives $P^+X_{12}P^-=0$. In the order singlet,
triplet the product is upper triangular. For the two possible orders of fusion and the invariant
subspaces see \cite[Sec.~2.4 and Appendix D]{FLLS}. The singlet diagonal
block gives the quantum determinant. The triplet diagonal block
gives the usual fused monodromy. The mixed twists select a third
quantity. For $d=x-y\ne0$,
\begin{equation}
 (r_+\otimes r_-)P^- X_{12}P^+(e_2\otimes e_2)
       =\tfrac12(1+1/d)W(x,y).
 \label{offblock}
\end{equation}
Indeed the left side is half the difference of
$\Phi_+(x)\Phi_-(y)$ and $\Phi_-(x)\Phi_+(y)$. Reorder the
latter by (\ref{mixed}). At unit separation the factor is one.
The incoming auxiliary spins are in the triplet and the outgoing
component is in the singlet. Equal outgoing rows would annihilate
that component. Appendix~\ref{app:localfusion} explains why this
block occurs in a non-split Yangian extension and how it enters
the original product construction.

\subsection{The order of three rows}\label{sec:orders}
Let $\om(U)=\bra U\ket$ with $\om(I)=1$. We seek one pair of
states, independent of all three arguments and of the parity,
such that
\begin{align}
 \om(D(x))&=h(x),\qquad \om(B(x))=b(x),\label{ordone}\\
 \om(W(x,y))&=w(x,y),\label{ordtwo}\\
 \om(D(z)W(x,y))&=h(z)w(x,y),\label{ordleft}\\
 \om(W(x,y)B(z))&=w(x,y)b(z).\label{ordright}
\end{align}
The issue is simultaneity. Once $h,b$ are given, their scalar
minor identity is automatic. We require the same states to give
each ordered product separately. The three choices of sites have
different roles.
\begin{center}
\begin{tabular}{@{}lll@{}}
\toprule
Centres in $x$ & Number & Construction\\
\midrule
$-N,\ldots,N-1$ & $2N$ & Original product with replica extraction\\
$r_j+1$, $h(r_j)=0$ & $N$ & Variable sites, lowest weight bra\\
$0,3,\ldots,3(N-1)$ & $N\ge4$ & Fixed sites and fixed left state\\
\bottomrule
\end{tabular}
\end{center}
The first line refers to the original grid when its ordering is
admissible. The longer construction of Section~\ref{sec:response}
can require repeated sites.

For example, if we allow the sites to vary with $g,\Delta$, take
the roots $r_j$ of $h$ and set $a_j=r_j+1$. The dual lowest
weight vector then satisfies $\vac D(x)=h(x)\vac$.
One excitation in the ket supplies $b$, and two supply the
product of two copies of $b$. Appendix~\ref{app:variable} gives
the construction, including repeated roots. On a fixed finite
chain such an eigenvector prescription cannot generally work.
Even for $N=1$, $h=x+Y/(1+Y)$ varies continuously with $Y$.
The weaker requirements (\ref{ordone})--(\ref{ordright}) leave
room for a fixed chain.

\subsection{Why the oscillator grid matters}\label{sec:grid}
The most natural choice would be to retain the original sites
$a=-N,\ldots,N-1$. In this case we must clear denominators with
$P(x)=\prod_{a=-N}^{N-1}(x-a)$ in place of $\pi_N$ in the
definitions of $h,b$, and hence also in $w$. Consider two adjacent sites $a,a+1$.
Write $a\prec b$ if $a$ acts first on the ket. Independently of
all other sites, fusion gives
\begin{align}
 D(a)W(a+1,a-1)&=0 &&(a\prec a+1),\label{gridone}\\
 D(a)W(a+2,a+1)&=0 &&(a+1\prec a).\label{gridtwo}
\end{align}
For $N\ge3$ take $a=1$. The scalar values required by
(\ref{ordleft}) are $h(1)w(2,0)$ and $h(1)w(3,2)$.
Both are generically nonzero for the actual Rabi weights,
as proved in Appendix~\ref{app:grid}. Thus no choice of boundary
states or order of these sites can give all the ordered identities
at generic parameters. The restriction concerns the three rows
with this normalisation. The one-row formula (\ref{amplitude})
and the extraction (\ref{interp}) remain valid.

A second obstruction occurs two units apart. For either order
Appendix~\ref{app:grid} gives
\begin{align}
 D(a-1)W(a+1,a)&=0 &&(a\prec a+2),\label{twoa}\\
 D(a+2)W(a+3,a+1)&=0 &&(a+2\prec a).\label{twob}
\end{align}
To compare chains of the same length, return to (\ref{polypair})
and use $N$ sites $0,L,\ldots,(N-1)L$ with $N\ge4$.
For $L=1$ take $a=1$ in (\ref{gridone})--(\ref{gridtwo}).
For $L=2$ take $a=0$ in (\ref{twoa})--(\ref{twob}).
In each case the prescribed products are generically nonzero
even for the Rabi data.

\subsection{A fixed chain with spacing three}\label{sec:three}
For each $N\ge4$ take $N$ sites with
\begin{equation}
 a_j=3j,\qquad s_j=3j+\tfrac12,\qquad 0\le j<N,\qquad
 \mathbb M(x)=L_{a_{N-1}}(x)\cdots L_{a_0}(x).
 \label{threegrid}
\end{equation}
For each such length we can choose the left state once and for all.
For every monic $h$ of degree $N$ and every $b$ of degree less
than $N$, there is then a common right state for which
(\ref{ordone})--(\ref{ordright}) hold simultaneously at all arguments. Two product covectors suffice in the sum defining
the left state at $N=4$, and three suffice thereafter.
For $N\ge7$ each product uses a constant local covector after
the first five sites.

Both thresholds have a precise meaning. Four is the smallest
positive degree for which this universal prescription works
with as many sites as the degree and a fixed left state
(Section~\ref{app:count}). Three is the smallest positive
integer spacing on the grid starting at zero, with unit exchange
parameter and the ordered identities above. We make no claim
of minimal boundary rank. For an admissible Rabi cutoff $N<4$ multiply both
polynomials by $\pi_4/\pi_N$ and use $1/\Gamma(4-x)$ in place
of $c$. The gamma recurrence cancels the extra factors.

The three local values $\{a_j-1,a_j,a_j+1\}$ in the functional
Bethe ansatz first become disjoint on this integer grid at spacing
three \cite[Eqs.~(3.20)--(3.21)]{Terras}. The Yangian description
uses a different set. With $v=x-a_j$, $P(v)=v(v-1)$ gives
$P(v+1)/P(v)=(v+1)/(v-1)$. The two roots form a string of length
two. A translate by one or two joins it into a longer string,
whereas translation by three separates the strings
\cite[Sec.~3, Theorem 3.13]{CP}. These facts explain the special
distances. The simultaneous matrix elements require a further argument.

Consider the four ordered products $DDD$, $DDB$, $DBB$ and $BBB$.
Their polynomial matrix elements must vanish at the triples
$(a_j-1,a_j,a_j+1)$. For $N\ge7$ these are the only extra
conditions beyond the degrees and the symmetries within each
letter. Start with the products of $h$ and $b$ in place of $D$
and $B$. In each component subtract a symmetric interpolation
polynomial in the mean of the three arguments to enforce the
zeros. Antisymmetrisation removes every subtraction in the two
ordered products we need. This explains why the minor can be
recovered even though arbitrary products need not factorise.

Appendix~\ref{app:three} proves the assertion by adding one site
at a time. The proof uses the exact finite calculations in
Appendix~\ref{app:cert}, including separate tests for four, five and
six sites. Appendix~\ref{app:other} gives two alternatives which
explain how a small displacement of the original nodes or a
sufficiently large integer spacing can avoid the obstruction.

\subsection{Returning to the energies}
For all $k\ge1$ we now have
\begin{equation}
 \Z_{p,N}(x)=c(x)\om(\Phi_p(x)),\qquad
 T_{k,N}(x)=\frac{c(x)c(x-k)}{2\Delta}\om(W(x,x-k)).
 \label{directT}
\end{equation}
Only $k=1$ uses the fusion point of (\ref{offblock}).
For $k=2$ the same minor is evaluated at separation two.
By (\ref{polyW}) and commutation within each letter,
\[
 \sum_{\rm cyc}D(z)W(x,y)=0,\qquad
 \sum_{\rm cyc}W(x,y)B(z)=0 .
\]
Take the matrix element of the first identity minus $p$ times
the second. By (\ref{ordleft}) and (\ref{ordright}) we obtain
$\sum_{\rm cyc}f_p(z)w(x,y)=0$. Multiply by
$c(x)c(y)c(z)/(2\Delta)$ and use three successive arguments,
\begin{equation}
 T_{1,N}(x)\Z_{p,N}(x+1)+T_{1,N}(x+1)\Z_{p,N}(x-1)
       =T_{2,N}(x+1)\Z_{p,N}(x).
 \label{directBaxter}
\end{equation}
It is essential here that $D$ acts on the left of $W$ and $B$
on its right. We have used both orderings of (\ref{qthree}).
There is no division by a parity function, even at a common zero.
Equations (\ref{rate}) and (\ref{cas}) give (\ref{TQ}) by
taking the scalar limit. No limit of boundary states is needed.

\section{Ordering the levels and discussion}\label{sec:order}
The two parity functions have been calculated together. We can
also order their zeros together. The important point is the sign
of a single weight, even far from its zeros.

\subsection{The Jacobian at a crossing}

Fix $P_n(X,Y)=0$ and let $\theta$ be either $X$ or $Y$. All energy
derivatives in the following formulas are taken at $x=n$. Differentiate
(\ref{refall}) with respect to $x$. The terms differentiating the
reflected functions vanish and the remaining sum is $-2(-1)^n$.
On differentiating (\ref{refN}) with respect to $\theta$ only the
derivative of $P_n$ contributes. Elimination of the two reflected
values gives
\begin{equation}
 \det\frac{\partial(\Z_{+,N},\Z_{-,N})}{\partial(x,\theta)}
       =2\Delta e^{-X/2}\rho_{n,N}\,\partial_\theta P_n .
 \label{jac}
\end{equation}
This holds at every admissible $N>n$. In the limit one simply
drops $\rho_{n,N}$ and the cutoff subscripts.

With our numbering, at a Juddian crossing $x_{n,+}=x_{n,-}=n$
\cite{BL}. Put $\delta_n=x_{n,+}-x_{n,-}$. Implicit differentiation
now gives the slope difference
\begin{equation}
 \partial_\theta\delta_n=
 \frac{2\Delta e^{-X/2}\,\partial_\theta P_n(X,Y)}
 {\Z_+'(n\mid X)\Z_-'(n\mid X)} .
 \label{gap}
\end{equation}
This expression also gives the difference for the unshifted
energies. Both denominator factors are nonzero by (\ref{jordan}).
There is a finite calculation of them in Section~\ref{n:app:judd}.

For clarity we recall the ordering argument of Batchelor and Li
\cite{BL}. The symmetric determinant of Kimoto, Reyes-Bustos and
Wakayama \cite{KRW,Kumar} gives
\begin{align}
 P_n(X,Y)&=\det\bigl[YI-D_n^{1/2}(M_n-XI)D_n^{1/2}\bigr],
       \qquad D_n=\diag(1,\ldots,n),\notag\\
 (M_n)_{ii}&=2(n-i)+1,\qquad (M_n)_{i,i+1}=(M_n)_{i+1,i}=n-i .
 \label{pencil}
\end{align}
All other entries vanish. The increasing roots $y_j(X)$ in $Y$
are simple. Starting at $y_j(0)=j^2$, they decrease with derivative
$-\langle v_j,D_nv_j\rangle$, where $v_j$ is a unit eigenvector
of the symmetric matrix in (\ref{pencil}) with eigenvalue $y_j$.
At $g=0$, $\Delta=j$, the two states at $x=n$ have oscillator
numbers $n-j,n+j$ and opposite spin. These numbers have the same
parity. Counting the states below them gives exactly $n$ in each
parity sector. The index cannot change on the branch, since a
fixed-parity Jacobi matrix has simple spectrum at $g>0$.

It follows from (\ref{gap}) that both coordinate directions are
transverse to the crossing. More particularly,
\begin{equation}
 \frac{\partial_X\delta_n}{\partial_Y\delta_n}
    =\frac{P_{n,X}}{P_{n,Y}}=-y_j'(X)=\langle v_j,D_nv_j\rangle
    \ \in [1,n].
 \label{ratioSlopes}
\end{equation}
For $n>1$ the bounds are strict since neither end component of
$v_j$ vanishes. The sign of each $\Z_p'(n)$ is $(-1)^{n+1}$.
Indeed $\Z_p$ is positive sufficiently far to the left by
(\ref{Mellin}), and changes sign at each simple zero. Hence both
slope differences have sign $(-1)^{n-j}$.

Throughout the quadrant $X,Y>0$ we therefore have
\begin{equation}
 x_{n,+}-x_{n,-}=P_n(X,Y)\,\mathcal A_n(X,Y),\qquad \mathcal A_n(X,Y)>0 ,
 \label{gapglobal}
\end{equation}
where $\mathcal A_n$ is real analytic. The doublet classification and the ordering argument show that the gap and $P_n$ have the same zero set. The eigenvalues are real analytic locally by
simplicity. Since $P_{n,Y}\ne0$ at a zero, the quotient extends
analytically there and (\ref{gap}) gives a positive value. It has
no zeros elsewhere, so its sign is fixed by connectedness. For
$n=0$ take the limit $g\to0$ with $0<\Delta<1/2$.
Thus the sign of one constraint polynomial tells which of the
two levels of the same index lies higher, even far from a crossing.

\subsection{Putting the two sequences in order}

At $\Delta=0$ the displaced oscillator gives $x_{n,p}=n$.
Increase $\Delta$ with $g$ fixed. Within a parity the levels remain
simple. Between parities the only possible coincidences have equal
indices by the preceding argument. Consequently
\begin{equation}
 \max_{p}x_{n,p}<\min_{p}x_{n+1,p}.
 \label{jointorder}
\end{equation}
The corresponding non-strict inequalities and the ordered index
of a Juddian doublet were obtained in \cite[Eqs.~(14), (15) and (59)]{BL}.
The exclusion of crossings between different indices gives the
strict inequalities in (\ref{jointorder}). The two places
$2n,2n+1$ in the full spectrum, counting from zero
with multiplicity, are occupied by the pair of index $n$.
Away from equality their parities, in that order, are
$-\sgn b_n$ and $\sgn b_n$. At equality both parities occur at
$x=n$. This gives an explicit conversion between the ordered spectrum
and Braak's two labels. A pair of index $n$ need not be in the
energy interval $[n,n+1)$.

There is a useful normalisation of (\ref{gapglobal}),
\begin{equation}
 x_{n,+}-x_{n,-}=2b_n\,M_n^*(X,Y),\qquad
 M_n^*(X,Y)>0,\qquad M_n^*(X,0)=1 .
 \label{gaa}
\end{equation}
The last equality is by analytic continuation to zero splitting.
Indeed changing the sign of $\Delta$ interchanges the two parities,
so that $\delta_n/(2\Delta)$ is analytic in $Y$ near zero. First
order perturbation theory in the displaced basis gives
$(-1)^n e^{-X/2}L_n(X)$ for this ratio at zero, where $L_n$ is
the Laguerre polynomial. This follows by expanding the diagonal
displacement matrix element
$\langle n|\exp[2g(a^\dagger-a)]|n\rangle=e^{-X/2}L_n(X)$.
The recursion gives $P_n(X,0)=(-1)^n(n!)^2 L_n(X)$.
At a zero of $L_n$, simplicity gives a local analytic root
$X=X(Y)$ of $P_n$. The numerator vanishes along it for $Y>0$,
so analytic division continues the quotient also at that point.
The signed constraint polynomial already occurs in the generalised
adiabatic approximation of Li and Batchelor \cite{GAA}. Equation
(\ref{gaa}) establishes the ordering exactly, leaving the magnitude
of the splitting and the centre of the pair to be determined.

There is a simple consequence at a zero of the Laguerre polynomial.
For fixed $X>0$ with $L_n(X)=0$, (\ref{gaa}) gives
\[
 x_{n,+}-x_{n,-}=
 \frac{2e^{-X/2}}{(n!)^2}P_{n,Y}(X,0)\Delta^3+O(\Delta^5).
\]
The coefficient is nonzero since zero is a simple eigenvalue of
the matrix in (\ref{pencil}). Thus the first order splitting
vanishes and the third order splitting is always present.
For a perturbative treatment of this case see
\cite[Sec.~6]{MP}.

\subsection{Spacings within a parity sector}

In the full spectrum the spacings within and between successive
pairs tend to zero and one respectively, in oscillator units
\cite{NRBW,Rudnick}. This also follows from (\ref{jointorder})
and $x_{n,p}=n+o(1)$. Each pair contributes one spacing of
each kind, so the limiting distribution assigns equal weight
to zero and one. Within one parity sector put
\[
 s_{n,p}=x_{n+1,p}-x_{n,p},\qquad
 \delta_n=x_{n,+}-x_{n,-}.
\]
The exact identity
\[
 s_{n,p}-1+p\delta_n=x_{n+1,p}-x_{n,-p}-1
\]
compares opposite parities at consecutive indices. For fixed
$g,\Delta>0$ the formula of Boutet de Monvel and Zielinski
\cite[Theorem 1.1]{BdMZ} reads in our numbering
\begin{equation}
 x_{n,p}=n+
 \frac{p(-1)^n\Delta}{\sqrt{2\pi g}}\,
 \frac{\cos(4g\sqrt{n+1}-\pi/4)}{(n+1)^{1/4}}
 +O(n^{-1/2+\epsilon}),\qquad 0<\epsilon<1/4 .
 \label{asymspacing}
\end{equation}
The factor $p(-1)^n$ is unchanged when $n$ increases by one
and the parity is reversed. The phase changes by $O(n^{-1/2})$,
so the two leading oscillations on the right of the identity
cancel up to $O(n^{-3/4})$. Hence by (\ref{gaa})
\[
 s_{n,p}-1=-p\delta_n+O(n^{-1/2+\epsilon})
          =-2p\,b_n M_n^*(X,Y)+O(n^{-1/2+\epsilon}).
\]

Combining (\ref{gapglobal}) with the argument of Rudnick
\cite[Secs.~2 and 3]{Rudnick} gives a constraint-polynomial
test for the two branches of the spacing formula in \cite{LLSB}.
For both parities simultaneously,
\[
 \sgn(s_{n,p}-1)=-p\,\sgn P_n(X,Y)
\]
apart from at most $O_{g,\Delta,\epsilon}(L^{3/4+\epsilon})$
indices $1\le n\le L$. Indeed, on $M\le n<2M$ the leading
term of $\delta_n$ dominates both errors unless
$|\cos(4g\sqrt{n+1}-\pi/4)|\le C M^{-1/4+\epsilon}$,
with $C$ sufficiently large. The phase crosses $O(\sqrt M)$
cosine zeros and its derivative is comparable to $M^{-1/2}$.
The small-cosine intervals therefore contain
$O(M^{1/4+\epsilon})$ integers each, including intervals meeting
the endpoints. Summation over dyadic ranges gives the bound.
Outside these intervals the higher member of a pair has its next
spacing below one and the lower member has its next spacing above one.

Li, Li, Sierra and Batchelor \cite{LLSB} calculated the leading
continuum density for $m_-\le n<m_+$ at high energy in a
window containing many oscillations. In our units the two
square-root cusps are at
\[
 s=1\pm\frac{2\Delta}{\sqrt{2\pi g}}\,m_+^{-1/4}.
\]
Replacing $m_+$ by $m_-$ gives the outer edges. The atomic
splitting in (\ref{ham}) is $2\Delta$. Both peaks occur in
each sector. Reversing parity interchanges the alternating
branches and leaves the leading density unchanged.

\subsection{Discussion}\label{sec:discussion}

The Yang-Baxter question has two parts. Can a transfer matrix
generate the Rabi Hamiltonian while its monodromy entries retain
a noncommuting algebra? Can the same exchange relation help us
calculate the spectrum on another space? Under the assumptions of
Section~\ref{sec:physical} the first possibility is excluded.
For the second we can use an ordinary spin-1 XXX chain.
The mixed commutator in (\ref{onecomm}) illustrates the difference.
It vanishes on the physical space under (\ref{classify}), whereas
its boundary matrix element on the auxiliary chain distinguishes the
two parities as a rational function at every admissible cutoff by
(\ref{boundarycomm}).

The physical result goes further than excluding an additional
polynomial integral of motion. One might have expected a
noncommuting monodromy whose only independent transfer coefficient
was the Hamiltonian itself. Equation (\ref{mainresult}) rules out
even this possibility for the rational permutation relation with
a constant numerical twist and polynomial oscillator coefficients.
The argument works at each positive $g,\Delta$, including a
Juddian crossing, in any finite auxiliary dimension. It is
independent of the obstruction to continuing the two endpoint
charges of Batchelor and Zhou \cite{BZ} in Section~\ref{n:sec:endpoints}.

The choice of operator algebra matters \cite{Links}. If the transfer
algebra generates $H_{\rm R}$ and each coefficient and its matrix
adjoint preserve the finite particle space, the same reduction
holds separately in each parity (\ref{coreform}). No bound on
the bandwidth is needed. A charge distinguishing the parities
alone is insufficient, as Section~\ref{n:sec:band} shows. On the
span of energy eigenvectors one can even introduce noncommuting
entries by using two already known eigenstates
(Section~\ref{sec:core}). Such a construction presupposes the
spectral information one seeks.

How many algebraically independent conserved quantities does the
transfer algebra supply? Caux and Mossel \cite{CM} consider sequences
of systems of increasing size. Here we keep the Rabi Hamiltonian
fixed. The answer under (\ref{mainresult}) is one. Any two members
are polynomials in the same variable and hence obey a polynomial
relation. At least one member is a nonconstant polynomial in
$H_{\rm R}$. It takes infinitely many values and so satisfies no
nonzero polynomial equation on its own.

The same count holds under the weaker hypothesis of
Appendix~\ref{app:core}. There is a conserved member nonconstant
in each parity. For any two members we obtain a polynomial relation
in each sector. Multiplying the two relations gives one valid on
the whole space. Parity is essential to Braak's labelling
\cite{Braak,BraakSym}, but it satisfies $\mathcal P^2=I$ and so
adds no algebraically independent quantity.

The ordering of the levels also helps explain their spacings. The sign of
$P_n$ tells us which member of pair $n$ lies higher. For all but
a vanishing fraction of indices, the higher member has a gap of
less than one oscillator quantum to the next level of its own
parity. For the lower member the gap exceeds one quantum.
Both peaks in the high-energy spacing density \cite{LLSB} occur
in each parity sector. They approach one another as the energy
increases. Within either sector the spacings in oscillator units
and the ratios of consecutive spacings tend to unity. The limiting
spacing distribution is concentrated at one. This regularity is
consistent with Braak's labelling \cite{BraakSym}. By itself it
cannot decide the Yang-Baxter question.

For the original chain we extract the coefficients by interpolation
in the number of copies. On the fixed chain (\ref{threegrid}) a
single pair of states suffices. At unit separation the coefficient
comes from the triplet-to-singlet block. The quantum determinant
would discard this information. The finite minors are nilpotent
by (\ref{grade}), and the two polynomials have too small a discrete
Wronskian degree to solve (\ref{usualxxx}) for a common eigenvalue.

How much of the construction is specific to the Rabi model?
The fixed chain accepts any polynomial pair of the prescribed
degrees from degree four onwards. This universality gives us a
sharp length bound, but also limits what the representation says
about integrability. It supplies no additional conserved charge
on the physical space. The Rabi interaction determines the
boundary data through the two lists of weights, without prior
knowledge of the energies. The convergence proof then identifies
the limiting zeros with the spectrum. For computation the Cauchy
matrix (\ref{M}) remains preferable to constructing a state on
$N$ spins.

The Toda representation explains how the same data determine
both the equation and its solutions. The coupling drops out of
the central determinant (\ref{introdet}) and reappears in its
borders. One insertion gives the two parity functions
(\ref{one}). Two insertions give the coefficients (\ref{two}).
Conversely (\ref{walk}) and (\ref{recover}) reconstruct both
solutions from these coefficients. The two terms in
(\ref{normal}) remove the periodic freedom of the difference
equation and select the parity. The unit shift acts on the
spectral argument. It cannot be realised by a polynomial raising
operator on the Rabi space. Nor does a change to other positive
integer steps give a rational ratio of the outer coefficients.
The obstruction (\ref{ratio}) follows from the very signs of the
constraint polynomials which order the levels.

There is also a simple interpretation of parity at finite $N$.
When the moment pivots are nonzero, changing parity changes just
one diagonal entry of the Toda matrix (\ref{todapencil}). When
the two polynomials have a common zero this description fails,
but the determinant formula remains valid. When they have no
common zero the two finite spectra together determine both lists
of weights as in Section~\ref{sec:toda}.

One question concerns the approximation of the spectrum. A Hermitian compression onto the displaced
states $e^{\pm gz}z^j$, $0\le j<N$, with both spin components,
retains the terminating spinors and their reflections. Its parity
determinants have real zeros and retain the Juddian factors, at
the cost of degree $2N$ in each parity. Can one choose positive
multipliers in (\ref{filter}) common to both lists so as to obtain
only real zeros at degree $N$, preserving (\ref{gcd}) and
(\ref{rate})? It would also be of interest to extend convergence
from fixed compact sets to a range of levels growing with $N$.

We return finally to the exchange relation.
For the spin-boson constructions discussed in the introduction,
open boundaries allow interactions excluded by the corresponding
twisted periodic construction \cite{Amico,AmicoSoV,Yao}.
Can one construct a double-row transfer matrix from local spin
and oscillator factors and reflection matrices, with noncommuting
monodromy entries, whose transfer algebra contains $H_{\rm R}$
at positive $g,\Delta$? The classification for (\ref{physicalRTT})
with a constant numerical twist leaves this question open.

\appendix
\numberwithin{equation}{section}
\section{Integer energies and the signs of the coefficients}\label{sec:sign}

\subsection{A test at an integer}

There are two different comparisons to make. The first locates a
region containing all doublets. In the symmetric tridiagonal form
of (\ref{constraint}) divide row and column $j$ by $\sqrt j$ and
reverse their order. Let $a^{(n)}$ be the annihilation matrix on the
first $n$ oscillator states, numbered $r=0,\ldots,n-1$. Put $j=n-r$.
The new diagonal is $X+Y/j-j$ and the links may be chosen positive,
$2g\sqrt{r+1}$. Completing a square gives
\begin{align}
 \frac{P_n(X,Y)}{n!}
 &=\det\left[2(a^{(n)}+gI)^\dagger(a^{(n)}+gI)
   +\diag_r\frac{(\Delta-j)^2}{j}
   +2(g^2+\Delta-n)I\right].\label{sq}
\end{align}
The first term is positive definite since $a^{(n)}$ is nilpotent
and $g>0$. In particular
\begin{equation}
 P_n(X,Y)=0\quad\Longrightarrow\quad g^2+\Delta<n .
 \label{inside}
\end{equation}

The second comparison excludes a level of just one parity. At
$x=m\in\N$ use the Frobenius solution of exponent $m$ with the
exponential removed. At $m=0$ the two exponents coincide and we
take the regular line. Put $s=m+1$. Its components are $t^m A(t)$ and
$t^{m+1}B(t)$, with $A(0)=1$, $B(0)=\Delta/s$. Write
$h_s=(1-t)B/A$ wherever $A\ne0$. This divides the ratio of the two components by
$t/(1-t)$. From (\ref{barg}),
\begin{equation}
 t(1-t)h_s'=\Delta(1-t)+[Xt(1-t)-s]h_s+\Delta t h_s^2,
 \qquad h_s(0)=\Delta/s .
 \label{hbar}
\end{equation}
Also $A'=-\Delta B$. Substitution in (\ref{ode}) at $x=-s$
with $X$ replaced by $-X$ gives, for $r=t/(1-t)$,
\[
 H(r)=A(t),\qquad \Delta\Phi(r)=(1-t)e^{-X(t-1/2)}B(t).
\]
At $t=1/2$ we thus have
\[
 F_{-p}(-s\mid-X)=A(1/2)-p B(1/2)/2 .
\]
For nonzero $A(1/2)$ this is $A(1/2)(1-p h_s(1/2))$.

We claim that $A>0$ and $0<h_s<1$ through the midpoint if
\begin{equation}
 I_s=\Delta\int_0^1 q^{s-1}
            \exp\!\left(\frac{X(1-q)}{2(1+q)}\right)\dd q\le1 .
 \label{is}
\end{equation}
Indeed $\Delta/s<I_s$ and the vector field at zero points inwards.
Up to a first contact with one, replace $h_s^2$ on the right of
(\ref{hbar}) by one. Integration of the linear inequality gives
\[
 h_s(t)<\Delta\int_0^1q^{s-1}
  \exp\!\left[X\left(t-\frac{tq}{1-t+tq}\right)\right]\dd q\le I_s .
\]
The first inequality is strict at $t>0$ since the replacement was
strict initially. For the second, the derivative of the difference
in parentheses is $1-q/(1-t+tq)^2\ge0$ for $t\le1/2$.
A bounded ratio precludes a first zero of $A$, by uniqueness of
the system away from the singularity. This proves the claim.

Since $(1-q)/(2(1+q))<-\tfrac14\log q$ for $0<q<1$, a convenient
sufficient condition is
\begin{equation}
 m+1\ge g^2+\Delta .
 \label{sharper}
\end{equation}
Indeed $I_s<\Delta/(s-g^2)$ for $s>g^2$. This improves the
sufficient condition $m\ge g^2+\Delta$ obtained by comparing the
unscaled ratio in \cite{BL}. For $g=1/2$, $\Delta=4/5$, $m=0$,
(\ref{is}) goes further. With $z=1/(1+q)-1/2$ use
$e^z<1+z+z^2$ for $0<z\le1/2$. The last polynomial integrates
to $5/4$, so $I_1<1$.

By (\ref{inside}) the reflected factors in (\ref{reflection}) are
therefore strictly positive at \emph{every} doublet. Differentiating
there and using the signs of $\Z_p'(n)$ found above yields the
individual signs
\begin{equation}
 \sgn\partial_X x_{n,p}=\sgn\partial_Y x_{n,p}
       =p(-1)^{n-j},\qquad Y=y_j(X).
 \label{individual}
\end{equation}
The two shifted energies pass through $n$ in opposite directions.
For the unshifted energies the $X$ derivative also contains $-1/4$.

\subsection{Two reflected energies}

Equation (\ref{reflection}) in the minor (\ref{cas}) gives
\begin{equation}
 T_k(n\mid X)=(-1)^{k+1}Y e^{-X}P_n(X,Y)P_{n-k}(X,Y)
                     T_k(k-n-1\mid-X),\qquad n\ge k .
 \label{refT}
\end{equation}
At finite $N>n$ the same formula holds with both $T$'s replaced by
$T_{k,N}$ and with the extra multiplier $\rho_{n,N}\rho_{n-k,N}$.
For $s=n-k+1$ satisfying (\ref{is}), $h_s$ starts above
$h_{s+k}$. At a first meeting the derivative of their difference
would be $kh_s/[t(1-t)]>0$, which is impossible. Equation
(\ref{wedge}) therefore gives $W_k(-s\mid-X)>0$.

A second range of positivity is useful when $\Delta$ is small.
For either sign of a real parameter $Z$ use $X=Z$ in (\ref{ode})
and set $U_s=H$, $V_s=\Phi$ at $x=-s$. Integrating gives
\begin{equation}
 V_s(r)=\int_0^1 q^{s-1}a_+(rq)U_s(rq)\dd q,\qquad
 U_s(r)=1-Y\int_0^r a_-(v)V_s(v)\dd v .
 \label{positive}
\end{equation}
Up to a first zero of $U_s$ in $[0,1]$ we have $0\le U_s\le1$.
Since $a_-(v)a_+(vq)\le e^{\max(0,-Z)/2}/(1+v)$, such a zero
is impossible if
\begin{equation}
 s>Y e^{\max(0,-Z)/2}\log 2 .
 \label{bound}
\end{equation}
In this range $m_s=V_s/U_s$ is positive and satisfies
\[
 r m_s'=-s m_s+a_+(r)+Yr a_-(r)m_s^2,\qquad
 m_s(0)=a_+(0)/s .
\]
For $k>0$, $m_s$ starts above $m_{s+k}$. At a first meeting the
derivative of their difference would be strictly positive. Thus
$m_s(1)>m_{s+k}(1)$. By (\ref{wedge}), $W_k(-s\mid Z)>0$ and
$T_k(-s\mid Z)>0$ for positive integer $k$.

Combining the two comparisons, we have
\begin{equation}
 \sgn T_k(n\mid X)=(-1)^{k+1}\sgn[P_n(X,Y)P_{n-k}(X,Y)]
 \label{sign}
\end{equation}
whenever $s=n-k+1\ge1$ and either $I_s\le1$ or
$s>Ye^{X/2}\log2$. Only the first comparison used $h_s<1$.
The second gives the sign of the minor without needing the signs
of both individual parity functions. In (\ref{sign}) one can
replace each polynomial by the corresponding difference of
ordered levels, by (\ref{gapglobal}).

\begin{figure}[tbp]
 \centering
 \includegraphics[width=\linewidth]{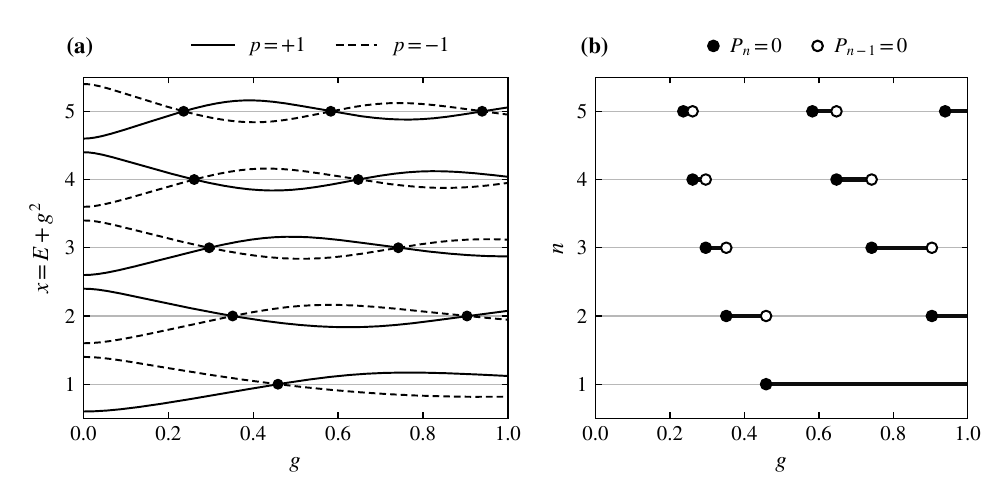}
 \caption{The quantum Rabi model at $\Delta=0.4$.
 (a) The two parities for the five excited levels of each parity with
 indices $1$ through $5$. Dots mark Juddian crossings.
 (b) The heavy intervals have $T_1(n)>0$ and the thin intervals have
 $T_1(n)<0$. A filled circle is a zero due to $P_n$ and an open circle
 one due to $P_{n-1}$. A crossing in (a) thus appears on two successive
 rows in (b) when both rows are shown. The second sufficient condition for (\ref{sign}) holds
 on the whole plot.}
 \label{fig:cross}
\end{figure}

Figure~\ref{fig:cross} illustrates (\ref{sign}). For example
$P_1=0$ at $g=\sqrt{1-\Delta^2}/2$. This accounts for the filled circle
on the first row and the open circle immediately above it. The curves
are obtained by diagonalising the two parity matrices. The endpoints
of the heavy intervals are obtained separately from (\ref{constraint}).

\subsection{Interlacing and the two adjacent zeros}

For fixed $X>0$ let $\nu_n$ count the roots of $P_n(X,\cdot)$ below
$Y$, with half weight at equality. Set $\nu_0=0$. The roots in successive
degrees strictly interlace. To see this we use the differential
equation of Kimoto, Reyes-Bustos and Wakayama
\cite[Proposition 7.1, Eq.~(7.2)]{KRW} with zero bias and
$t=z/X$. See also \cite[Supplemental Material, Eq.~(S124)]{Hidden} with $m=0$.
The corresponding operator on polynomials of degree less than
$n$ is
\begin{equation}
 {\cal L}_n=z(z+X)\frac{d^2}{dz^2}
  +[2X+(3-X)z-z^2]\frac{d}{dz}+1-X+(n-1)z .
 \label{twointerval}
\end{equation}
On $z^{j-1}$ the three coefficients at powers $j-2,j-1,j$ are
$Xj(j-1),j(j-X),n-j$. Hence the characteristic polynomial is
(\ref{constraint}). The matrix is similar to a real symmetric
tridiagonal matrix with nonzero links. Its eigenvalues are simple.

With weight $w=|z|e^{-z}$ the derivative part of (\ref{twointerval})
is $w^{-1}(z(z+X)wf')'$ acting on $f$. This gives symmetry in each
of the two positive inner products over $(-X,0)$ and $(0,\infty)$.
The boundary terms vanish. Compress $\mathcal L_{n+1}$ to the smaller
polynomial space. The change in quadratic form from $\mathcal L_n$ is
$\int z |f|^2 w\dd z$, strictly negative on the first interval and
strictly positive on the second. Applying compression interlacing
once in each inner product gives
$y_{n+1,j}<y_{n,j}<y_{n+1,j+1}$ for the ordered roots.

Consequently the increments of $\nu_n$ are $0,1/2,1$. Put $D_n^*=(-1)^nP_n(X,Y)$. Whenever $D_n^*\ne0$ its sign is $(-1)^{\nu_n}$. By (\ref{sign}) we have the exact
counting relation
\begin{equation}
 \nu_n-\nu_{n-1}=\frac{1+\sgn T_1(n)}{2},
 \qquad n>Ye^{X/2}\log2 .
 \label{count}
\end{equation}
An equality at either endpoint of the step gives the half increment.

We need only that $\nu_n$ is unbounded and $o(n)$.
The symmetric tridiagonal matrix has diagonal $j(j-X)$ and squared
link from $j-1$ to $j$ equal to $Xj(j-1)(n+1-j)$. Removing the first
$\lceil c\sqrt n\rceil$ sites for sufficiently large fixed $c$ leaves
a matrix strictly above $YI$ by diagonal dominance. Conversely, choose
any fixed number of disjoint adjacent pairs separated by at least one
unused site. In each pair the diagonal entries are fixed while the
link grows as $\sqrt n$. Each pair supplies a direction below $Y$,
and their span has the same property. This proves both assertions.
For the sharper asymptotic count of Juddian points see Kumar and
Rudnick \cite{Kumar}.

At $Y=y_j(X)$ the signs of $P_{n-1}$ and $P_{n+1}$ are
$(-1)^{n-j}$ and $(-1)^{n+1-j}$, respectively. By (\ref{inside})
the reflected factors in both adjacent minors are strictly positive.
Thus a doublet produces two simple zeros, with a definite orientation
for either $\theta=X$ or $\theta=Y$,
\begin{equation}
 \partial_\theta T_1(n\mid X)>0,\qquad
 \partial_\theta T_1(n+1\mid X)<0 .
 \label{orientation}
\end{equation}
Derivatives here are transverse parameter derivatives at the
doublet. These opposite signs account for the two different circles
in Fig.~\ref{fig:cross}.

\subsection{An obstruction for arbitrary integer shifts}

Suppose there is a common equation
\begin{equation}
 A(x)\Z_p(x+a)+B(x)\Z_p(x-b)=C(x)\Z_p(x),\qquad a,b\in\mathbb Z_{>0},
 \label{generalshift}
\end{equation}
with meromorphic coefficients and neither outer coefficient
identically zero. Taking the determinant against the middle column
forces
\begin{equation}
 \frac{B(x)}{A(x)}=\frac{T_a(x+a)}{T_b(x)} .
 \label{ratio}
\end{equation}
We show that the right side, even after cancellation, has infinitely
many zeros or poles on the positive real axis. In particular it cannot
be rational.

Suppose otherwise. On a sufficiently far right real ray the ratio is
finite, nonzero and of constant sign. At a large integer $n$ the signs
of the numerator and denominator are those of
$-D_{n+a}^*D_n^*$ and $-D_n^*D_{n-b}^*$ by (\ref{sign}).
If $D_m^*=0$ for some large $m$, take $n=m+b$. The denominator
vanishes, so $D_{m+b}^*$ or $D_{m+a+b}^*$ must vanish. Iteration
gives zeros with bounded gaps. This contradicts $\nu_n=o(n)$ since
each such zero contributes a half increment. Thus there are no
zeros of the sequence sufficiently far out.

The signs of $D_{n+a}^*D_{n-b}^*$ must now be constant.
There are arbitrarily long constant stretches of $\nu_n$ since
its increments on the tail are zero or one and $\nu_n=o(n)$.
On such a stretch the product is positive. Hence $\sgn D_m^*$
is eventually periodic with period $a+b$. The same stretches make
it constant. There can then be no further unit increments, contrary
to unboundedness. This proves the assertion. Multiplying both
solutions by a common nowhere vanishing entire function cannot
remove these real zeros and poles.

For equal steps an additional result holds. Even an arbitrary
common meromorphic rescaling cannot give rational coefficients
throughout the equation when the step is positive and rational.
The cross-ratio argument in Appendix~\ref{app:gauge} explains this
distinction.

\subsection{Signs up to the finite cutoff}

The compact estimate (\ref{rate}) does not directly cover integer
energies growing with $N$. Nevertheless for all sufficiently large
$N$, (\ref{sign}) holds for $T_{k,N}$ simultaneously throughout
$1\le k\le n<N$ in the two ranges stated there.

To see this, apply (\ref{Mellin}) at $-s,-s-k$ with parameter $-X$.
The uniform error of the densities is $O(q^N)$, so the error in
either $F_p(-s)$ is $O(q^N/s)$ and that in the difference between
its two values is $O(q^N k/[s(s+k)])$. Indeed the latter integral
has the extra factor $1-t^k$. Subtracting one column from the other
in (\ref{wedge}) gives
\begin{equation}
 W_{k,N}(-s)-W_k(-s)=O\left(q^N\frac{k}{s(s+k)}\right),\qquad
 W_k(-s)=\frac{k}{2s(s+k)}\{1+O(1/s)\}.
 \label{uniformsign}
\end{equation}
Here $W_{k,N}$ denotes (\ref{Wdef}) with $T_{k,N}$, and both
estimates are uniform for $k\ge1$. For the second, the Mellin density
of $\Phi$ has value $1/2$ at one by (\ref{Vol}). Replacing it by
this value in the difference costs at most a constant times
$\int_0^1t^{s-1}(1-t^k)(1-t)\dd t\le2k/[s^2(s+k)]$.
Use $H(-s)=1+O(1/s)$ and the same difference bound for $H$.
For the finitely many smaller admissible $s$, positivity for each
$k$ and the limit $W_k(-s)\to\Phi(-s)>0$ as $k\to\infty$ suffice.
The finite version of (\ref{refT}) now proves the assertion,
including the zeros. It concerns the reflected signs. It gives
no global reality condition on the finite roots.

\subsection{The energy derivative at a doublet}\label{n:app:judd}

At a Juddian crossing the denominator of (\ref{gap}) can be
computed from the terminating spinor and a finite recursion.
Write the two polynomials of the terminating spinor $J$ as
$A(t),B(t)$ with $\beta_0=1$, $a=\alpha_n=X\beta_{n-1}/\Delta$.
In the same gauge the reflected solution has components
\[
 (\widetilde A(t),\widetilde B(t))=
 e^{X(t-1/2)}(B(1-t),A(1-t)).
\]
At the doublet the two free initial data in (\ref{B}) are
$\beta_0,\alpha_n$. The limit in energy of the uncompleted left solution
has $\beta_0=1$ and $\alpha_n=\Delta\,\partial_x \beta_n(n)$, by removal of
the pole. It is therefore $\alpha J+\beta\mathcal PJ$, with
\begin{equation}
 \alpha+\beta\widetilde B(0)=1,\qquad
 \alpha a+\beta[t^n]\widetilde A(t)=\Delta\,\partial_x\beta_n(n).
 \label{n:solve}
\end{equation}
This two by two system is nonsingular by independence of the
two solutions. Differentiating the finite recursion up to $n$
suffices to form its right side. The midpoint gives
\begin{equation}
 \Z_p'(n)=(-1)^{n+1}n!\,2^n e^{-X/2}
     (\alpha-p\beta)[B(1/2)-pA(1/2)] .
 \label{n:term}
\end{equation}
The distinction between the terminating solution and the limit of
the normalised solution is important here.

\section{Convergent series for the parity functions}\label{app:series}

With $u$ as in (\ref{uv}), put $J_x=-Q_\lambda/u$. It follows from (\ref{linear}) that, with
primes now denoting differentiation in $t$,
\begin{equation}
 H_\lambda'=-YJ_x,\qquad
 hJ_x'=(x+t-Xh)J_x+H_\lambda,\qquad
 J_x(0)=-1/x .
 \label{HJ}
\end{equation}
Define polynomials of one variable by
\begin{align}
 C_0(t)&=1,\qquad I_n(t)=\int_0^1 u^n C_n(tu)\dd u,\notag\\
 (n+1)C_{n+1}(t)
   &=[n+1-X(1-t)]C_n(t)-(1-t)C_n'(t)-YI_n(t) .
 \label{poly}
\end{align}
Here $u$ under the integral is a dummy variable. The integral divides
the coefficient of $t^j$ by $n+j+1$. For $s=-x$ the expansion is
\begin{align}
 J_{-s}(t)&=\sum_{n\ge0}\frac{n!\,t^n C_n(t)}{(s)_{n+1}},\notag\\
 H_{1/2-s}(t)&=1-Y\sum_{n\ge0}
                  \frac{n!\,t^{n+1}I_n(t)}{(s)_{n+1}} .
 \label{inversefac}
\end{align}
In this display the argument of the second component is $t$ rather than
$L$. Integration gives the second line from the first. Substitution
into the other equation in (\ref{HJ}) using
\[
 \frac{s}{(s)_{n+1}}=\frac{1}{(s)_n}-\frac{n}{(s)_{n+1}}
\]
gives (\ref{poly}). Convergence and uniqueness at zero justify the
calculation. At $t=1/2$, $u=\Delta/2$, and
\begin{equation}
 \Z_p(x)=\frac{1}{\Gamma(-x)}
       +\sum_{n\ge0}\frac{n!\,d_{n,p}}{\Gamma(n+1-x)},\qquad
 d_{n,p}=\frac{p\Delta C_n(1/2)-YI_n(1/2)}{2^{n+1}} .
 \label{factorial}
\end{equation}
All dependence on the energy is now in the reciprocal gamma functions.
The first $m$ terms of the sum vanish individually at $x=m\in\N$.

\subsection{Bounds}

For a polynomial $R$ let $\widehat R$ denote the polynomial obtained
by taking absolute values of its coefficients. Set
$R_n(v)=C_n(1-v)$, $M_n(z)=\widehat R_n(1+z)$,
$B=|X|$ and $D=|Y|$. Write $\preceq$ for coefficientwise comparison.
The integral in (\ref{poly}) contains the argument $1-u+uv$ in
$R_n$, which becomes $1+uz$ at $v=1+z$. We obtain
\[
 (n+1)M_{n+1}\preceq
  \left[n+1+\frac{D}{n+1}+(1+z)(B+\partial_z)\right]M_n .
\]
Starting at one, replace the inequality by equality to obtain a
majorant. The operators commute and the common part is
$e^{-Bv}v\partial_v e^{Bv}$. For real $v\ge1$ this gives
\begin{align}
 M_n(v-1)&\le \frac{e^{-Bv}}{n!}\sum_{j\ge0}
             \frac{(Bv)^j}{j!}\prod_{k=1}^n(k+j+D/k)\notag\\
 &\le e^{2D} L_n(-Bv)\le \exp(2D+2\sqrt{nBv}).
 \label{major}
\end{align}
Indeed $\sum_{k\ge1}k^{-2}<2$ and
$e^{-w}\sum_{j\ge0}\binom{n+j}{j}w^j/j!=L_n(-w)$.
For the last inequality use $\binom nj\le n^j/j!$ in the Laguerre sum.

Take $v=1$ for $0\le t\le1/2$, and $v\ge1+|t|$ on compact
subsets of $|t|<1$. The factor $n!/\Gamma(n+1-x)$ grows at most
polynomially in $n$ on compact $x$ sets. Hence the completed series
converge locally uniformly, as do their $t$ derivatives. In particular
\begin{equation}
 |d_{n,p}|\le 2^{-n-1}
       \left(|\Delta|+\frac{D}{n+1}\right)e^{2D+2\sqrt{nB}} .
 \label{tail}
\end{equation}
For $\Re s$ tending to positive infinity the tail of (\ref{inversefac})
starting at $n=j$ is $O((\Re s)^{-j-1})$ at the midpoint. Keep the
first $j+1$ factors of $(s)_{n+1}$ and bound the remaining product below
by $n!/j!$ when $\Re s\ge1$. Since $C_1(t)=1-X(1-t)-Y$ this proves
(\ref{asym}) to the stated order and gives the full expansions used
in (\ref{Wasym}) and (\ref{recover}).

\subsection{Convergence of the Toda sums}

Set $x=n$ after multiplying $J_x$ by $1/\Gamma(-x)$.
The coefficient of $t^n$ from (\ref{inversefac}) is $n!C_n(0)$.
From (\ref{QH}) it is $(-1)^nn!\beta_n(n)$. Thus
\begin{equation}
 C_n(0)=(-1)^n P_n(X,Y)/(n!)^2.
 \label{constant}
\end{equation}
In particular (\ref{major}) gives subexponential growth for the two
sequences in (\ref{weights}).

For $s\ge0$ the factor $R(I,J)$ in (\ref{taus}) is, up to sign, the
determinant of the rectangular Cauchy matrix on $I,J$ augmented by $s$
columns $1,a_i,\ldots,a_i^{s-1}$. This follows by multiplying each row by
$\prod_{j\in J}(a_i+a_j)$ and evaluating the resulting polynomial
determinant. For $m=|I|$ its square is at most
$m^m\prod_{i\in I}(1+i)^{2s}$ by Hadamard's inequality.
All additional powers arising from a fixed list of insertions are
absorbed by the decaying weights when $|L|<1$.
The absolute sum at fixed $m$ is then bounded by
$m^m A^m B^{m-s}/[m!(m-s)!]$ for constants $A,B$ on compact
sets away from the poles. The sum over $m$ converges. Interchange the
two sets for negative $s$. This proof does not require convergence of
the untransformed sums at $L=1$.

\section{A quantitative convergence estimate}\label{app:rate}

One can see how a sizeable finite-$N$ correction to the geometric
rate may arise. For each fixed compact set of energies the errors in
(\ref{rate}) are in fact
\begin{equation}
 O\bigl(w_*^N\exp(CN^{2/3})\bigr).
 \label{refinedrate}
\end{equation}
Here and below $C$ may change from line to line. No optimality of the
correction is implied.

Write $R=1-h$, $0<h<1/2$, $|w|\le R$, $y=z\chi(w)$, $0\le z\le1$,
and put $L(t)=|y|/|1+ty|^2$. We use the estimates
\begin{equation}
 \max_{0\le t\le1}|1+ty|^{-1}\le4h^{-2},\qquad
 \max_{0\le t\le1}L(t)\le16h^{-4},\qquad
 \int_0^1\max_{0\le v\le t} L(v)\dd t\le(2\pi+4)h^{-2}.
 \label{chiest}
\end{equation}
For the first two, factor $(1-w)^2(1+ty)=(1-uw)(1-\bar u w)$
where $|u|=1$, $\Re u=1-2tz$. Each factor has modulus at least $h$.
Also their product in modulus is at least
$h |1+u| |1-w|/2$, by adding $1-uw$ and $u-w$. Hence
$(1-t)L(t)\le4h^{-2}$. To obtain the last estimate, let $a$ minimise
$|1+ty|$ on the interval and set $d=|1+ay|$. The integral equals
$\int_0^a L(t)\dd t+(1-a)L(a)$. The first term is at most $\pi/(2d)$,
since $|1+ty|^2\ge d^2+|y|^2(t-a)^2$. The second is covered by the
preceding inequality.

In the $j$th term of (\ref{Vol}) for $V(0,y)$, write $t_1,\ldots,t_j$
for the scaling variables and $T_i=t_1\cdots t_i$, $T_0=1$.
The successive straight paths have coordinates
$v_i=yT_{i-1}s_i$ with $0\le s_1\le\cdots\le s_j\le1$. Thus the integrand is
\[
 Y^j a_+(yT_j)
   \prod_{i=1}^j yT_{i-1} a_+(v_i)a_-(t_i v_i)
\]
with measure $\prod_i\dd s_i\dd t_i$. Put $b(v)=1/2-1/(1+v)$.
The alternating signs of the exponents are important. Indeed
\[
 \sum_{i=1}^j |b(v_i)-b(t_i v_i)|
 \le \sum_{i=1}^j\int_{T_i}^{T_{i-1}}s_i L(s_i t)\dd t
 \le (2\pi+4)h^{-2}.
\]
The remaining exponential in $a_+(yT_j)$ is bounded by $\exp(C/h^2)$.
Apart from $T_{i-1}$, the algebraic factor of each pair, including
$y$, is at most $16h^{-4}$ by (\ref{chiest}). The ordered simplex
has volume $1/j!$, and $\int_{[0,1]^j}\prod_i T_{i-1}\dd t_i=1/j!$.
We conclude for either sign of $X$ that
\[
 |V(0,y)|\le4h^{-2}e^{C/h^2}
    \sum_{j\ge0}\frac{(16|Y|h^{-4})^j}{(j!)^2}
 \le e^{C'/h^2}.
\]

Cauchy's estimate now bounds the error of the filtered kernels at
$r=1$ by $E_N=O((w_*/R)^N e^{C'/h^2})$, uniformly for real
$0\le z\le1$. The same bound holds when $|z|\le h^2/8$, since then
$|z\chi(w)|\le1/2$. Choose $h=N^{-1/3}$ for large $N$. As above the
determinant and the solution of (\ref{f}) have error $O(E_N)$, the
latter uniformly on the real interval and on this small complex disc
by substitution in the integral equation. After subtraction of $l$
Taylor terms the error divided by $s^l$ is $O(E_N h^{-2l})$.
Use Cauchy's estimate for $s\le h^2/16$ and the individual coefficient
bounds on the remaining interval. The Mellin argument therefore gives
(\ref{refinedrate}), since the fixed power of $h^{-1}$ can be absorbed
in the exponential.

\section{Computing the coefficients from the weights}\label{app:kernel}

Put $\mu=y+1/2$, $\lambda=x+1/2$ and $A_i^\pm=P_i(\pm X,Y)/(i!)^2$. To evaluate (\ref{two}) without enumerating subsets, set
\[
 f_i=\frac{(M c_\mu)_i}{\Delta\sqrt L\,e^{-X/2}},\qquad
 h_j=\sum_{l\ge0}\frac{f_l}{l+j+1}.
\]
The equation $(I+BCDC)M=B$ gives
\begin{align}
 f_i&=\frac{A_i^+L^i}{y-i}
    -Y A_i^+L^{i+1}\sum_{j\ge0}\frac{A_j^-L^j}{i+j+1}h_j,
 \label{algorithm}\\
 \frac{K(\lambda,\mu)}{\Delta\sqrt L\,e^{-X/2}}
     &=\sum_{i\ge0}\frac{f_i}{x-i}. \label{algorithm2}
\end{align}
At order $n$ only $i\le n$ contributes and the right side of
(\ref{algorithm}) uses $h_j$ only through order $n-i-1$. Thus each step
is finite. The same column yields
\[
 \frac{Q_\mu}{\Delta\sqrt L\,e^{-X/2}}=\sum_i f_i,\qquad
 H_\mu=1+YL\sum_{j\ge0} A_j^-L^j h_j.
\]
All three series can be transformed in the same way.
If a series has coefficients $k_j$ in $L$, its
coefficients in $t=L/(1+L)$ are $k_0$ and
$\sum_{j=1}^n\binom{n-1}{j-1}k_j$ for $n\ge1$. Evaluate this new
series at $t=1/2$.

For a tail bound suppose $x,y\notin\N$, $x\ne y$, and put
$\delta_x=\dist(x,\N)$ and $p_x=2|x|+2|X|+Y/\delta_x$.
A coefficientwise majorant for the absolute coefficients of
$\sum \beta_j t^j$ in (\ref{B}) is
\[
 e^{-|X|t}(1-t)^{-|x|-2|X|-Y/\delta_x}.
\]
Indeed the majorising recurrence has multipliers
$j+|x|+|X|+Y/\delta_x$ and $|X|$ before division by $j+1$.
Using (\ref{QH}) on $|t|=r<1$ bounds both $|H_\lambda|$ and
$\delta_x|Q_\lambda/(\Delta\sqrt L\,e^{-X/2})|$ by $(1-r)^{-p_x}$.
Equation (\ref{kernel}) bounds the transformed series in
(\ref{algorithm2}) on the same circle by
\[
 M_r=\frac{\delta_x^{-1}+\delta_y^{-1}}{|x-y|}
          (1-r)^{-p_x-p_y}.
\]
Cauchy's estimate gives the error after keeping degrees $0,\ldots,N-1$
at the midpoint as at most $M_r(2r)^{-N}/(1-1/(2r))$ for $1/2<r<1$.
The divided difference was used for the bound only.

\section{Changing the common normalisation}\label{app:gauge}

One might try to remove the obstruction in (\ref{ratio}) by allowing
both solutions to acquire the same meromorphic factor,
not identically zero, with zeros and poles. For equal positive rational steps even this freedom
cannot give a common three-term equation with rational coefficients.

First take an integer step $h>0$ and put
\[
 f(x)=\frac{\Z_+(x\mid X)}{\Z_-(x\mid X)},\qquad
 w(x)=-\frac{\Z_-(-x-1\mid-X)}{\Z_+(-x-1\mid-X)},\qquad
 f_j=f(x+jh).
\]
Form the cross-ratio
\begin{equation}
 R_f(x)=\frac{(f_0-f_1)(f_2-f_3)}{(f_0-f_2)(f_1-f_3)}
 \label{crossratio}
\end{equation}
and similarly $R_w$. If $A(x)Q(x+h)+B(x)Q(x-h)=C(x)Q(x)$
holds for both commonly rescaled functions, taking determinants
of successive pairs gives
\[
 R_f(x)=\frac{A(x+h)B(x+2h)}{C(x+h)C(x+2h)} .
\]
The one- and two-step minors are nonzero as functions by (\ref{Wasym}).
In particular $C$ cannot vanish identically. The cross-ratio is
independent of the common factor.

Suppose $R_f$ rational. On a sufficiently far right half-plane
$w$ is bounded and analytic by (\ref{Mellin}), since the gamma factors
cancel. From (\ref{asym}) we have $w(x)=-1+\Delta/(x+1)+O(x^{-2})$
on the positive ray, with an expansion to all orders. Thus $w(n)$ is
eventually negative and strictly decreasing. By (\ref{reflection})
$f(n)=w(n)$ except when $P_n=0$. The count preceding
(\ref{orientation}) leaves at most $O(\sqrt M)$ exceptions up to $M$.
Consequently $R_f(n)=R_w(n)$ with the same order of exceptions.
Clearing denominators gives an analytic function of polynomial growth
in the half-plane vanishing at those integers. It vanishes identically.
Indeed division by a sufficiently high power of $x+1$ gives a bounded
analytic function. Under a conformal map to the disc the indicated
zeros violate the Blaschke condition, since the sum of $1/n$ over the indicated
integers diverges \cite{Rudin}. Hence $R_f=R_w$ meromorphically.

Choose a block of $3h$ consecutive sufficiently large integers without
a zero of $P_n$. In each progression modulo $h$ the first three
values $f=w$ are distinct. Equality of the cross-ratios determines
each next value uniquely on the projective line. Thus $f=w$ at all
subsequent integers. In particular none is Juddian, since there
$f(n)=\Z_+'(n)/\Z_-'(n)>0$.

Now displace the first three arguments in one progression by a small
$t$. There is a unique fractional linear map $M_t$ taking the three
values of $w$ to those of $f$. It is analytic near $t=0$ and $M_0$
is the identity. The same map takes $w(n+t)$ to $f(n+t)$ as germs
at zero for every later $n$ in the progression, again by the
cross-ratios. Differentiation gives
\[
 f'(n)-w'(n)=c_0+c_1 w(n)+c_2 w(n)^2
   =\frac{2}{\Delta e^{-X/2}P_n(X,Y)\Z_+(-n-1\mid-X)^2}.
\]
The real constants come from differentiating $M_t$ and are fixed
within each progression modulo $h$. The last equality
follows by differentiating (\ref{refall}) without the cutoff and
using (\ref{reflection}). The polynomial on the left has eventually
constant sign since $w(n)$ decreases to $-1$. Hence $\sgn P_n$ is
eventually periodic, contrary to the argument after (\ref{ratio}).

Finally, let $h=a/b$ with $a,b$ positive integers and let
$V(x)$ be the column of the two commonly rescaled solutions.
Iteration of the recurrence in both directions expresses
$V(x-a),V(x),V(x+a)$ as linear combinations of $V(x),V(x+h)$
over $\mathbb C(x)$. The three columns therefore satisfy a
nontrivial relation over this field. Neither outer coefficient
can vanish identically, since each adjacent pair has a determinant
which is nonzero as a meromorphic function by (\ref{Wasym}).
The common rescaling merely multiplies this determinant by the
two corresponding factors. This gives the excluded integer step $a$.

\clearpage
\section{Beyond polynomial monodromies}\label{app:core}

In Section~\ref{sec:core} we required the transfer algebra to
generate the Hamiltonian. Here we prove (\ref{coreform}) assuming
only that the algebra contains a conserved element nonconstant on
each parity sector. The proof uses the columns of a monodromy
coefficient and those of its adjoint at different stages.

\newcommand{\C}{\mathbb C}
\newcommand{\D}{\mathcal D}
\newcommand{\W}{\mathcal W}
\newcommand{\A}{\mathcal A}
\newcommand{\Pp}{\mathcal P}
\newcommand{\T}{\mathcal T}
\newcommand{\LL}{\mathcal L}
\newcommand{\RR}{\mathcal R}
\newcommand{\id}{\mathrm{id}}
\newcommand{\arx}[1]{\href{https://arxiv.org/abs/#1}{arXiv:#1}}
\subsection{The answer depends on the operator algebra}\label{s:first}

Use the notation of Section~\ref{sec:physical}, with oscillator frequency one,
\[
 H=N+g(a+a^\dagger)\sigma_x+\Delta\sigma_z,\qquad
 N=a^\dagger a,\qquad \Pp=(-1)^N\sigma_z,\qquad g,\Delta>0 .
\]
Write $\Pi_p=(I+p\Pp)/2$ and $J_p=H|_{\Pi_p}$, $p=\pm1$. On the
finite particle space $\D$ the two Jacobi matrices have diagonal
$n+p(-1)^n\Delta$ and links $g\sqrt{n+1}$, $n\ge0$.
Let $\A$ be the algebra of matrices with finitely many nonzero
entries in each row and each column in the oscillator and spin basis.
Equivalently $K$ and its matrix adjoint carry $\D$ into itself.
These operators are closable on $\D$. No bound on the number,
location or magnitude of the entries of different rows is imposed.

Take the ordinary permutation relation with any finite auxiliary
dimension $l$, $\eta\ne0$,
\begin{align}
 R(z)&=zI+\eta\mathsf P,\qquad
 R(u-v)U_1(u)U_2(v)=U_2(v)U_1(u)R(u-v),\label{s:rtt}\\
 U(u)&=A+B/u+\cdots,\qquad t(u)=\tr(GU(u)).
\end{align}
The series may be formal, with a common power removed and $A\ne0$.
All coefficients of all entries belong to $\A$.
The numerical twist $G$ and $A$ may be singular.
Write $\T$ for the unital algebra generated by the coefficients of
$t(u)$. We require $H\in\T$ as an algebraic identity on $\D$.

Under these assumptions the answer is
\begin{equation}
 U(u)=\sum_{p=\pm1}\Pi_p f_p(u,H)M_p(H).
 \label{s:classification}
\end{equation}
Each $M_p$ is an auxiliary matrix independent of $u$ with polynomial
entries, and the coefficients of $f_p$ are polynomials. The first
nonzero order can be different in the two sectors. All entries at
all orders commute. The oscillator reflection must be allowed in the
answer. For example $U=I(1+H/u+\Pp/u^2)$ with $\tr G=1$ generates
$H$ and contains $\Pp$. Conversely (\ref{s:classification}) always
satisfies RTT. Generation still has to be checked for any proposed
choice of the factors.

In fact it suffices that $\T$ contain a conserved element which is
nonconstant on \emph{each} parity. We prove this version. The key
fact is the following statement about a single operator. Let
$\LL K=HK$, $\RR K=KH$. Then for $K\in\A$,
\begin{equation}
 F(\LL,\RR)K=0\quad\hbox{for some }0\ne F\in\C[x,y]
 \quad\Longleftrightarrow\quad
 K\in\C[H]+\Pp\C[H].
 \label{s:curve}
\end{equation}
The reverse implication uses $F=x-y$. The forward implication
will take three steps. First the row and column conditions force
finite bandwidth in the presence of a polynomial relation. A
difference equation along the diagonals then reduces the problem
to oscillator polynomials times geometric sequences. Finally we
use the polynomial calculation of Section~\ref{sec:physical}. Readers interested
only in the case of a prescribed finite bandwidth can start with Section~\ref{s:band} after
the examples.

\subsection{Three tests of the assumptions}

\subsubsection{A two-level construction on the Hilbert space}

Choose two normalised eigenvectors of distinct energies $E_1,E_2$.
Write $P$ for their joint projection, $e_{ij}=|i\rangle\langle j|$
for the corresponding matrix units extended by zero, and
$c=(E_1+E_2-\eta)/2$. Put
\[
 D=H(I-P)+cP,\qquad
 G=\diag\left(\frac{E_1-c}{\eta},\frac{E_2-c}{\eta}\right),\qquad
 U_{ij}(u)=\delta_{ij}(uI+D)+\eta e_{ji}.
\]
Here $\tr G=1$. On the two levels this is the fundamental
permutation solution shifted by $c$. On their complement it is
scalar in the auxiliary space. Directly,
\[
 t(u)=uI+H,\qquad
 [U_{12}(u),U_{21}(v)]=\eta^2(e_{22}-e_{11}) .
\]
One can divide $U$ by $u$ to obtain the convention of (\ref{s:rtt}).
For real $\eta>|E_1-E_2|$ the twist is even positive definite.
All identities hold on the common invariant span of the
eigenvectors, or on the smooth domain of $H$. The spectral
matrix units are bounded, and the difference from $(uI+H)I_l$
has finite rank. A nonzero eigenvector cannot have finite support
because of the nonzero Jacobi links. The spectral units do not
preserve $\D$. This construction works for any self-adjoint
system with two such levels. It presupposes spectral information.

\subsubsection{A construction on the finite particle space alone}

A second example uses no spectrum. Define
$\Phi_p:\C[x]\to\Pi_p\D$ by $\Phi_p h=h(J_p)e_0$.
The nonzero links make each $\Phi_p$ an algebraic isomorphism.
The four operators $s_{pq}=\Phi_p\Phi_q^{-1}\Pi_q$, with
the natural inclusions understood, are matrix units commuting
with $H$. Label the two parities by $1,2$ and put
\[
 U_{ij}(u)=\delta_{ij}(uI+H-\eta I/2)+\eta s_{ji},
 \qquad G=I_2/2 .
\]
Again $t(u)=uI+H$ and the entries do not commute. In this
case every column is finite. Each $s_{pq}$ maps the initial
$n+1$ basis vectors into their span in the target parity.
Some rows of each cross block must be infinite by
(\ref{s:curve}). In fact even the first row cannot have finite
support. Indeed $e_n^t=e_0^t r_n(J_p)$ for a polynomial $r_n$.
Intertwining gives $e_n^t s_{pq}=e_0^t s_{pq} r_n(J_q)$ on the source.
A finite first row would make every row finite, contradicting
(\ref{s:curve}).

\subsubsection{A transfer algebra active on only one parity}

For use in the proof we recall the one-sector example of
Section~\ref{sec:core}. Write $p\ne q$,
let $X=\Pi_p\sigma_x\Pi_q$, and put $R_p(u)=\Pi_p(u-H)^{-1}$
as a series at infinity. The matrix
\begin{equation}
 U(u)=\begin{pmatrix}I-\eta R_p(u)&R_p(u)X\\0&0\end{pmatrix},
 \qquad G=E_{11}
 \label{s:oneparity}
\end{equation}
has finite bandwidth coefficient by coefficient. Substitution in
(\ref{s:rtt}) uses $XR_p=0$ and
$R_p(v)-R_p(u)=(u-v)R_p(u)R_p(v)$. The commutator of the two
nonzero entries at $u,v$ is $-\eta R_p(u)R_p(v)X$.
The trace generates $\Pi_p$ and every $\Pi_p H^k$, but acts
by constants on the other parity. Thus even an infinite family
of conserved coefficients on one parity alone is insufficient.

It remains to prove (\ref{s:curve}). First we bound degree growth
in the two spectral polynomial bases. We then convert the degree
bounds for an operator and its transpose into a common bandwidth.
Section~\ref{s:band} uses this band and the commutator argument
of Section~\ref{sec:commH} to obtain the parity polynomials.

\subsection{How a polynomial relation forces finite bandwidth}\label{s:growth}

This step uses the growth of the Jacobi coefficients and the
spectral measures. It is independent of RTT. Work with one block
$X:\Pi_q\D\to\Pi_p\D$, allowing $p=q$. Represent it on polynomials
by $T=\Phi_p^{-1}X\Phi_q$. The transpose block gives the map
$T^\natural=\Phi_q^{-1}X^t\Phi_p$. We use a bilinear pairing,
so that for all polynomials $f,h$
\begin{equation}
 \int f(x)(Th)(x)\,\dd\mu_p(x)
   =\int (T^\natural f)(y)h(y)\,\dd\mu_q(y).
 \label{s:duality}
\end{equation}
This identity needs only finite vectors. The measures $\mu_p,\mu_q$ are the spectral measures of the unit vacuum vectors for $J_p,J_q$. They are
positive with real orthonormal polynomials. The transpose exists
on polynomials precisely because each row is finite.

Write $p_n(x)=T(y^n)$. If $F(x,y)=\sum_{j=0}^d f_j(x)y^j$
annihilates the block, applying the relation to $J_q^n e_0$ gives
\begin{equation}
                 \sum_{j=0}^d f_j(x)p_{n+j}(x)=0 .
 \label{s:momentrec}
\end{equation}
In particular the generating function $\sum_{n\ge0}p_n(x)z^n$
is rational over $\C(x)$. The same holds for $T^\natural$
with $F(y,x)$ in the interchanged variables. We will prove
\begin{equation}
         \deg p_n\le n+C,\qquad \deg T^\natural(x^n)\le n+C .
 \label{s:degree}
\end{equation}
Since the Jacobi basis and the monomials are related by a triangular
change of basis preserving degree, the two bounds are exactly
a finite band bound.

\subsubsection{Two estimates for the measures}

Only crude estimates are needed. For a constant $C$ which may
increase from line to line we have
\begin{equation}
 \int |x|^k\,\dd\mu_p(x)\le C^{k+1} k!,\qquad
 \mu_p(\{\lambda\})\ge
 \exp[-C(1+\lambda)\log(2+\lambda)]
 \quad(\lambda\ge1\text{ an eigenvalue}).
 \label{s:measure}
\end{equation}
For the first use $\|J_p^k e_0\|\le C^k k!$ by successive application.
For the second, the form bound
$J_p\ge N/2-C$ gives $\langle N\rangle\le2(\lambda+C)$ in a
normalised eigenvector. At least half its squared norm lies on
the first $O(1+\lambda)$ sites. The forward recurrence there
bounds the components by $|v_0|[C(1+\lambda)]^{C(1+\lambda)}$.
Since the mass is $|v_0|^2$, the second estimate follows.

The spectrum is bounded below. In any interval $[L,2L]$ with
$L$ large one can choose at least $cL$ distinct eigenvalues
at mutual distances greater than two. Indeed the displaced
oscillator and the bounded diagonal perturbation give
$|\lambda_{n,p}-(n-g^2)|\le\Delta$ by the min--max principle.
Taking every sufficiently large fixed integer step in $n$ suffices.
No fine asymptotic expansion is required.

The recurrence and its transpose also give
\begin{equation}
 \deg p_n\le C(n+1),\qquad
 \|p_n\|_1\le C^{n+1},
 \label{s:rough}
\end{equation}
where the norm is the sum of the absolute coefficients, and similarly
for the transpose. For the degree use (\ref{s:momentrec}) and divide
by $f_d$. For the norm solve the recurrence on a fixed circle of
radius greater than one avoiding the zeros of $f_d$. The maximum
there grows at most geometrically, and Cauchy's estimates give
the result. If $d=0$ then $T=0$.

\subsubsection{The outer zeros of a rational family}

We give the detail that prevents cancellations in the moment
argument. Reduce the rational generating function to
\[
 \sum_{n\ge0}p_n(x)z^n=\frac{S(x,z)}{D(x,z)},\qquad
 D(x,z)=1+\sum_{j=1}^b d_j(x)z^j ,
\]
with relatively prime numerator and denominator over $\C(x)$.
A polynomial in $z$ is harmless. Write $\deg_\infty$ for degree
of numerator less degree of denominator and put
$\alpha=\max_{d_j\ne0}\deg_\infty(d_j)/j$.
If $\alpha\le1$, coefficient comparison already gives
$\deg p_n\le n+C$. Suppose then that $\alpha>1$.

Choose a positive integer $m$ with $a=m\alpha$ integral. Set
$x=w^{-m}, z=w^a t$. The transformed denominator $D_*(w,t)$
is regular in $w$ at zero and $D_0(t)=D_*(0,t)$ is nonconstant
with $D_0(0)=1$. Multiply the transformed numerator by $w^h$
with $h$ a sufficiently large nonnegative integer so it too is
regular there. We have
\[
 \sum_{n\ge0}Q_n(w)t^n=\frac{S_*(w,t)}{D_*(w,t)},\qquad
 Q_n(w)=w^{an+h}p_n(w^{-m}).
\]
Each $Q_n$ is a polynomial since it is a Laurent polynomial
regular at zero. Let $r$ be the least modulus of a zero of $D_0$
and $b_0=\deg D_0$.

There are a fixed $j_0$, a constant $c>0$ and an infinite
subsequence on which
\begin{equation}
                |[w^{j_0}]Q_n|\ge c r^{-n}n^{-2}.
 \label{s:large}
\end{equation}
To see this, use coprimality over $\C(w)$ to write
$A S_*+B D_*=c(w)$ with $A,B$ polynomials in $t,w$ and
$c(w)$ a nonzero polynomial, clearing denominators as necessary.
If $k$ is its order at zero, take the coefficient of $w^k$
after division by $D_*$. The right side is $c_k/D_0(t)$.
Its Taylor coefficients cannot all be bounded by $O(r^{-n}n^{-2})$,
since that bound gives a bounded function up to a pole on
$|t|=r$. On the left the coefficients are fixed finite linear
combinations of bounded-index $w$ coefficients of $Q_{n-i}$ for
finitely many shifts $i$, apart from an initial polynomial.
This proves (\ref{s:large}). In particular $\deg p_n=\alpha n+O(1)$
on this subsequence.

Put $\rho=n^{-1/(2m)}$ and $\epsilon=1/(4mb_0)$. On $|w|\le4\rho$
and $|t|\le r(1-n^{-\epsilon})$,
\[
 |D_0(t)|\ge n^{-\epsilon b_0},\qquad
 |D_*(w,t)-D_0(t)|=O(\rho)=o(n^{-\epsilon b_0}).
\]
The first estimate follows by factoring $D_0$. Cauchy's estimate
in $t$ now gives
\begin{equation}
 \max_{|w|\le4\rho}|Q_n(w)|\le r^{-n}\exp(Cn^{1-\epsilon}).
 \label{s:small}
\end{equation}
Rotate $p_n$ by a phase and take its coefficientwise real part,
calling the result $P_n$, so the coefficient in (\ref{s:large})
keeps its absolute value. This operation preserves the upper bound
(\ref{s:small}) for the corresponding real polynomial in $w$, by
reflection of the disk. Here $P_n$ denotes only this real polynomial,
unrelated to the constraint notation in Section~\ref{sec:finite}.

At some $w_0$ with $|w_0|=\rho$ the absolute value of that real
polynomial in $w$ is at least $c r^{-n}n^{-2}\rho^{j_0}$.
Jensen's inequality for zeros about $w_0$, with radii $2\rho$
and $3\rho$, shows that there are $O(n^{1-\epsilon})$ zeros
in $|w|\le\rho$, counted with multiplicity. Each root of $P_n$
of modulus greater than $\sqrt n$ supplies roots there under
$x=w^{-m}$. Thus on the same subsequence
\begin{equation}
 d_n=\deg P_n=\alpha n+O(1),\qquad
 k_n=\#\{\zeta:P_n(\zeta)=0,\ |\zeta|>\sqrt n\}
          =O(n^{1-\epsilon}).
 \label{s:few}
\end{equation}

\subsubsection{The contradiction from the transpose}

Let $b_n$ be the leading coefficient of $P_n$. Form the real
polynomial
\[
 h_n(x)=\operatorname{sgn}(b_n)\prod_{|\zeta|>\sqrt n}\frac{x-\zeta}{|\zeta|},
\]
using all outer roots with multiplicity. Its coefficient norm
is at most $2^{k_n}$. For $x>\sqrt n$ the product $P_n(x)h_n(x)$
is nonnegative. By (\ref{s:large}) and the elementary bound on
the coefficients of a product of linear factors,
\[
 |b_n|\prod_{|\zeta|>\sqrt n}|\zeta|\ge e^{-Cn}.
\]
Indeed the exponents in $Q_n(w)$ have spacing $m$ and are
nonnegative. The coefficient selected at $j_0$ is therefore
at most $\lfloor j_0/m\rfloor$ places below the leading
coefficient of $P_n$, even after taking real parts. Each elementary symmetric product of
that bounded order uses at most a fixed power of $\sqrt n$ from
the inner roots and the number of summands is polynomial in $n$.

Choose $\max(1/2,1-\epsilon,1/\alpha)<\beta<1$.
In $[n^\beta,2n^\beta]$ choose an eigenvalue $\lambda$ of $J_p$
at distance at least one from all outer roots. This is possible
by (\ref{s:few}) and the separated set of eigenvalues above.
Every inner factor has magnitude at least $\lambda/2$ and for
each outer root
$|\lambda-\zeta|/|\zeta|\ge1/(1+\lambda)$.
Consequently this one mass contributes at least
\[
 \mu_p(\{\lambda\}) e^{-Cn}
       (\lambda/2)^{d_n-k_n}(1+\lambda)^{-2k_n}
   \ \ge\ \exp\big((\alpha\beta-o(1))n\log n\big)
\]
to the integral of $P_n h_n$. On the part of the spectrum
below $\sqrt n$ the absolute contribution is at most
$\exp((\alpha/2+o(1))n\log n)$ by (\ref{s:rough}) and the lower
spectral bound. It cannot cancel the displayed mass.

On the other hand this integral is the real part after phase
rotation of $\int h_n p_n\,\dd\mu_p$. By (\ref{s:duality}) its
absolute value is at most
\[
 \int |(T^\natural h_n)(y)|\,|y|^n\,\dd\mu_q(y)
 \le \exp\big((1+o(1))n\log n\big).
\]
Indeed $T^\natural h_n$ has degree $O(k_n+1)$ and coefficient
norm at most $\exp(O(k_n+1))$ by the transpose of (\ref{s:rough}).
Use (\ref{s:measure}) and $k_n=o(n)$. This contradicts $\alpha\beta>1$.
Interchange $T,T^\natural$ to conclude (\ref{s:degree}).
Explicitly, the orthonormal polynomial of degree $j$ is carried
by $T$ to degree at most $j+C$. Its entry in row $i$ vanishes
for $i>j+C$. The estimate for $T^\natural$ gives zero for
$j>i+C'$. Taking the larger bound over the four blocks gives
a common finite bandwidth for this operator. The bound can
depend on the polynomial relation. Only this step uses both
finiteness conditions in a substantial analytic way.

\subsection{From a finite band to a polynomial in each parity}\label{s:band}

Use the unnormalised basis $v_n^p=\sqrt{n!}\,e_n^p$. In this basis
\[
 J_p v_n^p=g v_{n+1}^p+(n+p(-1)^n\Delta)v_n^p+gnv_{n-1}^p .
\]
Write $Xv_n^q=\sum_{r=-b}^b c_r(n)v_{n+r}^p$, suppressing terms
of negative index. Let $F_d$ be the highest total degree part
of the nonzero polynomial $F$. In the coefficient of $v_{n+r+d}^p$
in $F(\LL,\RR)Xv_n^q$, the terms involving $c_r$ give precisely
\[
               g^d F_d(1,E)c_r(n),\qquad Ef(n)=f(n+1).
\]
All other terms use diagonals of index greater than $r$. This
follows by taking every step upward to reach the indicated
offset. The coefficients in the other terms are polynomials in
$n$ and $(-1)^n$ with finitely many shifts. Since $F_d(1,E)$
is nonzero, descent in $r$ makes every $c_r(n)$ eventually a
finite sum of $p(n)\zeta^n$ with $p$ polynomial and $\zeta\ne0$.
Indeed an annihilating constant coefficient recurrence for the
inhomogeneous part can be multiplied into the equation. A zero
characteristic root only affects an initial segment.

To put this into oscillator form, use the result directly for
$r\ge0$. For $r=-h<0$ apply it also to the transpose in the
orthonormal basis. The upward coefficient of that transpose in
the unnormalised basis is
$c_{-h}(n+h)n!/(n+h)!$. Thus the falling factorial needed for
$a^h$ divides the expression on the tail. The spin labels of
$v_n^p$ depend only on $p$ and the parity of $n$. Their selectors
are linear combinations of $1$ and $(-1)^n$. Combining blocks,
we obtain
\begin{equation}
 K=K_{\rm fin}+\sum_{\zeta\in S}K_\zeta\,\zeta^N,\qquad
 K_\zeta\in\W={\rm Mat}_2(\C\langle a,a^\dagger\rangle),\qquad
 S\subset\C^\times\ \text{finite}.
 \label{s:geometric}
\end{equation}
Here the oscillator generators obey $[a,a^\dagger]=1$, and
$K_{\rm fin}$ has only finitely many nonzero entries.
Distinct nonzero geometric factors are independent on every
diagonal on a tail, by the constant coefficient recurrence or
its confluent Vandermonde matrix. A polynomial oscillator matrix
vanishing on a tail vanishes identically. Left and right
multiplication by $H$ preserve each summand type in
(\ref{s:geometric}). Hence the relation holds separately on each.

For finite support use the original parity Jacobi bases.
In each block the matrices $J_p^i e_0e_0^t J_q^j$, $i,j\ge0$,
are a basis of the finite support matrices, by triangularity.
The two actions correspond to multiplication by two independent
indeterminates. A nonzero polynomial cannot kill a nonzero member.
Thus $K_{\rm fin}=0$.

For $\zeta\ne\pm1$, move the geometric factor to the right.
The right Hamiltonian becomes
$N+g(\zeta a^\dagger+\zeta^{-1}a)\sigma_x+\Delta\sigma_z$.
In spin axes diagonalising $\sigma_x$ the action $\LL-\RR$
on a highest normal symbol in spin position $i,j$, $i,j=\pm1$,
has degree-one multiplier
\[
             g\{i(z+w)-j(\zeta z+\zeta^{-1}w)\}.
\]
This nonzero linear form and $zw$ are algebraically independent.
The latter is the leading multiplier of $\RR$. Expand $F$ in
$(x-y)^a y^b$ and retain maximal $a+2b$. On any nonzero entry
of the leading symbol the displayed independence prevents
cancellation. Thus no such $\zeta$ occurs.

At $\zeta=1$ a polynomial operator outside $\C[H]$ has unbounded
degree along its iterated commutators with $H$. Otherwise their
span would be finite dimensional and invariant, contrary to
Section~\ref{sec:commH}. The first iterate exceeding the original degree has
purely off-diagonal leading symbol and is still annihilated by
$F$. On one such nonzero component the two multipliers are
$\pm2g(z+w)$ and $zw$, again algebraically independent.
Thus $K_1\in\C[H]$. At $\zeta=-1$ write
$K_{-1}(-1)^N=(K_{-1}\sigma_z)\Pp$ and use $[H,\Pp]=0$.
This proves (\ref{s:curve}).

\subsubsection{Two consequences for the exchange algebra}

An operator from parity $q$ to parity $p$ is regarded as a full
matrix by setting all other blocks to zero. By (\ref{s:curve}) a
nonzero block with $p\ne q$ satisfies no nonzero polynomial
relation in $J_p$ on the left and $J_q$ on the right. A block
from a parity to itself satisfying such a relation is a polynomial
in that Jacobi matrix.

Let $D=\sum_p\Pi_p d_p(H)$ be conserved in $\A$ and suppose a
finite dimensional space is stable under $\ad_D$. If $m$ is the
characteristic polynomial of the restriction, every block $X_{pq}$
of any member satisfies the relation with polynomial
\begin{equation}
                 m(d_p(x)-d_q(y)).
 \label{s:CH}
\end{equation}
If either polynomial $d_p,d_q$ is nonconstant then
(\ref{s:CH}) is nonzero. In particular, if the space contains a
matrix with a nonzero cross block, both $d_p$ must be constants.
If both are nonconstant, the space consists of conserved matrices.
The single-parity version holds with one nonconstant polynomial.
These statements apply also to a commuting matrix by taking a
one-dimensional space.

\subsection{The first two orders of RTT}\label{s:five}

Suppose $\T$ contains $C$ commuting with $H$ and nonconstant in
each parity, as holds for $C=H$. By (\ref{s:curve}),
$C=\sum_p\Pi_p c_p(H)$ with both $c_p$ nonconstant.
The trace coefficients commute among themselves, hence with $C$.
By (\ref{s:CH}) we may write
\begin{equation}
                   t(u)=\sum_p\Pi_p T_p(u,J_p),
 \label{s:tp}
\end{equation}
where $T_p(u,x)$ is a formal series with polynomial coefficients.
Both series have some coefficient nonconstant in $x$ since
$C\in\T$. We will exclude a cross block in any entry of $U$.

The first two orders of RTT are
\begin{align}
 [A_{ij},U_{kl}(v)]&=0,\notag\\
 [B_{ij},U_{kl}(v)]&=\eta\{U_{kj}(v)A_{il}-A_{kj}U_{il}(v)\}.
 \label{s:cov}
\end{align}
Each $A_{ij}$ commutes with $C$, hence is polynomial in each
parity. In the presence of a nonzero cross block the commutation
equation forces the two polynomials to be the same constant,
by (\ref{s:curve}) applied to their difference in independent
variables. Thus $A$ is numerical.

Replace $U$ by $LUR$ with constant invertible auxiliary matrices
$L,R$, changing $G$ to $R^{-1}GL^{-1}$. This preserves RTT,
the trace and the presence of cross blocks. We may take
$A=\diag(I_r,0)$ with $r\ge1$. Put $b=\tr(GB)$. Then
\begin{equation}
 [b,U(v)]=\eta\{U(v)GA-AGU(v)\},\qquad
 [B_{ij},t(v)]=-[b,U_{ij}(v)] .
 \label{s:double}
\end{equation}
Let $\mathfrak b$ be the linear span of the entries of $B$.
It is a Lie algebra by (\ref{s:cov}), with brackets
\begin{equation}
 [B_{ij},B_{kl}]=\eta(A_{il}B_{kj}-A_{kj}B_{il}).
 \label{s:lie}
\end{equation}
Every member acts by commutation on the finite dimensional span
of the entries at each fixed order of $U$. Since $b$ is conserved,
(\ref{s:CH}) applied at an order with a cross block gives
$b=b_+\Pi_++b_-\Pi_-$ with numerical $b_\pm$.

If $b_+=b_-$, (\ref{s:double}) gives $[B_{ij},t(v)]=0$. Each
$B_{ij}$ therefore commutes with $C$ and is a polynomial on
each parity. Hence all $B_{ij}$ commute among themselves.
Equation (\ref{s:lie}) makes $B$ proportional to $A$ with a
common operator coefficient. For every off-diagonal pair $i,j$
we have $B_{ij}=0$. Taking $i\le r$ and $j>r$ or vice versa
in (\ref{s:cov}) kills every column or row outside the active block.
Taking distinct $i,j\le r$ shows that the active block is scalar
in auxiliary space. Thus $U=A f$ for a single operator series
$f$. Since $t$ is nonconstant on each parity, $\tr(GA)\ne0$
and $f=t/\tr(GA)$ has no cross block, a contradiction.
This argument includes $r=l=1$.

We can now assume $b_+\ne b_-$. The eigenspaces of $\ad_b$
split $\mathfrak b$ into its diagonal part and the two
individual cross directions. This splitting takes place inside
$\mathfrak b$, since the projections are polynomials in $\ad_b$.
For any diagonal linear combination of the $B_{ij}$, the
corresponding combination in the second identity of (\ref{s:double})
has a diagonal left side and a purely off-diagonal right side
in physical parity. Both vanish. Hence that member of $\mathfrak b$
commutes with $C$, and (\ref{s:CH}) on the entry spans makes it
constant on each parity.

For opposite weight elements $X:p\leftarrow q$ and
$Y:q\leftarrow p$, the commutator is diagonal. Thus $XY$ and
$YX$ are scalars on their sectors. If either is nonzero they
are the same nonzero scalar there, by associativity. In this
case $X$ is invertible between the two cores and the inverse
is a multiple of $Y$. Each of the two weight spaces then has
dimension one by composing with that inverse. Otherwise all
opposite products vanish and the cross spaces form an abelian
ideal with abelian quotient.

\subsubsection{Why only ranks one and two remain}

For $r\ge2$ the active $B_{ij}$ give an image of
$\mathfrak{gl}_r$ by (\ref{s:lie}), with scale $\eta$ and a
transpose. The traceless part must act faithfully. Indeed if
it vanishes, every active off-diagonal entry vanishes. The
brackets with the active diagonal differences then kill all
rectangular entries. Equation (\ref{s:cov}) again forces
$U=A f$, which was excluded. Simplicity of $\mathfrak{sl}_r$
proves faithfulness.

If all opposite products vanish, $\mathfrak b$ is solvable,
so $r=1$. If an opposite product is nonzero, then
$\dim\mathfrak b\le4$ by the preceding paragraph. Rank one
is solvable by (\ref{s:lie}) and cannot contain the three
generators $X,Y,[X,Y]$ of a copy of $\mathfrak{sl}_2$.
For $r\ge2$ the inequality $r^2-1\le4$ forces $r=2$.
We treat these two possibilities separately. In particular
nothing has been assumed about the rank of the twist.

\subsection{Exclusion of the two remaining ranks}

\subsubsection{Rank two}

Identify the two parity spaces using an invertible cross element.
In these coordinates $\mathfrak b$ is a subalgebra of two by two
scalar matrices on the parity index, tensored with the identity
on one common core. Its active traceless image is the full
traceless algebra, since it is three dimensional and consists
of commutators. The element $(B_{22}-B_{11})/\eta$ has adjoint
eigenvalues $0,2,-2$ there by (\ref{s:lie}), and only the
additional eigenvalue zero on scalars. The rectangular $B$ entries
would have weights $1$ or $-1$ and therefore vanish. Equation
(\ref{s:cov}) kills all rows and columns of $U$ outside the first two.

The active two by two twist has distinct eigenvalues. Otherwise
the action $U\mapsto\eta(UG-GU)$ in (\ref{s:double}) would be
nilpotent, whereas $\ad_b$ has nonzero weights on $\mathfrak b$.
Diagonalise this twist by an auxiliary similarity. The operators
$B_{12},B_{21}$ now have opposite nonzero weights and are both
nonzero by faithfulness. Relabel $p,q$ and use the identification
$X=B_{12}/\eta:q\to p$. In these coordinates
\[
 B_{12}=\eta E_{pq},\qquad B_{21}=\eta E_{qp}.
\]
The second normalisation follows from
$[B_{12},B_{21}]=\eta(B_{22}-B_{11})$ and
$[B_{22}-B_{11},B_{12}]=2\eta B_{12}$.

By (\ref{s:double}) $U_{11}$ preserves parity. Write its diagonal
as $(M,N)$, now with operator series $M,N$ on the common space.
Taking in order $[B_{12},U_{11}]$, $[B_{21},U_{11}]$ and
$[B_{12},U_{21}]$ in (\ref{s:cov}) gives
\begin{equation}
 U_{12}=(N-M)E_{pq},\qquad U_{21}=(N-M)E_{qp},
 \qquad U_{22}=\diag(N,M).
 \label{s:two}
\end{equation}
The equal-entry RTT equation gives
$[U_{11}(u),U_{11}(v)]=0$. In the equation for
$[U_{11}(u),U_{22}(v)]$ the right side is a difference of
products $U_{21}U_{12}$, zero on the $p$ block. Hence
$[M(u),N(v)]=0$ as well. All coefficients of $M,N$ commute.

It follows that $c_p(J_p)$ commutes with $Xc_q(J_q)X^{-1}$,
since both are polynomials in these coefficients. The latter
operator belongs to the row and column finite algebra on
the $p$ sector because $X^{-1}$ is a multiple of the opposite
cross element. By (\ref{s:curve}) in that sector it equals
$h(J_p)$ for some polynomial $h$. This would give
\[
                     h(J_p)X-Xc_q(J_q)=0 ,
\]
a forbidden nonzero polynomial relation on $X$, since $c_q$
is nonconstant. This excludes rank two.

\subsubsection{Rank one}

Take $A=E_{11}$. If $G_{11}=0$, then $(AG)^2=(GA)^2=0$.
The first map in (\ref{s:double}) has cube zero, which is
impossible on a cross entry. Thus $G_{11}\ne0$. Scale the
twist to set this entry equal to one, rescaling $b,t$ accordingly.
The transformations preserving $A$ allow $G=\diag(1,G_0)$.
Indeed for $G=\left(\begin{smallmatrix}1&h\\ k&D\end{smallmatrix}\right)$
multiply $G$ on the left and right by the unit triangular
matrices eliminating $k$ and $h$ respectively. The inverse
operations on $U$ preserve $A$.

Write
\[
 X_j=B_{1j},\quad Y_i=B_{i1},\quad D_{ij}(u)=U_{ij}(u)
 \qquad(i,j>1).
\]
By (\ref{s:double}) the $X_j$ have weight $-\eta$ and the $Y_i$
weight $\eta$. If all vanish, (\ref{s:cov}) leaves only $U_{11}$
and the trace has no cross block. We may assume some $X_k\ne0$.
If necessary take the transpose in both auxiliary and physical
indices. Transposition reverses the product in RTT, preserves
the symmetric flip, and transposes the twist and the trace.
It preserves the hypotheses since $J_p^t=J_p$.
Choose the labelling so $X_j:p\leftarrow q$. We know that
\[
          X_j Y_i=Y_i X_j=0,\qquad
          B_{ij}=[X_j,Y_i]/\eta=0\quad (i,j>1).
\]

For brevity write $P_u=T_p(u,J_p)$ and $Q_u=T_q(u,J_q)$.
Let $C(u)=\tr(G_0 D(u))$, so $U_{11}=t-C(u)$.
From (\ref{s:cov}) or (\ref{s:double}) the only nonzero blocks
of the remaining entries are
\begin{align}
 U_{1j}(u)&=(X_jQ_u-P_uX_j)/\eta,\qquad
 U_{i1}(u)=(Q_uY_i-Y_iP_u)/\eta,\notag\\
 D_{ij,p}(u)&=X_jQ_u Y_i/\eta^2,\qquad
 D_{ij,q}(u)=Y_iP_u X_j/\eta^2 .
 \label{s:rankone}
\end{align}
For the second line take $[X_j,U_{i1}]=\eta D_{ij}$.
In particular $C_p(u)C_p(v)=0$ and $C_p(u)X_k=0$.
Applying $[U_{11}(u),U_{11}(v)]=0$ to $X_k$ gives
\begin{equation}
               C_p(v)P_uX_k=C_p(u)P_vX_k .
 \label{s:cancel}
\end{equation}

Contract the full RTT equation with the twist in the first space,
\begin{equation}
 (u-v)[t(u),U_{1k}(v)]
    =\eta\{U(v)GU(u)-U(u)GU(v)\}_{1k}.
 \label{s:contract}
\end{equation}
To exhibit the cancellation, the $p\leftarrow q$ block of
$\eta(U(v)GU(u))_{1k}$ is
\[
 P_v X_k Q_u-P_vP_uX_k+2C_p(v)P_uX_k .
\]
Indeed the correction from $U_{11}(v)$ is
$-C_p(v)(X_k Q_u-P_uX_k)=C_p(v)P_uX_k$. The lower block
contributes
\[
 \frac{1}{\eta^2}\sum_{i,j>1}
 (X_jQ_v-P_vX_j)(G_0)_{ji}Y_iP_uX_k
 =C_p(v)P_uX_k ,
\]
since $X_jY_i=0$. Thus the two corrections have the same sign.
Their antisymmetric part vanishes by (\ref{s:cancel}). Equations (\ref{s:rankone}) and
(\ref{s:contract}) therefore give $F(\LL,\RR)X_k=0$ coefficient
by coefficient, where, with $P(u)=T_p(u,x)$ and $Q(u)=T_q(u,y)$,
\begin{equation}
 F=(u-v)(P(u)-Q(u))(P(v)-Q(v))
       -\eta\{P(u)Q(v)-P(v)Q(u)\}.
 \label{s:F}
\end{equation}

This series has a nonzero polynomial coefficient. For let the
first nonzero terms of $\partial_x P$ and $\partial_y Q$ be
$a(x)u^{-i}$ and $b(y)u^{-j}$. Both exist by hypothesis.
With $z=1/u,w=1/v$ the lowest total degree term of
$zw\,\partial_x\partial_y F$ is
\[
       -(w-z)a(x)b(y)(z^i w^j+z^j w^i).
\]
For $i=j$ the two monomials coincide and add. The terms
multiplied by $\eta$ enter one degree later.
This contradicts (\ref{s:curve}) for $X_k\ne0$. Here the
nonconstancy in both parities is essential, as
(\ref{s:oneparity}) illustrates.

\subsection{Completion of the classification}\label{s:seven}

There is consequently no cross entry. Restrict to one parity
and remove any initial zero coefficients in that sector. The
leading matrix in that sector commutes entrywise with the
monodromy and hence with $c_p(J_p)$. Its entries are polynomials
in $J_p$ by (\ref{s:curve}). If any one is nonconstant, every
monodromy entry in that sector is a polynomial by the same
argument.

Otherwise the leading matrix is numerical. The first identity
of (\ref{s:double}) preserves each coefficient span, and the
commutator on its left is with a polynomial in $J_p$, since all
trace coefficients are such polynomials. By (\ref{s:CH}) this
commutator vanishes, including when that polynomial is constant.
The second identity gives commutation of each entry of the next
matrix with the trace and hence with $c_p(J_p)$. Those entries
are polynomials too. Apply (\ref{s:CH}) to their actions in
(\ref{s:cov}). The actions vanish, giving
\[
 U_{kj}(v)A_{il}=A_{kj}U_{il}(v),\qquad
 U_{kj}(v)\tr(GA)=A_{kj}t(v)
\]
in this sector. The trace is nonconstant, so $\tr(GA)\ne0$.
This proves polynomial membership in the remaining case.

In both cases the proportionality with $A$ follows from
(\ref{s:cov}). Divide $A$ by the greatest common divisor of its
entries in $\C[J_p]$. A B\'ezout combination of the resulting
primitive entries equals one and gives the common scalar series
in that polynomial ring. Restoring the initial powers separately
gives (\ref{s:classification}). This also explains why a single
common auxiliary direction need no longer occur.

\subsection{Implications for the integrability question}

The requirement that the transfer algebra generate $H$ still leaves considerable freedom on other domains. The first two examples give exactly
the same transfer matrix as the scalar construction, although their
entries fail to commute. Neither supplies an additional conserved
quantity or a way to find the spectrum. Thus a test based on
generation and noncommuting entries alone would accept a construction
available for almost any discrete Hamiltonian.

The positive result allows arbitrary functions of the number
operator, arbitrary finite bands and even every permutation matrix
of the oscillator basis in the starting algebra. The common core
for an entry and its adjoint is a real restriction. For example,
generic oscillator displacements leave this class. No claim is
made for other exchange relations, infinite auxiliary spaces or
generation by operator limits.

The separate matrices in (\ref{s:classification}) are necessary.
For instance $U=(1+H/u)(\Pi_+ E_{11}+\Pi_- E_{22})$ with $G=I_2$
gives $t=1+H/u$. The degree estimate in Section~\ref{s:growth} and
the cancellation in (\ref{s:cancel}) are the steps specific to the
larger operator algebra.

\section{The physical exchange algebra}\label{app:exchange}
\subsection{The two Yang--Baxter limits}\label{n:sec:endpoints}

Restore the units of energy for a moment and write
\begin{equation}
 H_{\omega,d}=\omega a^\dagger a+G_0(a+a^\dagger)\sigma_x+d\sigma_z ,
 \qquad G_0>0 .
 \label{n:restore}
\end{equation}
The transfer matrices of \cite{BZ}, Eqs.~(11) and (15), take
a simple form for one spin. With the couplings in (\ref{n:restore})
and $Q=a+a^\dagger$ they are
\begin{align}
 d=0:\quad & t(u)=\eta(u+H_{\omega,0}/G_0),\qquad
             \eta=\omega/G_0,\notag\\
 \omega=0:\quad & t(u)=2u+\eta H_{0,d}/G_0 .
 \label{n:twists}
\end{align}
In the first case the spin twist commutes with $\sigma_x$,
and in the second the oscillator twist commutes with $Q$.
The two extra conserved quantities are consequently $\sigma_x$
and $Q$, up to normalisation. Can these be the ends of a continuous
family of conserved quantities? This was the interpolation considered
after Eq.~(15) of \cite{BZ}. There is a simple obstruction even
if the intermediate operators have no prescribed algebraic form.

For $\omega,d>0$ take $g=G_0/\omega$ and $\Delta=d/\omega$.
By (\ref{inside}) every doublet has physical energy
\begin{equation}
 E_{\rm phys}=n\omega-G_0^2/\omega>d .
 \label{n:neg}
\end{equation}
Thus the negative spectrum is simple for every interior point,
including points with degeneracies higher up. Let $C$ be any
self-adjoint observable strongly commuting with $H_{\omega,d}$
and put $B_C=(C-\mathrm i)^{-1}$. For every continuous $\phi$ of
compact support in $(-\infty,0)$ we have
\begin{equation}
 [\mathcal P,B_C\,\phi(H_{\omega,d})]=0 .
 \label{n:negative}
\end{equation}
Each negative energy eigenline is preserved by $B_C$ and by parity.

Approach either endpoint along any sequence in the interior with
the other parameter tending to a strictly positive value. The
Hamiltonians converge in the strong resolvent sense. Indeed they
converge on the finite particle core, which is still a core at
$\omega=0$ since the Hermite span is a core for position.
For a vector $v$ in this core,
$(H_{\omega,d}-\mathrm i)^{-1}(H_{\rm end}-\mathrm i)v\to v$
by the resolvent bound. Density gives the assertion, also with
$+\mathrm i$, and approximation by polynomials in the two resolvents
gives strong convergence of $\phi(H_{\omega,d})$.
Thus even weak convergence of $B_C$ to the proposed endpoint
resolvent would give (\ref{n:negative}) there, since $\|B_C\|\le1$.

Both endpoint charges $C_0$ are odd under parity. The odd part
of their resolvent is $C_0/(1+C_0^2)$. At $d=0$ choose $\phi$
nonzero at the displaced ground energy $-G_0^2/\omega$.
The odd part is $\sigma_x/2$ and cannot annihilate that subspace.
At $\omega=0$ use the representation in which $Q$ is multiplication
by $q$. The negative energy branch is $-\sqrt{d^2+G_0^2q^2}$.
Choose $\phi$ nonzero on part of it away from $q=0$. Multiplication
by $q/(1+q^2)$ cannot annihilate this part either. Both limits
contradict (\ref{n:negative}).

Thus neither specified charge is a continuous limit from the
interior. In fact, when the proposed weak limit is itself the
resolvent of a self-adjoint observable at $\mathrm i$, convergence
is also strong, since $\|B_Cv\|^2=\operatorname{Im}\langle v,B_Cv\rangle$.
The argument with (\ref{n:negative}) applies more generally to
any weak limit of these resolvents. The interpolation argument concerns the extra charges
in the constructions giving (\ref{n:twists}). The
restriction (\ref{classify}) concerns the exchange algebra directly.

\subsection{Conserved matrices of finite bandwidth}\label{n:sec:band}

Parity is an example of a conserved quantity which lies outside
the polynomial algebra of Section~\ref{sec:physical}. We can allow
it, and indeed arbitrary functions of oscillator number on each
of finitely many diagonals, in the question about conserved
quantities. If $K$ is any such matrix, with two by two blocks in
spin, then on the finite particle space
\begin{equation}
 [H_{\rm R},K]=0
 \quad\Longleftrightarrow\quad
 K=A(H_{\rm R})+\mathcal P B(H_{\rm R}),\qquad A,B\in\mathbb C[E].
 \label{n:band}
\end{equation}
Indeed (\ref{s:curve}) with $F(x,y)=x-y$ gives the forward
implication. The converse follows from parity conservation.
On a sector the power $J_p^k$ has a nonzero $k$th outer diagonal
since all links are nonzero. Thus the degrees of $A+pB$ and hence
of $A,B$ are bounded by the bandwidth.

The commutant alone does not settle the exchange question.
It is instructive to see exactly what fails. Put
$\Pi_\pm=(I\pm\mathcal P)/2$ and form the matrix units
\[
 e_{11}=\Pi_+,\quad e_{22}=\Pi_-,\quad e_{12}=\Pi_+\sigma_x,
 \quad e_{21}=\sigma_x\Pi_+ .
\]
They obey the matrix unit relations since $\sigma_x$ reverses parity.
Thus $U_{ij}(u)=\delta_{ij}I+\eta e_{ji}/u$ satisfies
(\ref{physicalRTT}). With $G=\diag(1,0)$ the trace is
$I+\eta\Pi_+/u$. It is conserved and nonscalar, although the
monodromy entries do not commute. This example uses oscillator
reflection. Its trace measures parity alone and cannot generate
the Hamiltonian.

\subsection{Meromorphic dependence on the spectral parameter}\label{n:app:factor}

For a meromorphic matrix $U(u)$ with entries in $\mathcal W$ the assumption
at infinity in (\ref{physicalT}) may be dropped. Here we require
the normally ordered coefficients to be meromorphic on the complex
plane, $[t(u),H_{\rm R}]=0$, the entries to be polynomials at regular points, RTT to hold at every regular
pair, and $t(v)$ to be nonscalar at some regular $v$. In fact the normal monomials which occur
form a finite set. Otherwise one could choose a regular point outside
the countable union of the zeros and poles of all the nonzero
coefficient functions. At that point there would be infinitely
many terms.

Let $\mathcal V$ be the finite dimensional span of the matrices
$U(u)$ and $\mathcal V_0$ the subspace whose entries commute with
all entries of $U(v)$ at all regular $v$. A nonscalar entry of any
member of $\mathcal V_0$ suffices by the argument after (\ref{cov}).
Otherwise $\mathcal V_0$ consists of numerical matrices. Choose
regular $u_n\to\infty$ with $U(u_n)\ne0$. After scalar normalisation
and passage to a subsequence, $S_n=c_nU(u_n)\to A\ne0$.
Equation (\ref{physicalcomp}) gives $A\in\mathcal V_0$ and
\[
 [u_n(S_n)_{ij},U_{kl}(v)]\ \longrightarrow\
       \eta\{U_{kj}(v)A_{il}-A_{kj}U_{il}(v)\}.
\]
Project $u_n S_n$ onto any complement of $\mathcal V_0$ along
$\mathcal V_0$. These projections converge to some $B$, since finitely
many of the commutator maps on the left already have joint kernel
$\mathcal V_0$ in $\mathcal V$. On the complement their combined map
has a continuous inverse on its range. Thus (\ref{cov}) holds and
$\tr(GB)$ commutes with $H$ by linearity. In (\ref{twoC}) and
(\ref{cov}) use the span of the entries at a fixed $v$.
This proves the same conclusion, now with $f$ meromorphic in
$u$ and polynomial in $H$.

\subsection{Separate oscillator and spin factors}

We give another exclusion which removes the polynomial restriction
on the oscillator at the cost of a local factorisation. Take auxiliary
dimension two and
\begin{equation}
 U(u)=L^a(u)L^s(u),\qquad t(u)=\tr U(u) ,
 \label{n:separate}
\end{equation}
with each factor satisfying (\ref{physicalRTT}) for the same $\eta$.
They act respectively on oscillator and spin. Each has a nonzero
leading matrix after scalar normalisation at infinity. The oscillator
coefficients may be arbitrary endomorphisms of the finite particle space.
A constant numerical twist can be included in the first factor.
Suppose that $H_{\rm R}$ belongs to the unital algebra generated
by the coefficients of $t$. We show that this is impossible for
$g\Delta\ne0$.

First, any conserved sum $D\otimes I+I\otimes S$ of an oscillator
and a spin operator is scalar. Taking the spin trace gives
$[D,a^\dagger a]=0$, so $D$ is diagonal in oscillator number.
The diagonal oscillator blocks then give $[S,\sigma_z]=0$.
The adjacent blocks give
\[
 (D_{n+1}-D_n)\sigma_x+[S,\sigma_x]=0 .
\]
It follows that $S$ and $D$ are both scalar.

The entries of $L^s$ have no common invariant spin line. Such a line
would be preserved, after tensoring with the oscillator, by $H_{\rm R}$
and hence by both $\sigma_z$ and $\sigma_x$. By (\ref{cov}) and
irreducibility the leading matrix of $L^s$ is numerical. It is
invertible, as we now check.

If it has rank one, numerical invertible multiplications on the
left and right reduce it to $E_{11}$, preserving RTT and the span
of all entries. Write the next coefficient as $S$. Equation
(\ref{cov}) gives
\[
 [S_{ij},L^s_{kl}(v)]
 =\eta\bigl(L^s_{kj}(v)\delta_{i1}\delta_{l1}
           -\delta_{k1}\delta_{j1} L^s_{il}(v)\bigr).
\]
Thus $S_{22}$ is scalar and $[S_{12},S_{21}]=\eta S_{22}$ makes
it zero by the spin trace. The two commuting operators $S_{12},S_{21}$
have weights $-\eta,\eta$ for $\ad S_{11}$. In two spin dimensions
a nonzero weight requires two distinct eigenvalues of $S_{11}$,
and opposite nonzero weight spaces consist of opposite matrix units.
At least one of $S_{12},S_{21}$ is therefore zero. If $S_{12}=0$
the second column of $L^s$ vanishes. In the first column the
entries have weights $0,\eta$, so they are simultaneously triangular
when $S_{21}\ne0$. The case $S_{21}=0$ gives the transposed argument.
If both vanish only $L^s_{11}$ remains and its coefficients commute.
All cases contradict irreducibility.

Absorb the invertible leading matrix in $L^a$ and write
\[
 L^s=I+S/u+\cdots,\qquad L^a=A+B/u+\cdots .
\]
The entries of $A$ commute with both factors and hence with
$H_{\rm R}$. By the conserved sum argument $A$ is numerical.
For $L^s$ equation (\ref{cov}) gives the $\mathfrak{gl}_2$ brackets
on the entries of $S$ up to scale and transposition. In particular
$C\mapsto\tr(CS)$ on traceless matrices is a nonzero multiple of
a representation of $\mathfrak{sl}_2$. It is faithful. Otherwise
simplicity would make it zero, and (\ref{cov}) would make $L^s$
a scalar auxiliary matrix with commuting entries. The image is
traceless on spin by the commutator relations, and $\tr S$ is scalar
by irreducibility.

The coefficient of $1/u$ in $t$ is $\tr B+\tr(AS)$, a conserved
sum. Consequently $\tr(AS)$ is scalar, forcing $A=cI$, $c\ne0$.
For the product $U$ the first two matrices are now $cI$ and
$B+cS$. Tracing (\ref{cov}) over the second auxiliary space shows
that every entry of $B+cS$ commutes with $t(v)$ and hence with
$H_{\rm R}$. Each entry is again a conserved sum. This would make
all $S_{ij}$ scalar, contradicting faithfulness.

The two arguments have different hypotheses. The first permits
joint spin and oscillator entries. In (\ref{n:separate}) we use
generation of the Hamiltonian and the separate factors, with no
bound on the oscillator bandwidth.

\section{Finite determinants and the exchange of sites}\label{app:finite}
\subsection{The central sum as a sum over partitions}\label{n:app:part}

A pair of equally long strictly decreasing lists $I,J$ in the central sum
is precisely a pair of arm and leg lengths in the Frobenius coordinates of
a partition $\lambda$. Write $n=|\lambda|$, $d_\lambda$ for the number of
standard Young tableaux of shape $\lambda$, and $c(\square)=j-i$ in row
$i$, column $j$. The hook-length formula gives
\[
 n=\sum_{i\in I}(i+\tfrac12)+\sum_{j\in J}(j+\tfrac12),\qquad
 \frac{d_\lambda}{n!}=\frac{R(I,J)}{\prod_{i\in I}i!\prod_{j\in J}j!}.
\]
Set $v_0=Y$ and $v_{\pm j}=P_j(\pm X,Y)/P_{j-1}(\pm X,Y)$ for $j>0$.
The product over each diagonal hook telescopes. The opposite exponentials in
the two lists cancel and one obtains the formal identity
\begin{equation}
 \tau_0(L)=\sum_\lambda L^{|\lambda|}
 \left(\frac{d_\lambda}{|\lambda|!}\right)^2
             \prod_{\square\in\lambda}v_{c(\square)} .
 \label{n:part}
\end{equation}
At a zero of a denominator one telescopes before specialising.
An unfiltered cutoff restricts the diagram to an $N$ by $N$ square.
Formula (\ref{n:part}) belongs to the content-product family of
Orlov and Shcherbin \cite{OS,Harnad} at exponential times.

At $X=0$ the recurrence gives $v_c=Y-c^2$. In the $z$-measure formula
of Borodin and Olshanski \cite[Section 1]{BO} take
$z=\Delta$, $z'=-\Delta$, $\xi=-L$. The signs from the contents and
$\xi^{|\lambda|}$ cancel. This gives $(1+L)^Y$ by formal continuation
of the normalisation. No positivity of this continued measure is needed.

At $X\ne0$ the terms change but the sum at every degree remains fixed.
Equation (\ref{seeds}) yields
\begin{equation}
 \sum_{\lambda\vdash n}d_\lambda^2\prod_{\square\in\lambda}v_{c(\square)}
       =(n!)^2\binom{Y}{n}.
 \label{n:partid}
\end{equation}
For example at $n=2$ the two terms are $Y(Y-1+X)$ and $Y(Y-1-X)$.

\subsection{When every ordering fails}\label{n:sec:exchange}
For general diagonal lists a nonzero final determinant need not
allow a permutation of the $2N$ original updates with all
intermediate determinants nonzero. Take
\[
 N=2,\qquad B=\diag(1,3),\qquad D=-4B/7,\qquad
 C=\begin{pmatrix}1&1/2\\1/2&1/3\end{pmatrix}.
\]
The final determinant is $-48/49$. Replacing any one weight
by zero makes the determinant vanish. Every permutation therefore
fails at its penultimate step. These general lists do not
establish a failure for the physical Rabi parameters.

In the longer product of Section~\ref{sec:spin} take $\alpha=1/2$
and visit indices in increasing order within each of the three
stages. The successive determinants are
\[
 1,\quad 1,\quad 1/2,\quad 1/196,\quad -24/49,\quad -48/49.
\]
The final matrix is the one specified by the original lists.
The distinct-site refactorisation below is not needed between
two copies of the same site.

\subsection{The exchange determinant}\label{n:sec:refact}

Suppose two successive changes are made at $s_1,s_2$ with $s_1\ne s_2$.
Write $B_1$ for the first spin, $A_2$ for the second, and
$d=s_2-s_1$. For this section use the monic factor
$L_i(S)=(u-s_i)I+S$. The exchange matrix and the reversed product are
\begin{align}
 W&=dI+A_2+B_1,\qquad C_1=W^{-1}B_1W,\qquad D_2=W^{-1}A_2W ,
 \label{n:exchange}\\
 L_2(A_2)L_1(B_1)&=L_1(C_1)L_2(D_2).
 \label{n:refact}
\end{align}
Indeed comparison of the linear and constant coefficients gives
$C_1+D_2=A_2+B_1$ and $WD_2=A_2W$ on using $D_2^2=0$.
These determine the exchange for invertible $W$. They apply also to
independent square-zero matrices. For the chain they give precisely
the factors calculated in reverse order, since the final pole data
are independent of the order.

For a polynomial product $P(u)$ with rightmost factor $L_i(S)$ one
has $P'(s_i)S=P(s_i)$. This determines $S$ uniquely whenever the
derivative is invertible. For distinct sites invertibility is generic,
as one sees by setting all spins to zero. Successive right division
then determines every factor in a specified order. The two ways of
reversing three labelled factors therefore agree. This is the
set-theoretic Yang--Baxter equation in braid form on its domain.
It is the repeated-eigenvalue case of a known refactorisation
of linear matrix polynomials \cite{GV,KP}. In the notation of
Kouloukas and Papageorgiou \cite{KP}, take the leading matrix to
be $I$ and the spectral argument to be $-u$. The following formula expresses the exchange in terms of
the Rabi construction.

Write $\tau_1,\tau_2,\tau_{12}$ for the central determinant after the
first change alone, the second alone, and both. Subscripts here label
the two weight changes. Assuming all four central determinants
are nonzero, we obtain
\begin{equation}
 \frac{\det W}{d^2}=\frac{\tau_1\tau_2}{\tau\,\tau_{12}} .
 \label{n:detW}
\end{equation}
Let $v_i,\ell_i,h_i$ be the data of (\ref{N}) on the
initial problem and write $\rho_i=w_i/(1-w_i h_i)$. Thus
$B_1=\rho_1 v_1\ell_1$. Put $R=I+B_1/d$. The new data at site 2 are
\[
 v_2'=Rv_2,\qquad \ell_2'=\ell_2 R^{-1},\qquad
 h_2'=h_2-\frac{\rho_1}{d^2}(\ell_2 v_1)(\ell_1 v_2).
\]
The last term comes from differentiating the first factor. Here the
primes denote updated data. With $\rho_2'=w_2/(1-w_2 h_2')$ we have
$A_2=\rho_2'Rv_2\ell_2R^{-1}$. Since $R$ commutes with $B_1$,
\[
 \frac{\det W}{d^2}
 =1-\frac{\tr(A_2 B_1)}{d^2}
 =1-\frac{\rho_1\rho_2'}{d^2}(\ell_2v_1)(\ell_1v_2)
 =\frac{1-w_2 h_2}{1-w_2 h_2'} .
\]
The last quotient is (\ref{n:detW}) by (\ref{update}). The calculation
includes opposite signs of the two sites. For related determinant
formulas for Darboux transformations see \cite{BC}.

There is a spectral form of (\ref{n:detW}). Work throughout on a
fixed grid and denote the four resultants as in (\ref{resgen}).
Every individual weight cancels in pairs, giving
\begin{equation}
 \frac{\det W}{d^2}=\frac{\R\,\R_{12}}{\R_1\R_2}.
 \label{n:cross}
\end{equation}
At zero resultants cancel the explicit weight products algebraically
in (\ref{resgen}) before specialising. The unmodified quotient
$0/0$ has no meaning.

For two negative sites $\ell_i=(H(s_i),-Q(s_i))$ and
$(\ell_2v_1)(\ell_1v_2)=-d^2K(s_1,s_2)^2$. Hence
\begin{align}
 \frac{\tau_{12}}{\tau}
  &=(1+w_1K_{11})(1+w_2K_{22})-w_1w_2 K_{12}^2,\notag\\
 \left.\frac{\partial^2}{\partial w_1\partial w_2}
       \log\frac{\det W}{d^2}\right|_{w_1=w_2=0}
  &= K_{12}^2,\qquad K_{ij}=K(s_i,s_j).
 \label{n:logW}
\end{align}
The two increments may be made on already occupied sites. This
explains the square occurring in the derivatives of the central
determinant. To retain its sign we use the matrix product itself.

\subsection{The coefficient bracket}\label{n:sec:pf}
The gamma factors are scalars for the bracket in (\ref{signed2}).
With $s_1=1/2-j$,
$s_2=s_1-k$, $j,k\ge1$, the limit of the right side of (\ref{n:logW})
is consequently
\begin{equation}
 \left(\frac{\Delta}{k}\Gamma(j)\Gamma(j+k)T_k(-j)\right)^2 .
 \label{n:link}
\end{equation}
The convergence follows from (\ref{rate}) and (\ref{cas}). In particular the
Poisson calculation fixes the relative sign without choosing a square
root at each pair of sites.

For example, writing $w(u)=Q(u)/H(u)$ gives the
Atiyah--Hitchin bracket \cite{FG,Van}
\begin{equation}
 \{w(u),w(v)\}=\frac{(w(u)-w(v))^2}{u-v}.
 \label{n:ah}
\end{equation}
The polynomial bracket below is the classical B\'ezoutian formula \cite{Hitchin}. There is a direct connection with (\ref{resgen}). Before
specialisation take the residues of $F_{p,N}$ at the positive
sites only, and use them as coefficients of $\ell_i$ added to
$\pi$ to form a monic polynomial. Denote its coefficients below
degree $N$, in ascending order, by $c_j^p$. Upon specialisation
one obtains $f_p$. Taking the two positive-site residues of
(\ref{signed}) shows that the matrix $G_{ij}=\{c_i^+,c_j^-\}$
after evaluation is exactly the coefficient matrix of
(\ref{bez}). Indeed the residue matrix is $2M$ in the $\ell_i$
basis. The equal-parity brackets vanish. In the order $+$ then
$-$ the full evaluated bracket matrix $\mathcal J$ satisfies
\begin{equation}
 \mathcal J=\begin{pmatrix}0&G\\-G^t&0\end{pmatrix},
 \qquad \operatorname{Pf}\mathcal J=\R_N,\qquad
 \operatorname{rank}\mathcal J=2\,\#\{i:B_i\ne0\} .
 \label{n:pfaff}
\end{equation}
Here $\operatorname{Pf}\mathcal J=(-1)^{N(N-1)/2}\det G$.
Every Juddian common factor thus lowers the rank by two.
This rank alone illustrates why the bracket is on the independent
spins before evaluation.

\section{Checks on the spectrum and the spin chain}\label{app:checks}
\subsection{Verifying the eight lowest levels}\label{n:sec:verify}
Here $g=0.7$, $\Delta=0.4$. We use the unrounded energies
and error bounds of Tables~\ref{tab:levels} and \ref{errors}.
For the independent comparison, the shifted oscillator matrix in
parity $p$ has diagonal $j+g^2+p(-1)^j\Delta$ and links
$g\sqrt{j+1}$. For real $|x|\le4$ its tail starting at $j=96$,
less $xI$, exceeds $48I$ by diagonal dominance. The Schur
complement subtracts a number between $0$ and $2g^2$ from the
last retained diagonal. Exact Sturm counts for both extreme
corrections agree at both ends of each reference interval of
radius less than $10^{-81}$, increasing by one across it.
For the finite polynomials the signs at distance $10^{-85}$
on either side of each computed root centre are opposite.
The derivative of $F_{p,N}$ excludes zero within $10^{-3}$ of the
reference level. All these latter tests use ball arithmetic.

We also evaluated the amplitudes directly from (\ref{B}).
At the three arguments in Table~\ref{errors}, $u_j=2^{-j}\beta_j$
satisfies $|u_{j+1}|\le(3/4)\max(|u_j|,|u_{j-1}|)$ for
$j\ge520$. Grouping terms in pairs bounds the omitted sum from
$j=520$ before the prefactor in (\ref{Z}) by
$16\max(|u_{519}|,|u_{520}|)$.
A second calculation used (\ref{block}) and the Taylor
series of (\ref{HJ}). All eighteen bounds in the table
were obtained by both methods.

\subsection{A check with three factors}\label{n:sec:splitcheck}
Take the example of Section~\ref{app:operator}, with $B_0=1/4$,
$D_0=1$, $\eta=1/3$, $x=1/3$ and $y=-2/3$. Divide the negative
weight equally between the first and last steps. The local weights
in order are $1/2,1/4,1/2$ at $-1/2,1/2,-1/2$ respectively.
For each residue $S$ choose the first coordinate vector $v$ for
which $Sv\ne0$, testing $e_1$ before $e_2$. Use the basis $(Sv,v)$
in the state prescription of Section~\ref{sec:spin}.

Let $A,B$ denote the two local operator entries in the two rows
and write angular brackets for a single-copy matrix element.
The contraction at a site with $m$ copies is
\[
 (1-1/m)\langle A\rangle\langle B\rangle
       +m^{-1}\langle AB\rangle .
\]
Multiply these contractions in site order and form the ordered
minor, omitting the gamma factors. The first three values are
\[
 d_1=-91/5,\qquad d_2=-10,\qquad d_3=-109/15 .
\]
At zero inverse copy number the interpolant therefore gives
$d_1/2-4d_2+9d_3/2=-9/5$. The change of factorisation has
changed each individual matrix element but left the extracted
coefficient unchanged.

\subsection{The kernel at two energies}\label{sec:twokernel}

Keeping both arguments finite gives a second comparison with
(\ref{twotwists}). Define
\begin{equation}
 \mathcal K_N(x,y)=
 \frac{\Z_{+,N}(x)\Z_{-,N}(y)-\Z_{-,N}(x)\Z_{+,N}(y)}{x-y}.
 \label{paritykernel}
\end{equation}
By (\ref{signed}) this is the mixed Poisson bracket with the
gamma factors restored. It is also the coefficient of $1/m$
in the matrix element of $[\bZ_+^{(m)}(x),\bZ_-^{(m)}(y)]$,
divided by $\eta$. This follows by the same constant-term
calculation in (\ref{qmin}) with exchange parameter $\eta/m$.
For $y=x-k$ the kernel is $2\Delta T_{k,N}(x)/k$.

The rank of this kernel, meaning the dimension of the span of
its sections in $x$ as $y$ varies, is particularly simple.
By (\ref{bez}) its matrix in the functions
$\ell_i(x)/\{\pi(x)\Gamma(-x)\}$ is $2M$. These functions are
independent, as is seen by evaluation at the grid points.
Consequently
\begin{equation}
 \operatorname{rank}\mathcal K_N=N-\deg\gcd(f_+,f_-).
 \label{kernelrank}
\end{equation}
Each common level therefore lowers the rank by one.

By (\ref{rate}) the kernels converge locally uniformly to
$\mathcal K$ given by (\ref{paritykernel}) with $\Z_p$ in place of
$\Z_{p,N}$. The diagonal follows by Cauchy's formula. The
limiting kernel has infinite rank. To see this, take any number
of distinct zeros $z_i$ of $\Z_+$ which are not zeros of $\Z_-$.
There are infinitely many since successive indices cannot both
give a doublet by Appendix~\ref{sec:sign}. Then
\[
 \mathcal K(z_i,z_j)=
 \begin{cases}
  0 & i\ne j,\\
  \Z_+'(z_i)\Z_-(z_i)& i=j .
 \end{cases}
\]
Every diagonal entry is nonzero by simplicity within one parity.
This argument uses only the limiting scalar functions. It
requires no infinite tensor product and no interchange of the
limits in $m$ and $N$.

\subsection{A two-site test of the four-argument identity}\label{app:fourtest}
Use the notation of (\ref{quantumPl}).
The correction can be seen with just two sites. Take $s_1=1/2$,
$s_2=-1/2$, $\eta=1/2$ and $u_i=0,-1,-2,-3$ in order, with indices
$0,1,2,3$. To keep the example rational, suppress the reciprocal gamma
factors, using $\widehat F$ in place of $\bZ$.
In the local basis $E_{12},h=E_{11}-E_{22},E_{21}$ the component from
$E_{12}\ot E_{12}$ to $h\ot h$ is
\begin{align*}
 [D_{01},D_{23}] &\ \longmapsto\ -512/1575,\\
 D_{01}D_{23}-D_{02}D_{13}+D_{03}D_{12}
       &\ \longmapsto\ \phantom{-}256/1575 .
\end{align*}
These follow by multiplying the two matrices in (\ref{quant}).
Thus the unweighted formula fails. Even the nearest minors at two
different energies need not commute. The ordered relation is distinct
from a fusion relation for commuting quantum transfer matrices.

\section{The auxiliary extension and the local factors}\label{app:localfusion}
\subsection{The invariant singlet}
At unit separation the two fundamental auxiliary representations
have an invariant singlet by (\ref{RTT}). The quotient is the
triplet \cite[Appendix D, after Eq.~(D.5)]{FLLS}. To see that the extension does not split in this order,
test the auxiliary pair against a fundamental third space. The
ordered product
\[
 (z+\mathsf P_{13})(z-1+\mathsf P_{23})
\]
sends $|221\rangle$ to a vector whose antisymmetric component
in spaces one and two is $-(|122\rangle-|212\rangle)$.
At the level of ordinary spins there is only one triplet
complement to the singlet. It is therefore not invariant under
the full rational action. This establishes non-splitting for the
auxiliary pair. It does not imply that every contraction of its
off-diagonal block is nonzero.

\subsection{Reconstructing the product one site at a time}
For clarity use the polynomial factors at one site, with $v=x-a$,
and write $l(v)=vI+S$ for the scalar matrix obtained by
(\ref{states}) at $\eta=1$. Denote the normalised local matrix
element by brackets. Then
\begin{equation}
 P^-l_1(v)l_2(v-1)P^+
 =\tfrac12\langle P^- L_1(v)L_2(v-1)P^+\rangle ,
 \label{localmix}
\end{equation}
where $L(v)=vI+J$ has centre zero. Indeed conjugation by
$\mathsf P$ interchanges the two slots, so that only the
antisymmetric part of an operator contributes between these
projectors. The linear terms give $-P^-J_1P^+$.
For the quadratic term use
$[J_1,J_2]=\mathsf P(J_1-J_2)$, by the component commutator
following (\ref{RTT}). Half this commutator gives another
$-P^-J_1P^+$. For the scalar factor the commutator is zero.
This proves (\ref{localmix}).

For a column $q$ one can see the same distinction without
projectors. At a single site the determinant of
$l(v)q,l(v-1)q$ is $\det(q,Sq)$. In a product of sites the two
incoming columns will generally differ. To account for this,
put $Y_j=l_{j,1}(v_j)l_{j,2}(v_j-1)$ and write
$A_j^-=P^-Y_jP^-$, $A_j^+=P^+Y_jP^+$,
$E_j=P^-Y_jP^+$. The opposite block $G_j=P^+Y_jP^-$ need
not vanish. Starting with $u_0^+=e_2\otimes e_2$, $u_0^-=0$,
iterate
\[
 u_j^-=A_j^-u_{j-1}^-+E_j u_{j-1}^+,\qquad
 u_j^+=G_j u_{j-1}^-+A_j^+u_{j-1}^+ .
\]
The outgoing contraction with $r_+\otimes r_-$ on $u_m^-$
is half the scalar mixed determinant. Formula (\ref{localmix})
supplies each $E_j$. The other blocks follow from the one-row
entries. In contrast the quantum product is triangular and its
off-diagonal block is the sum over one change of sector,
\[
 \sum_{j=1}^m A_m^-\cdots A_{j+1}^- E_j A_{j-1}^+\cdots A_1^+ ,
\]
where now all blocks are quantum ones. This is why the local
calculation alone does not prove the global matrix element.

There is also an exact doubled-chain identity. Let $\mathbb M^{[1]}$ and
$\mathbb M^{[2]}$ act on independent quantum copies of the original chain,
and take the product of the boundary states of (\ref{amplitude}).
In polynomial normalisation write $\phi_p(x)$ for the one-copy
matrix element of $\Phi_p(x)$. At arbitrary arguments
\[
 2(r_+\otimes r_-)
 \langle P^- \mathbb M^{[1]}_1(x)\mathbb M^{[2]}_2(y)P^+\rangle
 (e_2\otimes e_2)=
 \phi_+(x)\phi_-(y)-\phi_+(y)\phi_-(x).
\]
This follows by expanding $P^-$. Factorisation here comes from
independent copies. The common quantum space in (\ref{offblock})
is what makes the one-chain question different.

\section{Sites determined by the mean polynomial}\label{app:variable}
We first solve (\ref{ordone})--(\ref{ordright}) with sites depending
on $h$ in (\ref{polypair}). This gives a direct construction at
every admissible cutoff, without a finite rank computation.

Factor $h(x)=\prod_{j=1}^N(x-r_j)$ over $\mathbb C$, ordering the roots by nondecreasing real part, including repetitions. Choose exchange parameter one and take
\begin{equation}
 L_j(x)=\begin{pmatrix}
 x-r_j-1+S_j^z&S_j^-\\ S_j^+&x-r_j-1-S_j^z
 \end{pmatrix},\quad
 \mathbb M(x)=L_N(x)\cdots L_1(x)=
 \begin{pmatrix}A(x)&B(x)\\ C(x)&D(x)\end{pmatrix}.
\label{varL}\end{equation}
This is the polynomial form of (\ref{quant}) with $u=x+1/2$ and $s_j=r_j+3/2$. Use the basis of (\ref{polyL}). Let $\vac$ be the tensor product of the dual lowest-weight vectors. Since the local matrices are upper triangular against this bra,
\begin{equation}
 \vac D(x)=h(x)\vac,\qquad \vac C(x)=0 .
\label{vacd}\end{equation}
The first identity holds before we choose the right state. 

\subsection{One excitation}
For the vector $|1_j\rangle$ with one excitation at site $j$, direct multiplication gives
\begin{equation}
 \vac B(x)|1_j\rangle=p_j(x)=
 \prod_{i<j}(x-r_i)\prod_{i>j}(x-r_i-2).
\label{pbase}\end{equation}
These polynomials form a basis. In a vanishing linear combination, evaluation at $r_1$ singles out the first term since $r_1-r_i-2\ne0$ for $i>1$. Divide the remaining identity by $x-r_1$ and repeat. This proof includes coincident roots. Expand $b=\sum_j c_j p_j$ and set
\[
 \ket=|0\rangle+\sum_j c_j|1_j\rangle+|\Psi_2\rangle,
 \qquad \om(U)=\vac U\ket ,
\]
where $|\Psi_2\rangle$ has two excitations and can initially be set to zero. Since $B$ lowers the excitation number by one and $D$ preserves it,
\[
 \om(D(x))=h(x),\qquad \om(B(x))=b(x),\qquad
 \om(D(x)B(y))=h(x)b(y).
\]

Equation (\ref{polyW}) now gives (\ref{ordtwo}). In fact for this
part alone even the product $\bigotimes_j(|0\rangle_j+c_j|1\rangle_j)$
suffices, since all higher excitations drop out.

\subsection{Two excitations}
We can impose in addition
\begin{equation}
 \vac B(x)B(y)|\Psi_2\rangle=b(x)b(y).
\label{twopart}\end{equation}
Here is a constructive proof. The two-excitation space maps to symmetric polynomials of degree at most $N-1$ in each argument by $v\mapsto\vac B(x)B(y)v$. Symmetry follows from RTT. Both spaces have dimension $N(N+1)/2$. In fact the map is onto.

At one site $\langle0|(S^-)^2|2\rangle=1$. For the induction write $t=r_N+2$, $h_0(x)=\prod_{j<N}(x-r_j)$ and let $B_0,D_0$ refer to the shorter chain. With the last site placed first in the tensor product,
\[
 B(x)=(x-r_N-1+S_N^z)B_0(x)+S_N^-D_0(x).
\]
Decompose the incoming state as $|0\rangle_N v_2+|1\rangle_N v_1+|2\rangle_N v_0$, with $v_0$ a scalar times the shorter vacuum. At $x=t$ the resulting polynomial is
\begin{equation}
 h_0(t)\{(y-t+1)\langle0|B_0(y)v_1+h_0(y)\langle0|v_0\}.
\label{twoslice}\end{equation}
Both $h_0(t)$ and $h_0(t-1)$ are nonzero by the ordering. For any prescribed symmetric polynomial, evaluate at $(t,t-1)$ to fix $v_0$, then divide the remaining slice by $y-t+1$ to fix $v_1$ by the one-excitation basis above. After subtracting both full contributions, the symmetric remainder is divisible by $(x-t)(y-t)$. The quotient has degree at most $N-2$ in each variable and is realised by $v_2$ by induction. This proves (\ref{twopart}), with no genericity assumption on the roots.

Now $W$ lowers by one. Equations (\ref{vacd}), (\ref{polyW}) and (\ref{twopart}) yield the two different ordered identities
\begin{align}
 \om(D(z)W(x,y))&=h(z)\om(W(x,y)),\\
 \om(W(x,y)B(z))&=b(z)\om(W(x,y)).
\end{align}
The two-excitation state is generally entangled. Neither identity asserts factorisation in the opposite order.

Thus the same ket supplies (\ref{ordleft}) and (\ref{ordright}).
The roots used were those of the mean of the two polynomials.
No individual parity roots enter the construction.

As an example take the $N=2$ filtered crossing with $X=1/4$, $Y=3/4$ and $P_1=0$. Let $\rho=4(3-2\sqrt2)$ and $a=Y/(1+Y-Y\rho/8)$. Then
\[
 h=(x-1)\{x+a(1-\rho/4)\},\qquad
 b=(x-1)a e^{-1/8}/\sqrt Y .
\]
This follows from $B_1=0$, $D_1=-\rho D_0/2$ in (\ref{M}). The shared zero is retained exactly. The proof above holds for arbitrary admissible $N$.

\section{Two other choices of fixed sites}\label{app:other}
\subsection{A sufficient list of products}
We keep $H_\lambda,Q_\lambda$ at cutoff $N$ and allow $n\ge N$
sites. In this appendix replace $\pi_N$ by $\pi_n$ in
(\ref{polypair}), with the compensating factor
$c_n=(-1)^n/\Gamma(n-x)$. The gamma recurrence cancels
$\prod_{j=N}^{n-1}(x-j)$ exactly. These added common factors carry
no spectral information. Take distinct centres $a_i$, $0\le i<n$,
in (\ref{polyL}).

Let $q_i=\prod_{j\ne i}(a_i-a_j)$ and set
\[
 \mathsf{D}_i=D(a_i)/q_i,\quad \B_i=B(a_i)/q_i,\qquad
 d_i=h(a_i)/q_i,\quad b_i=b(a_i)/q_i .
\]
Here $b_i$ denotes a sample, distinct from the weights in (\ref{weights}). Products are in the displayed order, with all $\mathsf{D}$ factors on the left. The entries within each family commute by RTT. Consider the list
\begin{equation}
 U_{\alpha\beta}=\prod_i\mathsf{D}_i^{\alpha_i}\prod_i\B_i^{\beta_i},
 \quad |\alpha|,|\beta|\le2,\quad
 |\alpha|+|\beta|\le3,\quad\alpha_i+\beta_i\le2 .
\label{momentlist}\end{equation}
The multi-indices have nonnegative integer entries. We shall construct a fixed bra for which all rows $\bra U_{\alpha\beta}$ are linearly independent. We can then impose
\begin{equation}
 \om(U_{\alpha\beta})=\prod_i d_i^{\alpha_i}b_i^{\beta_i},
 \qquad \om(U)=\bra U\ket .
\label{moments}\end{equation}
The empty product gives $\om(I)=1$. In particular $\om(D)=h$ and $\om(B)=b$ by interpolation.

We verify (\ref{ordtwo})--(\ref{ordright}) with this choice.
To see exactly why no cubic moment at one node is needed, write $p(x)=\prod_i(x-a_i)$ and $p_i(x)=p(x)/(x-a_i)$. Then
\[
 D(x)=p(x)I+\sum_i p_i(x)\mathsf{D}_i,\qquad B(x)=\sum_i p_i(x)\B_i
\]
with the same expansions for $h,b$. In $W/2$ the coefficient of $\mathsf{D}_i\B_j$ is $p_i(x)p_j(y)-p_i(y)p_j(x)$. It vanishes when $i=j$. Multiplication by $D(z)$ on the left or by $B(z)$ on the right therefore needs at most two factors at any one node. Every remaining term occurs in (\ref{momentlist}). This proves (\ref{ordtwo})--(\ref{ordright}) from (\ref{moments}) for arbitrary arguments.
\subsection{An arbitrarily small displacement of the nodes}
Take $n=11\lceil N/11\rceil$ and $a_i=i+5^{-i-1}$.
We use the ternary $[11,6,5]$ Golay code \cite{Hill}. Form a set $\mathcal C$ of length-eleven words over $\mathbb F_3$ by taking the coefficient vectors of
\[
 (t^5-t^3+t^2-t-1)\sum_{j=0}^{5}u_jt^j,\qquad u_j\in\mathbb F_3 .
\]
Use the digits $0,1,2$ as spin coordinates. Take independent words on successive blocks and denote the resulting set of length-$n$ words by $\mathcal S=\mathcal C^{n/11}$. Define
\[
 \bra=\sum_{c\in\mathcal S}\langle c|.
\]
This bra is a product over blocks, with entanglement within each block.

The following two facts about the eleven-site block admit a short exhaustive check. The counts of the 729 words by number of nonzero coordinates are
\[
\begin{array}{c|rrrrrr}
 \text{weight}&0&5&6&8&9&11\\ \hline
 \text{count}&1&132&132&330&110&24 .
\end{array}
\]
Every projection onto five positions takes each of the $3^5$ values three times. To verify both statements, run through the $3^6$ coefficient vectors above, tabulate the weight of each product modulo three, and count the five digits for each of the $\binom{11}{5}=462$ choices. The accompanying \texttt{fixed/check.py} performs these checks. By linearity, distinct words differ in at least five places. For the product of blocks both this distance bound and uniformity on up to five positions persist.

Although $a_i$ have denominators divisible by five, each $1/(a_i-a_j)$ for $i\ne j$ reduces to zero modulo five. Indeed for $i<j$, multiplying $a_i-a_j$ by $5^{j+1}$ gives an integer congruent to $-1$ modulo five. The monodromy at $a_i$ divided by $q_i$ is a product of $J_i$ with factors $I+J_j/(a_i-a_j)$ in site order. Thus all its entries are rationals with denominator prime to five, and
\begin{equation}
 \mathsf{D}_i\equiv -S_i^z,\qquad \B_i\equiv S_i^-\pmod5 .
\label{modfive}\end{equation}
Only the fixed row matrix is reduced, never the Rabi data. The word construction uses three digits, whereas the row independence argument uses the field $\mathbb F_5$.

Modulo five, a row of (\ref{momentlist}) against $\bra$ is
\begin{equation}
 \sum_{c\in\mathcal S,\ c_i+\beta_i\le2\ \forall i}
 \prod_i(1-c_i)^{\alpha_i}\langle c+\beta| .
\label{digitrow}\end{equation}
The addition in this formula is ordinary integer addition. The supports for different $\beta$ are disjoint. Indeed $c+\beta=c'+\beta'$ would imply that $c,c'$ differ in at most four positions, forcing $c=c'$ and then $\beta=\beta'$.

For fixed $\beta$, put $J=\{i:\beta_i>0\}$. Under the uniform distribution on allowed words, digits in $J$ range over $0,\ldots,2-\beta_i$ and all others over $0,1,2$. They have the same joint averages as independent uniform digits for any test depending on a set $I$ with $|I\cup J|\le5$. This follows by conditioning the projection on $I\cup J$. All normalising counts are units modulo five.

For a product of two row polynomials in (\ref{digitrow}) the required bound is
\[
 |I\cup J|\le 2\min(2,3-|\beta|)+|J|\le5.
\]
Consequently their Gram matrix over $\mathbb F_5$ equals that for independent digits on the allowed grid. For a three-point digit use the orthogonal polynomials $1,z,z^2-2/3$ in $z=1-c_i$ with squared norms $1,2/3,2/9$. For a two-point digit use $1,z-1/2$ with norms $1,1/4$. For a single value use $1$. These norms are nonzero modulo five. The list of allowed $\alpha$ is closed under decreasing exponents, so the tensor products of these polynomials are a triangular change of basis within the list. The Gram matrix is therefore nonsingular. This proves full row rank modulo five and hence over the rationals and the complex numbers.

In particular, writing $R$ for the matrix of rows $\bra U_{\alpha\beta}$ and $v$ for the column on the right of (\ref{moments}), one explicit choice is
\begin{equation}
 \ket=R^{\rm t}(RR^{\rm t})^{-1}v .
\label{rightstate}\end{equation}
The fixed matrix is real rational. Only $v$ depends on the physical parameters. The construction is algebraic and makes no numerical conditioning claim. All nodes may be brought arbitrarily close to the integer grid by replacing $5^{-i-1}$ by $5^{-i-K}$ with any fixed integer $K\ge1$. The proof does not extend by continuity alone to the unperturbed grid.
\subsection{A wider integer grid}
Take $n=\max(N,10)$ and $a_i=Li$ for $0\le i<n$. We again
use (\ref{momentlist}), which has $R=n^3+3n^2+n+1$ members
by counting the two degrees and deleting triples at a single node.
Here the left boundary can be chosen much more simply.

Take a sum of nine product rows with generic rational local vectors $v=(1,t,u)$. At $1/L=0$ the normalised entries reduce to $Z=-S^z$ and $F=S^-$. We prove independence of the rows obtained by applying the list to this bra.

For each product row consider the subspace obtained by varying up to three local factors and taking the span. The nine subspaces form a direct sum for generic choices. Indeed, at length ten take nine ternary words indexed by $(i,j)\in\mathbb F_3^2$ and concatenate three copies each of $i,j$ and two copies each of $i+j,i-j$. Distinct words differ in at least seven positions. Their radius-three sets of basis words are disjoint. This proves the direct sum property at one choice of local vectors, hence generically by a nonzero minor. The dimensions of the individual spaces are constant for nonzero product factors. Append fixed coordinates at larger lengths.

Any relation therefore holds separately on all nine product rows. For a maximal support of size three project each affected local row modulo its original $v$. Only $Z,F$ can occur at each of these sites. Their images are independent for generic $v$, so the coefficients on this support vanish. Now do the same for supports of size two and then one. In the quotient coordinates $(w_1-tw_0,w_2-uw_0)$ the five images of $Z,F,Z^2,ZF,F^2$ are
\[
 (-t,-2u),\quad(1,t),\quad(t,0),\quad(1,0),\quad(0,1).
\]
They are linearly independent as vector-valued functions in the span of $1,t,u$. For two sites the nine samples generically interpolate the nine products of these scalar basis functions. A Cartesian product of three unisolvent points per site verifies the nonzero determinant for each pair. Finitely many nonempty polynomial open conditions hold simultaneously over the rationals. Tensor independence now removes every coefficient on the two-site supports and then on the one-site supports. The constant term is immediate.

A full row minor is therefore nonzero at $1/L=0$. Its degree in $1/L$ is at most $3(n-1)R$ by the local product formula. Some integer $3\le L\le 3+3(n-1)R$ works. The fixed row matrix $R_0$ then gives a right state $R_0^{\rm t}(R_0R_0^{\rm t})^{-1}v_{\rm data}$ for the prescribed moments. Only this state depends on $g,\Delta$.

The active chain may be embedded in all sites $-M,\ldots,M-1$, $M=L(n-1)+1$, by placing the unused sites on the right of the monodromy in the lowest-weight ket and dual bra. On this ket their second column is $(0,d(x))^{\rm t}$ with $d(x)=\prod_{\rm unused}(x-a+1)$. Every second-column word thus acquires one such scalar per argument. Remove it meromorphically before completion. This changed normalisation is essential. The construction does not restore the original unmodified grid identities.
\section{Obstructions at distances one and two}\label{app:grid}
\subsection{Three auxiliary spins}
We prove (\ref{gridone}) and (\ref{gridtwo}) for (\ref{polyL}).
Order the auxiliary arguments as $t+1,t,t-1$ and group the three rows site by site. At site $a$ the local product is
\[
 T(z)=L_1(z+1)L_2(z)L_3(z-1),\qquad z=t-a ,
\]
where $L(v)=vI+J$ has zero centre. The local spin space is implicit. In $(\mathbb C^2)^{\otimes3}$ put $U=\operatorname{im}P^-_{12}$ and $V=\operatorname{im}P^-_{23}$. They intersect trivially since there is no completely alternating tensor of degree three. Their sum is the kernel of full symmetrisation.

Both spaces are invariant under every $T(z)$ by RTT. On $U$ the first two factors act by the singlet scalar $(z-1)(z+2)$, and on $V$ the final two act by $(z-2)(z+1)$. Indeed the local singlet scalar for arguments $v,v-1$ is $(v-2)(v+1)$ by direct multiplication. In particular
\[
 T(-1)V=0,\quad T(1)U=0,\quad T(-2)U=0,\quad T(2)V=0 .
\]
At $z=0$ the entire image lies in $U+V$. To see this, evaluate the symmetric quotient between the pure powers of a row $r$ and a column $q$. The answer is
\[
 (K+\sigma I)K(K-\sigma I),\qquad K=rJq,\qquad \sigma=rq .
\]
For $\sigma\ne0$ a change of basis makes $K$ conjugate to $\sigma S^z$ in the spin-one representation. The product vanishes and the identity extends polynomially to $\sigma=0$. Pure powers span the symmetric spaces. Together with invariance this proves the image assertion.

Apply the three-row monodromy to $e_2^{\otimes3}$. If $a$ precedes $a+1$, take $t=a$. The first of these sites puts the image in $U+V$, the second kills $V$, and all intervening or subsequent factors preserve the indicated spaces. The final image lies in $U$. To exchange the first two spectral arguments, RTT acts on the output by $(I+\mathsf P_{12})/2$ since the input is symmetric. This kills $U$. Hence every component in order $(a,a+1,a-1)$ vanishes.

If $a+1$ precedes $a$, take $t=a+1$. The image lies in $V$. Exchanging the last two arguments kills it, and one more exchange at difference two gives zero in order $(a,a+2,a+1)$. In general an adjacent exchange at difference $d$ acts on the output by $(I+d\mathsf P)/(1+d)$. This follows by permuting auxiliary indices in RTT.

Finally the antisymmetric output of the last two rows contracted with $r_+\otimes r_-$ is $(1+1/d)W/2$ by (\ref{offblock}), with $r_p=(-p,1)$. The factors are nonzero at $d=2,1$. Selecting $D$ in the first row proves (\ref{gridone}) and (\ref{gridtwo}). 

Now suppose $a\prec a+2$ and put $t=a$. At $a+2$ we have
$T(-2)U=0$, leaving only $V$. Exchange the last two arguments
to kill this space, then exchange the first two at difference
two. The result vanishes in order $(a-1,a+1,a)$, giving
(\ref{twoa}). If $a+2\prec a$, put $t=a+2$. Since $T(2)V=0$,
only $U$ survives. The first exchange gives zero in order
$(a+2,a+3,a+1)$, proving (\ref{twob}). For arbitrary polynomials
of the degrees in (\ref{polypair}) none of the four corresponding
scalar products vanishes identically. For instance take $b=1$
and $h(x)=(x-c)^N$ for generic $c$.

\subsection{The scalar values for the Rabi weights}
Here $P,h,b$ have the normalisation of Section~\ref{sec:grid}.
For $N\ge3$ use $a=1$ in (\ref{gridone}) and (\ref{gridtwo}). The required scalar quantities are $h(1)w(2,0)$ and $h(1)w(3,2)$. Both are generically nonzero. Here is one direct verification that does not assume independence of the Rabi coefficients.

Use diagonal weights $B_i,D_i$ of (\ref{M}) and put $B_i=\Delta u_i+O(\Delta^3)$ and $D_i=\Delta v_i+O(\Delta^3)$ at fixed $X=4g^2$. In this paragraph $D_i$ denotes a weight. With $\rho_i=\rho_{i,N}>0$ and $L_i^{\rm Lag}$ the Laguerre polynomial, (\ref{constraint}) at $Y=0$, or (\ref{Lag}) at $Y=0$, gives
\[
 u_i=\rho_i e^{-X/2}(-1)^i L_i^{\rm Lag}(X),\qquad
 v_i=\rho_i e^{X/2}(-1)^i L_i^{\rm Lag}(-X).
\]
At $0\le i<N$ set $s_i^*=\sum_{j<N}v_j/(i+j+1)$. By (\ref{M})--(\ref{matrix}), $M=B+O(\Delta^3)$ for the finite Cauchy matrix expression there, whence
\[
 b(i)=P'(i)\{\Delta u_i+O(\Delta^3)\},\qquad
 h(i)=P'(i)\{\Delta^2 u_i s_i^*+O(\Delta^4)\}.
\]
For sufficiently large fixed $X$ all $u_i$ are nonzero. After removal of $e^{X/2}$ the highest powers in $s_i^*$ and in $s_i^*-s_k^*$ for $i\ne k$ come from $j=N-1$ and have nonzero coefficients. Thus all these quantities are nonzero. Taking $\Delta>0$ sufficiently small makes $h(1)$ and the two required minors nonzero. For $N=3$ use $h(3)=P(3)+O(\Delta^2)$ and $b(3)=O(\Delta)$ instead. The cutoff is admissible since $\Theta_N\to1$. Clearing $\Theta_N$ and using real analyticity gives the generic assertion.

This excludes (\ref{ordleft}) on the original grid, even for a general linear functional. It does not exclude (\ref{ordone}) and (\ref{ordtwo}) alone, factorisation of a cyclic sum by another mechanism, or the replicated construction in Section~\ref{app:operator}. No assertion is made about every point of a Juddian curve.

For the $N$-site comparison set $P=\pi_N$ in the preceding
calculation. For distinct $i,k$ in $0,\ldots,N-1$ we obtain
\[
 w(i,k)=2\pi_N'(i)\pi_N'(k)\Delta^3 u_i u_k(s_i^*-s_k^*)
             +O(\Delta^5).
\]
For $N\ge4$ the unit grid therefore fails the same tests at
$a=1$. At distance two take $a=0$. The right sides required by
(\ref{ordleft}) are $h(-1)w(1,0)$ and $h(2)w(3,1)$.
Since $h(-1)=\pi_N(-1)+O(\Delta^2)$, both are generically
nonzero. Together with (\ref{threegrid}) this proves the claim
about the smallest positive integer spacing.

\section{Proof for spacing three}\label{app:three}
We prove the assertion of Section~\ref{sec:three} for the sites
(\ref{threegrid}). The key is to retain the whole tensor of
three rows until the last step. This allows the conditions from
earlier sites to be imposed by ordinary polynomial interpolation.

\subsection{Three-row polynomial spaces}
For $m\ge1$ let $\F_m$ consist of four polynomials of types $DDD,DDB,DBB,BBB$ in three ordered variables. A $D$ variable has degree at most $m$, a $B$ variable at most $m-1$. Each component is separately symmetric in the variables of either letter. Thus
\[
 \dim\F_m=\binom{2m+3}{3}.
\]
The other four orders are recovered by the RTT exchange rule. For an inversion $BD$ with variables $x,y$, if the ordered $DB$ component in these slots is $f$, use
\begin{equation}
 f(y,x)-\frac{f(x,y)-f(y,x)}{x-y}.
\label{unsort}\end{equation}
The spectator variable stays in its slot. The divided difference is polynomial. This follows from $[B(x),D(y)]=-(D(x)B(y)-D(y)B(x))/(x-y)$. For abstract data the rule is consistent. Let $s_i$ exchange variables $i,i+1$. The operators $s_i-(1-s_i)/(x_i-x_{i+1})$, with division applied after subtraction, square to one and obey the braid relation by expansion. They fix functions symmetric in the indicated slots. Equivalently, the eight-component column obeys the rational exchange rule with adjacent exchange matrix $(I+dP)/(1+d)$ at difference $d$.

Write $\ev_t$ for evaluation of the four ordered components at $(t-1,t,t+1)$. At these arguments the full tensor is symmetric by
(\ref{unsort}). Equivalently exchange each descending adjacent
pair at $d=1$ to obtain the increasing pair by symmetrisation.
This avoids substituting $d=-1$ in the rational exchange matrix. For a finite set $S$ put
\[
 \G_m(S)=\{f\in\F_m:\ev_t f=0\text{ for all }t\in S\}.
\]
For $|S|\le m$ these are $4|S|$ independent conditions. In each component the powers of $(x+y+z)/3$ of degrees $0,\ldots,m-1$ interpolate arbitrary values at $S$.

Appending a site on the left with centre $a$ and local bra $v$ gives a map from three copies of $\F_m$ to $\F_{m+1}$. On the full tensor multiply by
\[
 \langle v|L_1(x)L_2(y)L_3(z)|j\rangle,\quad j=0,1,2,
\]
and sum over the three input components indexed by $j$. Here the subscripts denote auxiliary spaces at the same quantum site. The exchange rule is preserved by RTT. The degree bounds follow from the diagonal leading term. A block of $l$ sites gives $3^l$ inputs. These are exactly the slice maps obtained by expanding a right state in a local basis.

At $t=a$ the local map annihilates the symmetric input. Indeed the output is symmetric by RTT. Between pure symmetric powers of a row $r$ and column $q$ the product becomes $(K-\sigma I)K(K+\sigma I)$ with $K=rJq$, $J=L_a(a)$ and $\sigma=rq$. For $\sigma\ne0$, $K$ is conjugate to $\sigma S^z$ by spin covariance. The result follows by polynomial continuation and polarisation. Hence each site adds a zero. For an earlier centre $t\le a-3$ all three arguments are at most $-2$. Each factor is invertible since the singular arguments are $-1,2$. This is a one-sided assertion. Indeed $J$ has eigenvalues $1,-2$ with multiplicities four and two, so $\det L(v)=(v+1)^4(v-2)^2$. The product preserves the symmetric subspace and is invertible there. After contraction with a nonzero local bra the map from all input slices onto the four values is surjective.

\subsection{Removing the dependence on the input degree}\label{app:module}
Let $\mathcal R_d$ be the symmetric polynomials of degree at most $d$ in each of three variables. With a formal variable $q$ the graded scalar ring is $\bigoplus_{d\ge0} q^d\mathcal R_d=\C[q,qe_1,qe_2,qe_3]$, where $e_i$ are the elementary symmetric functions. The generator $q$ records degree padding. Indeed the monomials in $e_1,e_2,e_3$ of total degree at most $d$ are independent and their number is $\binom{d+3}3=\dim\mathcal R_d$. Multiplication by these polynomials commutes with every local map.

Here is a free homogeneous basis for the four component spaces over that ring. In each row $x,y,z$ are in the displayed order.
\[
\begin{array}{c|c|c}
\text{type}&\text{generators}&\text{degrees}\\ \hline
 DDD&1&0\\
 DDB&1,\ x+y,\ xy&1,1,1\\
 DBB&1,\ x,\ x^2&1,1,2\\
 BBB&1&1
\end{array}
\]
Independence in each mixed row follows by permuting the distinguished variable among the three roots of the generic cubic. The resulting determinant is a Vandermonde up to sign. Counting dimensions then proves spanning. For example $DBB$ has dimension $(m+1)^2m/2=2\binom{m+2}3+\binom{m+1}3$.

If $k=1$ or $2$ fixed string zeros are imposed, the constrained module is generated in degrees at most $k+1$. To see this, keep the constant generator in each row. Subtract from each other generator a multiple of the constant generator matching its values at the $k$ points when the degree difference permits. With two points the generators of the same degree as the constant need separate treatment. In that case use the following direct argument. For every generator of degree $d\le2$ multiply by a coefficient of degree $m-d$. The ideal of $k$ distinct projective points in the four homogeneous coordinates is generated in degrees at most $k$. Indeed, after sending the points to coordinate points,
the respective ideals in homogeneous coordinates are
$(X_1,X_2,X_3)$ and $(X_2,X_3,X_0X_1)$. The projective points are $[1:3t:3t^2-1:t^3-t]$. For the degree-two generator first subtract a linear multiple of the degree-one constant matching both values. Its residual generator now vanishes at both points. All remaining generators have degree at most one. Modulo the point ideal, coefficients in positive degree are linear combinations of the pure powers of the point coordinates. At $m>k+1$ each part supported at a single point factors out that point coordinate, leaving the same vanishing condition one degree lower. Terms from the ideal already have generators of degree at most $k+1$. This proves the assertion, including the one-point case.

In particular, any equality of images onto such a constrained module proved in degree $k+1$ propagates to every larger degree when the source and target commute with symmetric multiplication. The same applies when a fixed additional block map is applied to the constrained module. This is the first reduction to finite degree.

\subsection{Two fixed maps and the earlier sites}
Translate the last centre to zero. Use the three rows
\[
 v_1=(1,0,1),\qquad v_2=(1,1,0),\qquad v_3=(2,1,-1).
\]
Let $P_i$ append two copies of $v_i$ at $-3,0$ and $Q_i$ append three at $-6,-3,0$ in that order. Write $P$ for the sum map on three independent sets of inputs to the $P_i$. For a space $E$, $P_i[E]$ means its image on nine copies of $E$, while $P[E]$ and $Q_i[E]$ use 27 copies. The following equalities hold for every $m\ge1$,
\begin{align}
 Q_i[\F_m]&=P_i[\G_{m+1}(\{-6\})],\label{Qi}\\
 P[\F_m]&=\G_{m+2}(\{-3,0\}).\label{Pi}
\end{align}
Inclusion from left to right follows from the local zero. At $m=1$ the two ranks in (\ref{Qi}) are both 124 for each $i$. In (\ref{Pi}) the rank is $76=\binom93-8$. The certificates are described in Appendix~\ref{app:cert}. Section~\ref{app:module} with one and two points respectively proves (\ref{Qi}) and (\ref{Pi}) in all degrees. In (\ref{Qi}) one first generates the input to $P_i$ in degree two.

We must retain earlier zeros as the induction proceeds. Let $T=Q_i$ or $P$. In the first case put $t_0=-9$ and in the second $t_0=-6$. For $t\le t_0$ the map on evaluated input values is a surjection
\[
 T(t):\C^{108}\longrightarrow\C^4
\]
by the one-sided invertibility argument above. At degree one the evaluated kernel fills this nullspace,
\begin{equation}
 \ev_t(\ker T|_{\F_1^{27}})=\ker T(t),\qquad t\le t_0 ,
\label{kt}\end{equation}
where evaluation acts separately on all 27 slices. The left side lies in the right side. A polynomial minor of order 104 certifies the opposite inclusion for the entire half-line.

Now take $S\subset(-\infty,t_0]$ with $|S|\le m$. Any output of $T[\F_m]$ that vanishes on $S$ has a preimage whose evaluation at each $t\in S$ belongs to $\ker T(t)$. By (\ref{kt}) choose a degree-one kernel element with exactly that evaluation. Multiply it by the Lagrange polynomial for $t$ on $S$ in the variable $(x+y+z)/3$, of degree at most $m-1$. Subtract the resulting elements for all $t$. The output has not changed and every input slice now vanishes on $S$. Thus
\begin{equation}
 T[\G_m(S)]=T[\F_m]\cap\G_{m+l}(S),
\label{pre}\end{equation}
where $l=3$ or $2$ respectively. This step rules out a new obstruction from any later increase in chain length.

\subsection{Induction with a common ket}\label{app:induct}
For $n$ sites with centres $0,3,\ldots,3(n-1)$ let $S_n$ be their set. Denote by $E_{n,i}$ the image obtained by appending the last two copies of $v_i$ to arbitrary slices in $\G_{n-2}(S_{n-2})$, using the translated $P_i$. In each branch choose a product covector on the first five sites as specified in Appendix~\ref{app:cert}, and use $v_i$ at every site thereafter. For a common ket record the three resulting polynomial tensors separately.

At $n=7$ these triples fill the direct product $\prod_i E_{7,i}$. Indeed, each unrestricted $P_i[\F_5]$ has dimension 625. The five earlier evaluations impose 20 independent conditions on that image, since the nine input slices of each $P_i$ interpolate arbitrary data there and the local map on values is onto. Thus $\dim E_{7,i}\le605$. The stacked coefficient map for the three actual product covectors has rank at least $1815=3\cdot605$. This proves the base case with independence of the three outputs despite the common ket.

Suppose this direct product assertion holds at $n$. Each slice of the new ket at site $n$ can be chosen independently. Hence each branch after appending a site fills the translated image $Q_i[\G_{n-2}(S_{n-2})]$, simultaneously and independently. In coordinates with the last centre at zero, $S=S_{n-2}$ after translation ends at $-9$. The first appended site gives a zero at $-6$, proving inclusion in $E_{n+1,i}$. Conversely every element of $E_{n+1,i}$ lies in $Q_i[\F_{n-2}]$ by (\ref{Qi}) and vanishes on $S$. Equation (\ref{pre}) therefore gives a preimage with all earlier zeros. This completes the induction.

Taking the sum of the three covectors now gives the sum of the three images, which is exactly $\G_n(S_n)$ by (\ref{Pi}) and (\ref{pre}). Thus for every $n\ge7$ all four ordered polynomial components satisfying the string zeros are available with a single ket.

\subsection{Prescribing the ordered products}
For $N\ge7$ first prescribe the four ordered components by replacing each $D$ by $h$ and each $B$ by $b$ in its own argument. In each component subtract the polynomial in $(x+y+z)/3$ of degree at most $N-1$ interpolating that component's values at $(a-1,a,a+1)$ over all $a\in S_N$. This puts the tensor in $\G_N(S_N)$. The corrections are symmetric in all three variables and leave the coefficient of degree $N$ in any variable unchanged.

In $D(z)W(x,y)$ and $W(x,y)B(z)$ the symmetric corrections cancel by antisymmetry. Taking leading coefficients in the $D$ variables recovers all shorter ordered products required in (\ref{ordone})--(\ref{ordtwo}). Section~\ref{app:induct} therefore gives a ket satisfying (\ref{ordone})--(\ref{ordright}). There is no evaluation at Bethe roots and no division by a Rabi amplitude.

\subsection{Why four sites are necessary for universal data}\label{app:count}
Choose $n$ distinct interpolation nodes, and append a leading slot
$n$ to the values $h_i,b_i$ of the two polynomials, so that
$h_n=1,b_n=0$. Apart from these two entries the values are
independent variables. The leading slot on the operator side gives
$D_n=I,B_n=0$. Write $W_{ij}=2(D_iB_j-D_jB_i)$.
It suffices to prescribe $D_i,D_kW_{ij},W_{ij}B_k$ in this
basis. Indeed $D_nW_{ij}=W_{ij}$ and $W_{nj}=2B_j$.

The three corresponding groups of scalar functions have degrees
zero, one and two in the $b_i$, so their dimensions add.
The $D_i$ give $n+1$ independent functions. For the second group
start with the array $h_kh_i b_j$ symmetric in its first two
indices and take differences in the last two. Before differencing
the span of arrays has dimension $\binom{n+2}2 n$, since the
distinct monomials are independent. Setting $h_n=1$ preserves
independence as its exponent is recovered from the total degree
in the other $h_i$. The kernel consists of fully symmetric arrays
supported on the finite indices. Its dimension is $\binom{n+2}3$.
For $h_i b_j b_k$ take differences in the first two indices.
The initial dimension is $(n+1)\binom{n+1}2$ and the kernel
dimension is again $\binom{n+2}3$. Thus the required dimension is
\begin{equation}
 r_n=(n+1)+\frac{(n+1)((n+1)^2-1)}3+
             \frac{n(n+1)(2n+1)}6 .
 \label{rowdim}
\end{equation}
The image for a fixed left state is linear in the ket, even if
the ket depends nonlinearly on the data. Hence $r_n\le3^n$ is
necessary. For $n=1,2,3$ we have $r_n=5,16,38$ respectively,
each too large. For $n=4$ we need $75$ dimensions out of $81$.
The explicit minor below proves sufficiency. This lower bound
uses unrestricted polynomial data. It does not apply to the
two-parameter Rabi family alone.

\section{Finite certificates for the fixed chain}\label{app:cert}
\subsection{Block maps and kernels}
The checks are part of the proof.  The following details specify the construction independently of a choice of floating-point tolerances.

The basis of $\F_m$ consists of the separately symmetrised monomials, summing distinct permutations in each class. In \texttt{verify.py}, \texttt{unsort} implements (\ref{unsort}) on monomials, \texttt{parts} multiplies by the three local matrices, and \texttt{image} composes the block maps. For (\ref{Qi}) the unrestricted three-site matrix has size $165\times270$. The restricted two-site rank is the rank of the stacked unrestricted map and its nine evaluation constraints minus 36. Rational ranks are computed by integer elimination. For the seed upper bound the unrestricted matrix has size $680\times2574$. The first branch splits into ranks 316 and 309 by parity, and \texttt{check\_more.py} tests the remaining two ranks directly.

For (\ref{kt}), choose an integer basis over $\mathbb Q$ of the degree-one kernel by clearing denominators. Apply $\ev_{t_0-u}$ to the 27 slices. The 108 rows have degrees bounded by $3,2,1,0$ repeated 27 times. At $u=0$ elimination modulo 1009 selects 104 columns and then 104 rows. Compute their determinant over the integers at $u=0,\ldots,d$, where $d$ is the sum of the selected degree bounds. Newton interpolation multiplied by $d!$ uses only integers. The nonzero coefficients of each resulting polynomial have one sign, with nonzero constant term. The actual certificates have all coefficients nonzero.
\[
\begin{array}{c|r|r|r|r}
 T& t_0 &\dim\ker T|_{\F_1^{27}}&d&\deg\det\\ \hline
 Q_1&-9&146&156&111\\
 Q_2&-9&146&150&105\\
 Q_3&-9&146&156&111\\
 P&-6&194&156&62
\end{array}
\]
The argument uses the sign check over the integers. The prime is only used to select a minor. Different kernel bases may give different minors.

\subsection{The initial lengths}
In \texttt{stack.cpp} three product rows are generated using successive residues of the C++ \texttt{mt19937} generator seeded with 771, reduced modulo 1009, in branch, site, coordinate order. Replace the last two rows of each seven-site branch by $v_i$ after consuming their draws. All representatives may be read as integers. Apply ordered words in $D$ then $B$ of total length at most three at the seven nodes, allowing repeats. These span the coefficient rows by polynomial interpolation with the leading $D$ coefficient equal to the identity. The cumulative ranks modulo 1009 are $605,1210,1815$. A nonzero minor modulo the prime gives a rational lower bound.

\subsection{The reduced list for four, five and six sites}
Take the centres $3j$ as interpolation nodes in
Section~\ref{app:count}. Use all $D_i$ and, for $i>j$, retain
\[
 D_kW_{ij}\quad(j\le k\le n),\qquad
 W_{ij}B_k\quad(0\le k\le i,\ k<n).
\]
When $i=n$ require also $k\ge j$ in the second list.
Skew symmetry and the two cyclic identities recover the omitted
terms, including $W_{nj}B_k=W_{nk}B_j$. The scalar targets obey
the same identities. Counting gives $r_n$ rows, so they form an
independent list for arbitrary scalar data. In the calculations
we divide every $W$ by two.

At four sites sum the tensor products in the two rows
\[
\begin{array}{c|cccc}
 a_j &0&3&6&9\\ \hline
 1&(1,1,0)&(1,-1,1)&(1,0,1)&(1,0,1)\\
 2&(1,-1,-1)&(1,-1,0)&(1,0,-1)&(1,1,0)
\end{array}
\]
to obtain the left state. Order $D_0,\ldots,D_4$ first, then
pairs in increasing $i$ and within each $i$ increasing $j$.
For each pair put left products before right products with $k$
increasing within each list. Order the ket columns lexicographically
by local digits $0,1,2$, with site zero first. For the first 75
columns the determinant is $63$ modulo $101$. The program
\texttt{sharp/four.py} computes it by following the auxiliary spin
through the four sites. The independent multiplication in
\texttt{sharp/cross.py} gives the integer in \texttt{sharp/exact.txt}
with the same residue.

For $n=5,6$ the checks in \texttt{small.cpp} use the sum of three
product rows generated as above without replacing the last factors.
The ranks modulo 1009 are 131 of 131 and 210 of 210. Restricting
columns only weakens the lower bound. In each case full row rank
gives a single ket for all the prescribed values. Together with
the induction this proves sufficiency for every $n\ge4$.
Full rank is an open polynomial condition on the local covectors,
so a generic sum of three products also suffices at each such length.

\subsection{Reproducing the calculations}
The verification programs, exact witnesses and reference outputs
accompany the arXiv source in the \texttt{anc/} directory.
For installation details see \texttt{README.txt}. To repeat all
checks, run \texttt{sh verify\_all.sh} from that directory.
The four-site programs are in \texttt{sharp/}. For the first
implementation of the longer calculations, run \texttt{sh run.sh}
in \texttt{replay/} and compare with \texttt{final.txt}.

 A second implementation in
the top directory uses polynomial division for the exchange rule,
the prime 10007 for the seed lower bounds and integer Lagrange
interpolation for the determinants. Run \texttt{sh run.sh} there
and compare with \texttt{fresh.txt}. The four alternative minors
for $Q_1,Q_2,Q_3,P$ have degrees $156,146,128,156$ respectively.
The selected indices and primitive coefficients are supplied
in \texttt{saved/}, using \texttt{Q3b.txt} for $Q_3$.
These calculations use exact arithmetic. The two implementations
share the FLINT library.

\clearpage
\pdfbookmark[0]{References}{refs}
\begingroup\linespread{0.94}
\endgroup

\end{document}